\pdfoutput=1
\documentclass{article}

\usepackage{arxivstyle}

\usepackage{etoolbox}
\makeatletter
\patchcmd{\@maketitle}{\Large\sc}{\LARGE\sc}{}{}
\makeatother

\usepackage[utf8]{inputenc}
\usepackage[T1]{fontenc}
\usepackage{microtype}

\usepackage{amsmath}
\usepackage{amssymb}
\usepackage{amsfonts}
\usepackage{amsthm}

\newtheorem{theorem}{Theorem}
\newtheorem{proposition}{Proposition}
\newtheorem{corollary}{Corollary}
\newtheorem{lemma}{Lemma}
\newtheorem{definition}{Definition}
\newtheorem{assumption}{Assumption}

\usepackage{enumitem}
\usepackage{booktabs}
\usepackage{array}
\usepackage{graphicx}
\usepackage{placeins}
\graphicspath{{media/}}
\usepackage{fancyhdr}
\usepackage{url}
\usepackage{natbib}
\setcitestyle{authoryear,round,aysep={},yysep={,},semicolon}
\makeatletter\def\NAT@sort{\z@}\def\NAT@cmprs{\z@}\makeatother

\usepackage[hidelinks]{hyperref}
\hypersetup{pdftitle={Causal Decomposition of Group Differences: Identification Regimes, Optimal Coupling, and Doubly Robust Estimation}, pdfauthor={Hyunwook Koh}}

\makeatletter
\renewcommand\@biblabel[1]{}
\makeatother

\newcommand{\indep}{\perp\!\!\!\perp}
\newcommand{\one}{\mathbf{1}}
\newcommand{\Vset}{\mathcal{V}}

\title{Causal Decomposition of Group Differences:\\ Identification Regimes, Optimal Coupling,\\ and Doubly Robust Estimation}

\author{
  Hyunwook Koh \\
  Department of Applied Mathematics and Statistics \\
  The State University of New York, Korea \\
  119 Songdo Moonhwa-ro, Yeonsu-gu, Incheon 21985, South Korea\\
  Email: \texttt{hyunwook.koh@stonybrook.edu}}

\begin{document}

\maketitle

\begin{abstract}

The difference in mean response between two groups can be decomposed into a structure effect, due to differences in covariate--response relationships, and a composition effect, due to differences in covariate distributions. Yet it is rarely made explicit when such decompositions have causal meaning. We address this question for the model-agnostic decomposition (MAD), a game-theoretic attribution of the difference to a model switch and covariate switches, with the two groups paired by a minimum-switching-distortion (MSD) coupling. Reading the switches as interventions, we establish three identification regimes---the group as an exposure, the covariates as intervention targets, and the group as an exposure with the covariates as mediators---under which the same effects acquire distinct causal meanings. The MSD coupling induces the least-change covariate intervention and minimizes an extrapolation bound. We then develop cross-fitted doubly robust estimators that retain the exact additivity of the decomposition, are asymptotically normal for both the aggregate and covariate-specific effects, and are efficient for the aggregate effects. Our simulations support the double robustness, efficiency, and near-nominal coverage of the estimators and the benefit of the MSD coupling. Applications to antibiotic exposure and type~1 diabetes, 401(k) eligibility and savings, and race and mortgage denial illustrate the three regimes.

\end{abstract}


\section{Introduction}
\label{sec:introduction}

The difference in mean response between two groups, such as the difference in disease risk between smokers and nonsmokers or in wage between men and women, is commonly decomposed into a structure effect and a composition effect (Kitagawa 1955; Blinder 1973; Oaxaca 1973; Fortin et al. 2011). The structure effect is due to differences in covariate--response relationships, and the composition effect is due to differences in covariate distributions. The covariates may include any measured educational, socioeconomic, behavioral, genetic, or microbial factors. In the classic wage example, the structure effect is the part that would remain if men and women had the same covariate distributions, and the composition effect is the part attributable to differences in covariates such as education and experience. Covariate-specific components further indicate which covariates matter most.\\
\indent Under nonlinear predictor functions, covariate-specific components obtained by switching covariates sequentially depend on the order of the switches (Fortin et al. 2011). Game-theoretic attribution removes this order dependence by averaging marginal contributions over orderings (Shapley 1953; Shorrocks 2013). The model-agnostic decomposition (MAD) of Koh (2026) formulates the problem as a cooperative switching game whose players are a model switch and individual covariate switches. It allocates the difference in two hierarchical stages by the Owen value (Owen 1977) and constructs the hybrid covariate vectors of partial covariate switches from a minimum-switching-distortion (MSD) coupling. As with most decompositions, its effects describe how the mean response changes as predictor functions and covariate distributions are switched, not what would happen under an intervention. Yet the questions that motivate decompositions are often causal: how much of the difference is due to the exposure that defines the groups, how much would be removed by equalizing covariates such as education, and how much of a treatment effect operates through covariates such as biomarkers.\\
\indent A substantial literature has sought causal interpretations of decompositions. When group membership is regarded as a treatment and the covariates as pretreatment confounders, the Blinder--Oaxaca structure effect estimates a group-specific average treatment effect under conditional ignorability (Fortin et al. 2011; Kline 2011; S\l{}oczy\'nski 2015). When group membership is not manipulable, as with race, sex, or country, VanderWeele and Robinson (2014) and Jackson and VanderWeele (2018) interpreted decompositions through the disparity that would be reduced, or remain, under hypothetical interventions on covariates. Jackson (2021), Lundberg (2024), and Yu and Elwert (2025) developed this approach further. When the covariates lie on the causal pathway from group membership to the response, decompositions correspond to mediation analyses and require mediation-type assumptions (Huber 2015). These developments have largely focused on aggregate components or a single intervention variable. Covariate-specific attributions under nonlinear predictor functions raise an additional issue. Switching only some covariates combines covariate values from the two groups, so the distribution of the hybrid covariate vectors depends on how the covariate vectors of the two groups are paired, that is, on a cross-group coupling. To our knowledge, the causal role of this coupling has not been examined.\\
\indent In this paper, we ask when MAD has causal meaning and how its effects can be estimated, and their uncertainty quantified, with flexible machine-learning models. Our contributions are threefold. First, reading each switch of the cooperative switching game as either an intervention or a standardization, we establish three identification regimes: (i)~the group as an exposure, (ii)~the covariates as intervention targets, and (iii)~the group as an exposure with the covariates as mediators. Under these regimes, the same MAD effects acquire different causal meanings. At the aggregate level, the regimes recover the existing treatment-effect, disparity-reduction, and mediation readings. At the covariate level, the covariate-specific composition effects attribute, respectively, the selection component, the reduction of the difference under the MSD-induced covariate intervention, and the interventional indirect effect to individual covariates, the last without any cross-world assumption. Second, we show that the MSD coupling has a causal interpretation: it induces the covariate intervention of minimal expected switching cost, which reduces to the null intervention when the covariate distributions coincide, and it minimizes a bound on the extrapolation required by the covariate-specific effects. Third, for continuous and binary responses, with risk and odds ratios for the latter, we propose cross-fitted doubly robust (DR) estimators that allow machine-learning estimators of the outcome and membership models. The estimators are asymptotically normal for both the aggregate and coupling-conditional covariate-specific effects and efficient for the aggregate effects, with simultaneous confidence intervals across covariates and estimates that add up exactly at both levels.\\
\indent Simulation studies with correctly specified, misspecified, and super-learner nuisance models support the identification results and their sensitivity analyses, the stability of the hybrid weights under the MSD coupling, and the double robustness, efficiency, and near-nominal coverage of the estimators. We then apply the methods to a randomized experiment in non-obese diabetic mice (Zhang et al. 2018), in which we decompose the difference in type~1 diabetes risk between mice exposed to the antibiotic tylosin and unexposed mice, with gut microbial genera as possible mediators (Regime~III). Two additional applications, to 401(k) eligibility (Regime~I) and to race and mortgage denial (Regime~II), are summarized in Section~\ref{sec:application} and given in full in Section~S8.\\
\indent Section~\ref{sec:review} formulates MAD in terms of hybrid means, Section~\ref{sec:causal} addresses identification and the MSD coupling, Section~\ref{sec:estimation} develops the DR estimators, and Sections~\ref{sec:simulation}--\ref{sec:discussion} present simulations, applications, and a discussion.

\section{The Model-Agnostic Decomposition}
\label{sec:review}

Suppose that we observe $n$ independent copies of $O=(G,X,Y)$, where $G\in\{A,B\}$ indicates group membership, $X=(X_1,\dots,X_p)^\top\in\mathbb{R}^p$ is a vector of $p$ covariates with finite second moments, and $Y\in\mathbb{R}$ is a response with finite variance, which may be continuous or binary. For $g\in\{A,B\}$, we let $\varrho_g:=\mathbb{P}(G=g)>0$ and write $X_g$ and $Y_g$ for $X$ and $Y$ given $G=g$. We denote by $P_g$ the distribution of $X_g$, by $\Sigma_{X_g}$ its covariance matrix, and by $f_g(x):=\mathbb{E}(Y\mid X=x,G=g)$ the predictor function, so that $\mu_{Y_g}=\mathbb{E}(Y_g)=\mathbb{E}_{P_g}\{f_g(X)\}$. We let $n_g:=\sum_{i=1}^n\one\{G_i=g\}$ denote the group sizes. When the two groups are sampled separately, the developments below apply conditionally on $n_A$ and $n_B$, with $\varrho_g$ replaced by $n_g/n$. For $r,s\in\{A,B\}$, we define the cross-evaluated mean
\begin{equation}\label{eq:cross-mean}
\mu_{r\mid s}:=\mathbb{E}_{P_s}\{f_r(X)\},
\end{equation}
the mean response under the predictor function of group $r$ and the covariate distribution of group $s$, so that $\mu_{s\mid s}=\mu_{Y_s}$ and the total difference is $\Delta=\mu_{Y_A}-\mu_{Y_B}=\mu_{A\mid A}-\mu_{B\mid B}$.\\
\noindent \textbf{Cooperative switching game.} We take group $B$ as the reference group. The players are a model switch $M$, which replaces $f_B$ by $f_A$, and covariate switches $C_1,\dots,C_p$, which replace group-$B$ covariates by their group-$A$ counterparts. The player set $N:=\{M,C_1,\dots,C_p\}$ is partitioned into the \textit{a priori} unions $U_M:=\{M\}$ and $U_C:=\{C_1,\dots,C_p\}$, with $\mathcal{P}:=\{U_M,U_C\}$. A coupling $\pi$ of $P_A$ and $P_B$ is a joint distribution of $(X_A,X_B)$ with marginals $P_A$ and $P_B$. For $H\subseteq[p]:=\{1,\dots,p\}$ and $(X_A,X_B)\sim\pi$, the hybrid covariate vector $X_{\Omega(H)}$ takes the coordinates in $H$ from $X_A$ and those in $H^c:=[p]\setminus H$ from $X_B$. We write $Q_{\Omega(H)}^\pi:=\mathcal{L}_\pi(X_{\Omega(H)})$ for its distribution, so that $Q_{\Omega(\emptyset)}^\pi=P_B$ and $Q_{\Omega([p])}^\pi=P_A$ for any $\pi$. Intuitively, $X_{\Omega(H)}$ describes a group-$B$ unit whose covariates in $H$ have been replaced by those of its partner in group $A$. We define the hybrid mean
\begin{equation}\label{eq:hybrid-mean}
m_g^\pi(H)
:=
\mathbb{E}_{\pi}\bigl\{f_g(X_{\Omega(H)})\bigr\}
=
\int f_g\,\mathrm{d}Q_{\Omega(H)}^\pi,
\qquad
g\in\{A,B\},\quad H\subseteq[p],
\end{equation}
the mean response under the predictor function of group $g$ and the hybrid covariate distribution, with $m_g^\pi(\emptyset)=\mu_{g\mid B}$ and $m_g^\pi([p])=\mu_{g\mid A}$. Because $f_g$ is determined only $P_g$-almost everywhere, $\mu_{r\mid s}$ and $m_g^\pi(H)$ are well defined when $P_s\ll P_r$ and $Q_{\Omega(H)}^\pi\ll P_g$, respectively. Otherwise, they depend on how $f_g$ is extended beyond the support of $P_g$, an extrapolation examined in Section~\ref{sec:overlap}. For a coalition $S\subseteq N$, we let $g(S):=A$ if $M\in S$ and $g(S):=B$ otherwise, and $H(S):=\{j\in[p]:C_j\in S\}$. The characteristic function $v^\pi(S):=m^\pi_{g(S)}(H(S))-\mu_{Y_B}$ is the change in mean response when the switches in $S$ are applied, so that $v^\pi(\emptyset)=0$ and $v^\pi(N)=\Delta$.\\
\noindent \textbf{MAD effects.} The Owen value (Owen 1977) of $(N,v^\pi)$ with respect to $\mathcal{P}$ averages the marginal contribution of each player uniformly over the orderings of $N$ in which the members of each union are consecutive. The aggregate structure and composition effects are the payoffs of $U_M$ and $U_C$ in the quotient game (Koh 2026):
\begin{equation}\label{eq:aggregate}
\Lambda
=
\tfrac12\bigl(\mu_{A\mid B}-\mu_{B\mid B}+\mu_{A\mid A}-\mu_{B\mid A}\bigr),
\qquad
\Gamma
=
\tfrac12\bigl(\mu_{B\mid A}-\mu_{B\mid B}+\mu_{A\mid A}-\mu_{A\mid B}\bigr),
\end{equation}
with $\Delta=\Lambda+\Gamma$. The covariate-specific composition effect of covariate $j$, or covariate-specific effect for short, is the payoff of $C_j$ in the internal game:
\begin{equation}\label{eq:gamma-j}
\Gamma_j^\pi
=
\sum_{H\subseteq[p]\setminus\{j\}}
\kappa_{|H|}
\bigl\{
\bar m^\pi(H\cup\{j\})-\bar m^\pi(H)
\bigr\},
\qquad
\kappa_{|H|}:=\frac{|H|!\,(p-|H|-1)!}{p!},
\qquad j\in[p],
\end{equation}
where $\bar m^\pi:=(m_A^\pi+m_B^\pi)/2$, with $\sum_{j=1}^p\Gamma_j^\pi=\Gamma$. Thus, every MAD effect is a linear combination of integrals of $f_A$ and $f_B$ against $P_A$, $P_B$, and $Q_{\Omega(H)}^\pi$. Under linear predictor functions, Eqs.~\eqref{eq:aggregate} and \eqref{eq:gamma-j} reduce to the Blinder--Oaxaca decomposition with the midpoint reference coefficients of Reimers (1983), as shown by Koh (2026).\\
\noindent \textbf{MSD coupling.} The aggregate effects do not depend on the coupling, because $\mu_{r\mid s}$ depends only on $f_r$ and $P_s$. The covariate-specific effects generally do, unless $\bar f:=(f_A+f_B)/2$ is additive. A coupling rule maps each pair $(P_A,P_B)$ to a coupling of $P_A$ and $P_B$. It satisfies identity at coincidence if, whenever $P_A=P_B$, it selects the identity coupling, under which $X_A=X_B$ almost surely. MAD selects $\pi$ as the MSD coupling $\pi^\star$ (Koh 2026), a minimizer of the expected switching cost $\mathbb{E}_\pi\{c(X_A,X_B)\}$ over all couplings of $P_A$ and $P_B$, where
\begin{equation}\label{eq:cost}
\begin{aligned}
c(x_A,x_B)&:=\sum_{j\in J}\left(\frac{x_{Aj}-x_{Bj}}{s_j}\right)^2,\\
s_j^2&:=\tfrac12\bigl\{(\Sigma_{X_A})_{jj}+(\Sigma_{X_B})_{jj}\bigr\},
\qquad
J:=\{j\in[p]:s_j>0\}.
\end{aligned}
\end{equation}
Ties are broken by a prespecified deterministic rule that treats the two groups symmetrically. If $P_A=P_B$, the identity coupling is the unique coupling with zero expected switching cost, so the MSD coupling rule satisfies identity at coincidence. Henceforth, we write $\Gamma_j:=\Gamma_j^{\pi^\star}$, $m_g:=m_g^{\pi^\star}$, and $Q_{\Omega(H)}:=Q_{\Omega(H)}^{\pi^\star}$ when no confusion arises.\\
\noindent \textbf{Link scales.} For a binary response, $f_g$ is the conditional risk and $\Delta$ is the risk difference. To accommodate ratio measures, we extend MAD to link scales.

\begin{definition}[Link-scale MAD]\label{def:link}
Let $\mathcal{U}\subseteq\mathbb{R}$ be an open interval that contains $\mu_{r\mid s}$ and $m_g^\pi(H)$ for all $r,s,g\in\{A,B\}$ and $H\subseteq[p]$, and let $h:\mathcal{U}\to\mathbb{R}$ be a strictly increasing and continuously differentiable link function. For binary responses, $\mathcal{U}=(0,1)$ and $h$ may be the identity, $h(a)=\log a$, or $h(a)=\log\{a/(1-a)\}$. The link-scale structure, composition, and covariate-specific composition effects $\Lambda_h$, $\Gamma_h$, and $\Gamma^\pi_{h,j}$ are the Owen payoffs of $(N,v_h^\pi)$ under $\mathcal{P}=\{U_M,U_C\}$, where $v_h^\pi(S):=h\bigl(m^\pi_{g(S)}(H(S))\bigr)-h(\mu_{Y_B})$ for $S\subseteq N$.
\end{definition}

\indent Direct computation of the Owen value (Section~S1.B) shows that the payoffs are
\begin{equation}\label{eq:link-effects}
\begin{aligned}
\Lambda_h
&=
\tfrac12\bigl\{h(\mu_{A\mid B})-h(\mu_{B\mid B})+h(\mu_{A\mid A})-h(\mu_{B\mid A})\bigr\},\\
\Gamma_h
&=
\tfrac12\bigl\{h(\mu_{B\mid A})-h(\mu_{B\mid B})+h(\mu_{A\mid A})-h(\mu_{A\mid B})\bigr\},\\
\Gamma^\pi_{h,j}
&=
\sum_{H\subseteq[p]\setminus\{j\}}
\kappa_{|H|}\,
\frac12\sum_{g\in\{A,B\}}
\Bigl[h\bigl(m_g^\pi(H\cup\{j\})\bigr)-h\bigl(m_g^\pi(H)\bigr)\Bigr],
\qquad j\in[p].
\end{aligned}
\end{equation}
The identity link recovers Eqs.~\eqref{eq:aggregate} and \eqref{eq:gamma-j}. As before, $\Lambda_h$ and $\Gamma_h$ do not depend on the coupling. With $\Delta_h:=h(\mu_{Y_A})-h(\mu_{Y_B})$, the effects add up exactly at both levels: $\Delta_h=\Lambda_h+\Gamma_h$ and $\sum_{j=1}^p\Gamma^\pi_{h,j}=\Gamma_h$ for any coupling $\pi$. The other properties of MAD, including the null cases and the sign reversal under group exchange, also carry over (Proposition~S1). Because $h$ is applied to marginal standardized risks, the link-scale effects avoid the noncollapsibility of conditional odds ratios (Greenland et al. 1999) that affects coefficient-based decompositions for logit and probit models (Fairlie 2005).

\section{Identification: Switches as Interventions}
\label{sec:causal}

Each switch of the cooperative switching game admits one of two readings. We call a switch an intervention if it corresponds to a hypothetical manipulation of units whose consequences are described by potential outcomes: changing the condition that defines the groups for $M$, or setting the value of a covariate for $C_j$. Otherwise, we call the switch a standardization: as in direct standardization, it evaluates a predictor function under a covariate distribution other than that of its own group, without manipulating any unit. Standardizations require no causal assumptions, and a descriptive decomposition reads every switch in this way. In the wage example, the model switch is a standardization, because sex is not manipulated, whereas a switch of education can be read as an intervention. In the smoking example, the model switch is an intervention on smoking status.\\
\indent Whether a MAD effect has causal meaning thus depends on two things: which switches can be read as interventions, a substantive question, and the assumptions under which the effects of these interventions equal the MAD effects. We consider three regimes according to which switches are interventions: the model switch alone (Regime~I), the covariate switches alone (Regime~II), and both (Regime~III). Table~\ref{tab:regimes} summarizes the regimes. Because the MAD effects in Eqs.~\eqref{eq:aggregate}--\eqref{eq:gamma-j} are the same in all regimes, the estimators of Section~\ref{sec:estimation} apply throughout, and the readings in Sections~\ref{sec:regime1}--\ref{sec:regime3} also hold for the link-scale effects in Eq.~\eqref{eq:link-effects}, which are functions of the same cross-evaluated and hybrid means.

\subsection{Regime I: Group as an Exposure}
\label{sec:regime1}

Suppose that the two groups correspond to two levels of a manipulable exposure, such as smoking and not smoking or a treatment and a control condition, and that the covariates are measured before exposure and thus unaffected by it. For each unit, we let $Y(g)$ denote the potential outcome under exposure level $g\in\{A,B\}$ (Rubin 1974), not to be confused with the group-specific response $Y_g$. We also let $e(x):=\mathbb{P}(G=A\mid X=x)$ denote the propensity score and $\bar P:=(P_A+P_B)/2$ the balanced covariate distribution.

\begin{assumption}[Regime I]\label{ass:regime1}
\leavevmode
\begin{enumerate}[label=(\roman*)]
\item \emph{Consistency.} $Y=Y(G)$.
\item \emph{Conditional exchangeability.} $Y(g)\indep G\mid X$ for $g\in\{A,B\}$.
\item \emph{Overlap.} $0<e(x)<1$ for $\bar P$-almost every $x$.
\end{enumerate}
\end{assumption}

\indent Condition (iii) is equivalent to mutual absolute continuity of $P_A$ and $P_B$. We define the conditional average treatment effect $\tau(x):=\mathbb{E}\{Y(A)-Y(B)\mid X=x\}$ and the average treatment effects on the treated and on the controls, $\mathrm{ATT}:=\mathbb{E}\{Y(A)-Y(B)\mid G=A\}$ and $\mathrm{ATC}:=\mathbb{E}\{Y(A)-Y(B)\mid G=B\}$. The selection components $\mathrm{SEL}_g:=\mathbb{E}\{Y(g)\mid G=A\}-\mathbb{E}\{Y(g)\mid G=B\}$, for $g\in\{A,B\}$, measure how the two groups would differ in mean response if both were exposed to level $g$. We also let $f_g^{\mathrm{po}}(x):=\mathbb{E}\{Y(g)\mid X=x\}$ and $\bar f^{\,\mathrm{po}}:=(f_A^{\mathrm{po}}+f_B^{\mathrm{po}})/2$ denote the potential-outcome regression functions.

\begin{theorem}[Causal reading under Regime I]\label{thm:regime1}
Under Assumption~\ref{ass:regime1}, the following hold.
\begin{enumerate}[label=(\roman*)]
\item $\Lambda=(\mathrm{ATT}+\mathrm{ATC})/2=\mathbb{E}_{\bar P}\{\tau(X)\}$.
\item $\Gamma=(\mathrm{SEL}_A+\mathrm{SEL}_B)/2$, so that $\Delta=\mathbb{E}_{\bar P}\{\tau(X)\}+(\mathrm{SEL}_A+\mathrm{SEL}_B)/2$.
\item If, in addition, $Q_{\Omega(H)}^\pi\ll\bar P$ for every $H\subseteq[p]$, then, for $j\in[p]$,
\begin{equation*}
\Gamma_j^\pi
=
\sum_{H\subseteq[p]\setminus\{j\}}
\kappa_{|H|}
\Bigl[
\mathbb{E}_\pi\bigl\{\bar f^{\,\mathrm{po}}(X_{\Omega(H\cup\{j\})})\bigr\}
-
\mathbb{E}_\pi\bigl\{\bar f^{\,\mathrm{po}}(X_{\Omega(H)})\bigr\}
\Bigr],
\end{equation*}
and $\sum_{j=1}^p\Gamma_j^\pi=(\mathrm{SEL}_A+\mathrm{SEL}_B)/2$.
\end{enumerate}
The proof is given in Section~S2.A.
\end{theorem}

\indent By part (i), the aggregate structure effect is the average treatment effect in the balanced population, the midpoint counterpart of the treatment-effect readings of the Blinder--Oaxaca structure effect (Kline 2011; S\l{}oczy\'nski 2015). The equal weights come from the two union orders of the Owen value, so $\Lambda$ differs from the population average treatment effect $\varrho_A\mathrm{ATT}+\varrho_B\mathrm{ATC}$ unless $\varrho_A=\varrho_B$ or $\mathrm{ATT}=\mathrm{ATC}$. By part (ii), the aggregate composition effect is the part of $\Delta$ due to confounding by $X$. When $G$ is randomized, $P_A=P_B$, so $\Delta=\Lambda$ is the average treatment effect and $\Gamma=0$. Under the MSD coupling, identity at coincidence also makes $m_g(H)$ constant in $H$, so $\Gamma_j=0$ for every $j\in[p]$. Because the covariate switches are standardizations, part (iii) attributes the selection component across confounders, in the spirit of the decomposition of omitted-variable bias by Gelbach (2016), without requiring linear models.

\indent The proof of Theorem~\ref{thm:regime1} shows that $\mu_{r\mid s}=\mathbb{E}\{Y(r)\mid G=s\}$. With $h(a)=\log a$, Eq.~\eqref{eq:link-effects} therefore gives $\Lambda_h=(\log\mathrm{RR}_A+\log\mathrm{RR}_B)/2$, where $\mathrm{RR}_g:=\mathbb{E}\{Y(A)\mid G=g\}/\mathbb{E}\{Y(B)\mid G=g\}$ is the causal risk ratio in group $g$. The logit link gives the analogous average of marginal causal log odds ratios.\\
\noindent \textbf{Sensitivity to unmeasured confounding.} To assess sensitivity to violations of exchangeability, we let $\beta_g(x):=\mathbb{E}\{Y(g)\mid X=x,G=A\}-\mathbb{E}\{Y(g)\mid X=x,G=B\}$ denote the residual between-group difference in potential-outcome means at a common covariate value. It vanishes under conditional exchangeability.

\begin{proposition}[Bias under violation of exchangeability]\label{prop:bias}
Under Assumption~\ref{ass:regime1}(i) and (iii),
\begin{equation*}
\Lambda-\tfrac12(\mathrm{ATT}+\mathrm{ATC})
=
-\bigl\{\Gamma-\tfrac12(\mathrm{SEL}_A+\mathrm{SEL}_B)\bigr\}
=
\tfrac12\bigl[\mathbb{E}_{P_A}\{\beta_B(X)\}+\mathbb{E}_{P_B}\{\beta_A(X)\}\bigr].
\end{equation*}
The proof is given in Section~S2.B.
\end{proposition}

\indent Proposition~\ref{prop:bias} provides a sensitivity parameterization: the residual differences $\beta_A$ and $\beta_B$ shift part of the selection component into the structure effect. For instance, if $\beta_A=\beta_B\equiv\beta$, then $\Lambda$ exceeds $(\mathrm{ATT}+\mathrm{ATC})/2$ by exactly $\beta$.

\subsection{Regime II: Covariates as Intervention Targets}
\label{sec:regime2}

In many applications, the groups are defined by attributes that cannot be manipulated, such as sex or country of birth, whereas causal interest lies in interventions on covariates that could change the between-group difference (VanderWeele and Robinson 2014; Jackson and VanderWeele 2018; Lundberg 2024). We partition $[p]=\Vset\cup\Vset^c$, possibly with $\Vset=[p]$. The intervention covariates $X_\Vset$, such as education in the wage example, can be set at least hypothetically, whereas the adjustment covariates $X_{\Vset^c}$, such as age or genetic variants, are not manipulated (Jackson 2021). For each unit and each value $x_\Vset$, we let $Y(x_\Vset)$ denote the potential outcome had $X_\Vset$ been set to $x_\Vset$. Group membership is not manipulated.

\begin{definition}[Coupling-induced intervention]\label{def:intervention}
Let $\pi$ be a coupling of $P_A$ and $P_B$, and let $H\subseteq[p]$. For a group-$B$ unit with natural covariate vector $x_B$, the intervention $\iota_{B,H}^\pi$ draws $X_A\sim\pi(\cdot\mid x_B)$, conditionally independently of the potential outcomes of the unit given $x_B$, and resets the covariates in $H$ to $X_{A,H}$. For a group-$A$ unit with natural covariate vector $x_A$, the intervention $\iota_{A,H}^\pi$ draws $X_B\sim\pi(\cdot\mid x_A)$ in the same way and resets the covariates in $H^c$ to $X_{B,H^c}$.
\end{definition}

\indent Under either intervention, the post-intervention covariate vector is the hybrid covariate vector $X_{\Omega(H)}$, with distribution $Q_{\Omega(H)}^\pi$, and the coupling $\pi$ is held fixed across $H$. If the changed covariates include adjustment covariates, the change cannot be implemented by manipulating the unit and is read as a standardization of the baseline composition. We therefore define the standardized intervention mean
\begin{equation}\label{eq:theta}
\theta_g^\pi(H)
:=
\int
\mathbb{E}\bigl\{Y(z_\Vset)\mid X_{\Vset^c}=z_{\Vset^c},G=g\bigr\}
\,\mathrm{d}Q_{\Omega(H)}^\pi(z),
\qquad g\in\{A,B\},\quad H\subseteq[p],
\end{equation}
the mean response of group $g$ when the intervention covariates take the hybrid values and the baseline composition is standardized to that of the hybrid covariate vector. We let $\bar\theta^\pi:=(\theta_A^\pi+\theta_B^\pi)/2$ and write $Y(\iota_{g,H}^\pi)$ for the potential outcome under $\iota_{g,H}^\pi$.

\begin{assumption}[Regime II]\label{ass:regime2}
\leavevmode
\begin{enumerate}[label=(\roman*)]
\item \emph{Consistency.} $Y=Y(X_\Vset)$.
\item \emph{Within-group conditional exchangeability.} $Y(x_\Vset)\indep X_\Vset\mid (X_{\Vset^c},G=g)$ for every $x_\Vset$ and $g\in\{A,B\}$.
\item \emph{Hybrid overlap.} $Q_{\Omega(H)}^\pi\ll P_g$ for every $H\subseteq[p]$ and $g\in\{A,B\}$.
\end{enumerate}
\end{assumption}

\indent Condition (ii) requires that, within each group, the adjustment covariates control confounding between the intervention covariates and the response. When it fails, Proposition~S2 bounds the resulting bias under a smoothness condition on the residual confounding (Section~S2.D). For $H\in\{\emptyset,[p]\}$, condition (iii) reduces to cross-group overlap, the mutual absolute continuity of $P_A$ and $P_B$. For intermediate $H$, that is, $\emptyset\neq H\neq[p]$, it requires the hybrid covariate vectors to lie within the support of each group's covariate distribution (Section~\ref{sec:overlap}).

\begin{theorem}[Causal reading under Regime II]\label{thm:regime2}
Under Assumption~\ref{ass:regime2}, the following hold.
\begin{enumerate}[label=(\roman*)]
\item For every $g\in\{A,B\}$ and $H\subseteq[p]$, $m_g^\pi(H)=\theta_g^\pi(H)$. If the covariates changed by $\iota_{g,H}^\pi$ all belong to $\Vset$, that is, $H\subseteq\Vset$ for $g=B$ and $H^c\subseteq\Vset$ for $g=A$, then $\theta_g^\pi(H)=\mathbb{E}\{Y(\iota_{g,H}^\pi)\mid G=g\}$.
\item If $\Vset=[p]$, then
\begin{equation*}
\begin{aligned}
\Lambda
&=
\tfrac12\Bigl[\bigl\{\mu_{Y_A}-\mathbb{E}\{Y(\iota_{B,[p]}^\pi)\mid G=B\}\bigr\}
+\bigl\{\mathbb{E}\{Y(\iota_{A,\emptyset}^\pi)\mid G=A\}-\mu_{Y_B}\bigr\}\Bigr],\\
\Gamma
&=
\tfrac12\Bigl[\bigl\{\mathbb{E}\{Y(\iota_{B,[p]}^\pi)\mid G=B\}-\mu_{Y_B}\bigr\}
+\bigl\{\mu_{Y_A}-\mathbb{E}\{Y(\iota_{A,\emptyset}^\pi)\mid G=A\}\bigr\}\Bigr],
\end{aligned}
\end{equation*}
neither of which depends on $\pi$.
\item For every $j\in[p]$,
\begin{equation*}
\Gamma_j^\pi
=
\sum_{H\subseteq[p]\setminus\{j\}}
\kappa_{|H|}
\bigl\{
\bar\theta^\pi(H\cup\{j\})-\bar\theta^\pi(H)
\bigr\}.
\end{equation*}
\end{enumerate}
The proof is given in Section~S2.C.
\end{theorem}

\indent By part (ii), with $\Vset=[p]$, the structure effect $\Lambda$ is the residual difference that would remain after equalizing the covariate distributions, and $\Gamma$ is the disparity reduction (Jackson and VanderWeele 2018) or gap closing (Lundberg 2024) attained by the equalization, both averaged over the two directions of the shift. Unlike in Regime~I, $G$ need not be manipulable, and $\Lambda$ is not an effect of group membership (VanderWeele and Robinson 2014). By part (iii), $\Gamma_j^\pi$ attributes this reduction to individual covariates, averaging the change in mean response from moving covariate $j$ to its coupled group-$A$ value.

\subsection{Regime III: Group as an Exposure, Covariates as Mediators}
\label{sec:regime3}

Suppose now that $G$ is a manipulable exposure and that the covariates are measured after exposure and may be affected by it, as when a treatment, compared with placebo, acts on a health outcome partly through biomarkers. Both the model switch and the covariate switches are then interventions. For each unit, we let $X(g)$ denote the potential covariate vector under exposure level $g$ and $Y(g,x)$ the potential outcome under exposure level $g$ and covariate vector $x$ (Robins and Greenland 1992; Pearl 2001). The pure and total natural direct and indirect effects are
\begin{equation*}
\begin{aligned}
\mathrm{PNDE}&:=\mathbb{E}\{Y(A,X(B))-Y(B,X(B))\},
&\quad
\mathrm{TNDE}&:=\mathbb{E}\{Y(A,X(A))-Y(B,X(A))\},\\
\mathrm{PNIE}&:=\mathbb{E}\{Y(B,X(A))-Y(B,X(B))\},
&\quad
\mathrm{TNIE}&:=\mathbb{E}\{Y(A,X(A))-Y(A,X(B))\},
\end{aligned}
\end{equation*}
with $\mathrm{PNDE}+\mathrm{TNIE}=\mathrm{TNDE}+\mathrm{PNIE}$, which equals the average total effect.

\begin{assumption}[Regime III]\label{ass:regime3}
\leavevmode
\begin{enumerate}[label=(\roman*)]
\item \emph{Consistency.} $X=X(G)$ and $Y=Y(G,X)$.
\item \emph{Exposure exchangeability.} $\{Y(g,x),X(g')\}\indep G$ for every $g,g'\in\{A,B\}$ and $x$.
\item \emph{Covariate exchangeability.} $Y(g,x)\indep X(g)\mid G=g$ for every $g\in\{A,B\}$ and $x$.
\item \emph{Overlap.} $P_A$ and $P_B$ are mutually absolutely continuous.
\item \emph{Cross-world covariate exchangeability.} $Y(g,x)\indep X(g')\mid G=g'$ for every $g\neq g'$ and $x$.
\end{enumerate}
\end{assumption}

\indent Conditions (ii), (iii), and (v) together are the sequential ignorability assumptions of Imai et al. (2010) without baseline covariates. Condition (ii) holds when $G$ is randomized. Condition (iii) fails, for example, when unmeasured variables affect both the covariates and the response. Proposition~S3 gives the resulting differences between the MAD effects and the interventional effects of Corollary~\ref{cor:regime3} (Section~S2.F). Condition (v) is a cross-world assumption that no randomization can ensure, so we use it only for the natural effects.

\begin{corollary}[Causal reading under Regime III]\label{cor:regime3}
Under Assumption~\ref{ass:regime3}(i)--(iv), the following hold.
\begin{enumerate}[label=(\roman*)]
\item For $r,s\in\{A,B\}$, $\mu_{r\mid s}=\mathbb{E}\{Y(r,\widetilde X_s)\}$, where $\widetilde X_s\sim P_s$ is drawn independently of the potential outcomes of the unit. Hence, $\Lambda$ and $\Gamma$ are the Shapley averages of the interventional direct and indirect effects obtained by replacing $X(s)$ with $\widetilde X_s$ in the definitions of $\mathrm{PNDE}$, $\mathrm{TNDE}$, $\mathrm{PNIE}$, and $\mathrm{TNIE}$.
\item If, in addition, Assumption~\ref{ass:regime3}(v) holds, then $\mu_{r\mid s}=\mathbb{E}\{Y(r,X(s))\}$, so that $\Lambda=(\mathrm{PNDE}+\mathrm{TNDE})/2$ and $\Gamma=(\mathrm{PNIE}+\mathrm{TNIE})/2$.
\item If, in addition to Assumption~\ref{ass:regime3}(i)--(iv), $Q_{\Omega(H)}^\pi\ll P_g$ for every $H\subseteq[p]$ and $g\in\{A,B\}$, then $m_g^\pi(H)=\mathbb{E}\{Y(g,\widetilde X_H)\}$, where $\widetilde X_H\sim Q_{\Omega(H)}^\pi$ is drawn independently of the potential outcomes of the unit. Hence, $\Gamma_j^\pi$ attributes the interventional indirect effect in part (i) across covariates (VanderWeele et al. 2014; Vansteelandt and Daniel 2017).
\end{enumerate}
The proof is given in Section~S2.E.
\end{corollary}

\indent The dependence of the hybrid covariate distributions on the coupling parallels the cross-world indeterminacy of mediation analysis with multiple mediators (Daniel et al. 2015). By fixing the coupling, part (iii) gives an interventional reading of the covariate-specific effects that requires no cross-world assumption.

\begin{table}[t]
\caption{Causal readings of the structure effect $\Lambda$, the composition effect $\Gamma$, and the covariate-specific effects $\Gamma_j$ under the three regimes.}
\label{tab:regimes}
\footnotesize
\renewcommand{\arraystretch}{1.15}
\begin{tabular*}{\linewidth}{@{\extracolsep{\fill}}>{\raggedright\arraybackslash}p{0.13\linewidth}>{\raggedright\arraybackslash}p{0.26\linewidth}>{\raggedright\arraybackslash}p{0.26\linewidth}>{\raggedright\arraybackslash}p{0.26\linewidth}@{}}
\toprule
& Regime~I & Regime~II & Regime~III\\
\midrule
Interventions & Model switch & Covariate switches on $\Vset$ & Model and covariate switches\\
\addlinespace[3pt]
Assumptions & $Y(g)\indep G\mid X$; overlap & $Y(x_\Vset)\indep X_\Vset\mid(X_{\Vset^c},G)$; hybrid overlap & Exposure and covariate exchangeability; overlap\\
\addlinespace[3pt]
$\Lambda$ & $(\mathrm{ATT}+\mathrm{ATC})/2$, the average treatment effect in the balanced population & Residual difference after equalizing the covariate distributions & Interventional direct effect\\
\addlinespace[3pt]
$\Gamma$ & Selection component $(\mathrm{SEL}_A+\mathrm{SEL}_B)/2$ & Reduction of the difference by this equalization & Interventional indirect effect\\
\addlinespace[3pt]
$\Gamma_j$ & Attribution of $\Gamma$ across confounders & Attribution of $\Gamma$ under the MSD-induced intervention & Attribution of $\Gamma$ across covariates\\
\bottomrule
\end{tabular*}
\vspace{3pt}
\parbox{\linewidth}{\footnotesize\textit{Note.}
Under the descriptive reading, every switch is a standardization and no assumptions are needed. Each regime also assumes consistency. In Regime~II, the readings of $\Lambda$ and $\Gamma$ take $\Vset=[p]$, and switches of adjustment covariates $X_{\Vset^c}$ remain standardizations. In Regime~III, $\Lambda=(\mathrm{PNDE}+\mathrm{TNDE})/2$ and $\Gamma=(\mathrm{PNIE}+\mathrm{TNIE})/2$ under cross-world exchangeability. Covariate-specific effects additionally require hybrid overlap.}
\end{table}

\subsection{The MSD Coupling}
\label{sec:overlap}

The covariate-specific effects depend on the coupling, which determines the intervention to which they refer under Regime~II and the hybrid covariate vectors at which $f_A$ and $f_B$ are evaluated in all regimes. Under cross-group overlap, covariates outside $J$ in Eq.~\eqref{eq:cost} are constant and equal in the two groups, so their switches have no effect. We drop them and take $J=[p]$. Proposition~\ref{prop:msd-intervention} gives the MSD coupling a causal interpretation.

\begin{proposition}[MSD-induced intervention]\label{prop:msd-intervention}
\leavevmode
\begin{enumerate}[label=(\roman*)]
\item \emph{Minimal switching cost.} Couplings of $P_A$ and $P_B$ correspond one to one, up to $P_B$-null sets, to interventions on group $B$ that draw new covariate vectors from a Markov kernel and produce the post-intervention covariate distribution $P_A$. For any coupling $\pi$, the expected switching cost of the full switch $\iota_{B,[p]}^\pi$, $\mathbb{E}\{c(X_{\Omega([p])},X_B)\}$, equals $\mathbb{E}_\pi\{c(X_A,X_B)\}$. Hence, $\iota_{B,[p]}^{\pi^\star}$ minimizes the expected switching cost among all such interventions, and likewise $\iota_{A,\emptyset}^{\pi^\star}$ for group $A$.
\item \emph{Null intervention at coincidence.} If $P_A=P_B$, then $\iota_{g,H}^{\pi^\star}$ leaves the covariates of every unit unchanged almost surely, so that, under Assumption~\ref{ass:regime2}(i), $Y(\iota_{g,H}^{\pi^\star})=Y$ almost surely and $\mathbb{E}\{Y(\iota_{g,H}^{\pi^\star})\mid G=g\}=\mu_{Y_g}$ for every $g\in\{A,B\}$ and $H\subseteq[p]$. Under the independence coupling $\pi^{\mathrm{ind}}=P_A\otimes P_B$, $\iota_{g,H}^{\pi^{\mathrm{ind}}}$ reassigns the changed covariates from an independently drawn unit, and $\mathbb{E}\{Y(\iota_{g,H}^{\pi^{\mathrm{ind}}})\mid G=g\}$ can differ from $\mu_{Y_g}$ for intermediate $H$.
\end{enumerate}
The proof is given in Section~S3.A.
\end{proposition}

\indent If $P_B$ has a Lebesgue density, $\pi^\star$ is induced by an optimal transport map, so the MSD-induced intervention on group $B$ is a deterministic modified treatment policy (Haneuse and Rotnitzky 2013; D\'iaz et al. 2023) that, for $p=1$, preserves the rank of each unit within its group (Section~S3.A).

\indent The MSD coupling also limits the extrapolation required by the covariate-specific effects, which evaluate $f_A$ and $f_B$ at hybrid covariate vectors that may lie away from the observed covariate vectors of either group. We let $|x|_{\mathrm{st}}:=\{\sum_{j=1}^p(x_j/s_j)^2\}^{1/2}$ denote the standardized Euclidean norm of $x\in\mathbb{R}^p$, so that $c(x_A,x_B)=|x_A-x_B|_{\mathrm{st}}^2$, and $W(P_A,P_B):=[\mathbb{E}_{\pi^\star}\{c(X_A,X_B)\}]^{1/2}$ the corresponding 2-Wasserstein distance between $P_A$ and $P_B$. The density ratios $w_{g,H}^\pi:=\mathrm{d}Q_{\Omega(H)}^\pi/\mathrm{d}P_g$, for $g\in\{A,B\}$ and $H\subseteq[p]$, characterize hybrid overlap and govern the variance of the DR estimators (Section~\ref{sec:estimation}).

\begin{proposition}[Proximity and hybrid overlap]\label{prop:extrapolation}
\leavevmode
\begin{enumerate}[label=(\roman*)]
\item \emph{Proximity.} For any coupling $\pi$, $H\subseteq[p]$, $g\in\{A,B\}$, and $u:\mathbb{R}^p\to\mathbb{R}$ that is $L$-Lipschitz with respect to $|\cdot|_{\mathrm{st}}$,
\begin{equation*}
\bigl|\mathbb{E}_\pi\{u(X_{\Omega(H)})\}-\mathbb{E}_{P_g}\{u(X)\}\bigr|
\le
L\,\bigl[\mathbb{E}_\pi\{c(X_A,X_B)\}\bigr]^{1/2},
\end{equation*}
and the bound is minimized over couplings by $\pi^\star$, at which it equals $LW(P_A,P_B)$.
\item \emph{Hybrid overlap at coincidence.} If $P_A=P_B=P$, then $w_{g,H}^{\pi^\star}\equiv1$ for every $g\in\{A,B\}$ and $H\subseteq[p]$. Under the independence coupling, $w_{g,H}^{\pi^{\mathrm{ind}}}=\mathrm{d}(P_H\otimes P_{H^c})/\mathrm{d}P$ whenever this density ratio exists, where $P_H$ and $P_{H^c}$ denote the distributions of $X_H$ and $X_{H^c}$ under $P$, and
\begin{equation*}
\mathbb{E}_P\bigl\{(w_{g,H}^{\pi^{\mathrm{ind}}})^2\bigr\}
=
1+\chi^2\bigl(P_H\otimes P_{H^c}\,\|\,P\bigr)\ge1,
\end{equation*}
where $\chi^2$ denotes the chi-squared divergence, with equality if and only if $X_H\indep X_{H^c}$ under $P$.
\end{enumerate}
The proof is given in Section~S3.B.
\end{proposition}

\indent Applied to a Lipschitz estimation error $u=\hat f_g-f_g$, part (i) shows that the mean error at hybrid covariate vectors differs from that at observed covariate vectors by at most a multiple of the root expected switching cost, which the MSD coupling minimizes. By part (ii), when the covariate distributions coincide, the density ratios of the MSD coupling are identically one. Those of the independence coupling, in contrast, inflate the variance of the DR corrections according to the dependence among covariates within groups, and they can have an infinite second moment under moderate correlation (Section~S3.B). For $P_A\neq P_B$, Section~S3.C gives sufficient conditions for hybrid overlap under the MSD coupling.

\section{Doubly Robust Estimation}
\label{sec:estimation}

By Eqs.~\eqref{eq:aggregate}, \eqref{eq:gamma-j}, and \eqref{eq:link-effects}, it suffices to estimate the cross-evaluated means $\mu_{r\mid s}$ and the hybrid means $m_g(H)$. With flexible machine-learning fits, plug-in estimators of these means have a first-order regularization bias that precludes root-$n$ inference (Chernozhukov et al. 2018). Our DR estimators remove this bias by adding to the plug-in estimate a weighted average of outcome-model residuals, a correction that also keeps them consistent if either the outcome or the membership model is correctly specified (Bang and Robins 2005). Throughout this section, $\pi=\pi^\star$; we write $w_{g,H}:=w_{g,H}^{\pi^\star}$ and $\Gamma_{h,j}:=\Gamma_{h,j}^{\pi^\star}$ and drop $h$ for the identity link.

\subsection{Nuisance and Influence Functions}
\label{sec:nuisance}

\noindent \textbf{Outcome and membership models.} The outcome models are the predictor functions $f_A$ and $f_B$. The group-membership model is the propensity score $e$, with $e_A:=e$ and $e_B:=1-e$. It determines the density ratios between the endpoint covariate distributions, $w_{r\mid s}:=\mathrm{d}P_s/\mathrm{d}P_r=\varrho_re_s/(\varrho_se_r)$ for $r,s\in\{A,B\}$. For the hybrid covariate distributions, the hybrid-membership model $\eta_{g,H}(x)$ is the probability that a covariate vector $x$ was drawn from $Q_{\Omega(H)}$ rather than from $P_g$ in a pooled sample with equal shares, so that $w_{g,H}=\eta_{g,H}/(1-\eta_{g,H})$ (Bickel et al. 2009). At the endpoints, $w_{A,[p]}=w_{B,\emptyset}=1$, $w_{A,\emptyset}=w_{A\mid B}$, and $w_{B,[p]}=w_{B\mid A}$, so the hybrid-membership models reduce to the group-membership model. For the covariate-specific effects, we define, for $g\in\{A,B\}$ and $j\in[p]$, the Riesz representers
\begin{equation}\label{eq:riesz}
\alpha_{h,g,j}(x)
:=
\sum_{H\subseteq[p]\setminus\{j\}}
\kappa_{|H|}
\bigl\{
h'\bigl(m_g(H\cup\{j\})\bigr)\,w_{g,H\cup\{j\}}(x)
-
h'\bigl(m_g(H)\bigr)\,w_{g,H}(x)
\bigr\}.
\end{equation}

\begin{lemma}[Influence functions]\label{lem:if}
Suppose that the density ratios $w_{r\mid s}$ and $w_{g,H}$ are bounded. Then, in the nonparametric model for $O$, the following hold.
\begin{enumerate}[label=(\roman*)]
\item For $r\neq s$, the efficient influence function of $\mu_{r\mid s}$ is
\begin{equation*}
\phi_{r\mid s}(O)
=
\frac{\one\{G=s\}}{\varrho_s}\bigl\{f_r(X)-\mu_{r\mid s}\bigr\}
+
\frac{\one\{G=r\}}{\varrho_r}\,w_{r\mid s}(X)\bigl\{Y-f_r(X)\bigr\},
\end{equation*}
and that of $\mu_{s\mid s}$ is $\phi_{s\mid s}(O)=\varrho_s^{-1}\one\{G=s\}(Y-\mu_{s\mid s})$.
\item The efficient influence functions $\phi_{\Lambda_h}$ and $\phi_{\Gamma_h}$ of $\Lambda_h$ and $\Gamma_h$ are obtained from the expressions for $\Lambda_h$ and $\Gamma_h$ in Eq.~\eqref{eq:link-effects} by replacing each $h(\mu_{r\mid s})$ with $h'(\mu_{r\mid s})\phi_{r\mid s}$; their sum, $h'(\mu_{A\mid A})\phi_{A\mid A}-h'(\mu_{B\mid B})\phi_{B\mid B}$, is the efficient influence function of $\Delta_h$.
\item With $P_A$, $P_B$, and the hybrid covariate distributions $Q_{\Omega(H)}$ held fixed as integrating measures, the influence function of $m_g(H)$ is
\begin{equation*}
\phi_{g,H}(O):=\frac{\one\{G=g\}}{\varrho_g}\,w_{g,H}(X)\bigl\{Y-f_g(X)\bigr\},
\end{equation*}
and that of $\Gamma_{h,j}$ is
\begin{equation*}
\xi_{h,j}(O)
:=
\frac12\sum_{g\in\{A,B\}}
\frac{\one\{G=g\}}{\varrho_g}\,
\alpha_{h,g,j}(X)\bigl\{Y-f_g(X)\bigr\},
\qquad j\in[p].
\end{equation*}
\end{enumerate}
The proof is given in Section~S4.A.
\end{lemma}

\indent Part (i) is the efficient influence function of a counterfactual mean (Hahn 1998), and part (ii) follows by the delta method. Part (iii) holds the integrating measures fixed, in line with the coupling-conditional targets of Section~\ref{sec:asymptotics}.

\subsection{Cross-Fitted Estimators}
\label{sec:crossfit}

\noindent \textbf{Cross-fitting.} We partition $\{1,\dots,n\}$ into $K$ folds $\mathcal{I}_1,\dots,\mathcal{I}_K$, stratified by group so that each fold contains $n_g/K$ units of group $g$, up to rounding, and we let $\mathcal{I}_{g,k}:=\{i\in\mathcal{I}_k:G_i=g\}$ and $n_{g,k}:=|\mathcal{I}_{g,k}|$. For each $k$, the nuisance estimators $\hat f_g^{(-k)}$ and $\hat e^{(-k)}$ are fitted on the units outside $\mathcal{I}_k$ (Chernozhukov et al. 2018), whereas the hybrid weights $\hat w_{g,H}^{(k)}$ (constructed below) may also use the covariates of fold $k$, but not its responses, which suffices for Theorem~\ref{thm:specific} (Section~S4.C).\\
\noindent \textbf{Targeted means.} For fold $k$, group $g$, a discrete target distribution $D$ supported on covariate vectors constructed from fold $k$, and a residual-weight function $\omega$, we define the targeted mean
\begin{equation}\label{eq:targeted}
\begin{aligned}
\mathcal{T}_k(g,D,\omega)
&:=
\int\psi^{-1}\bigl\{\psi\bigl(\hat f_g^{(-k)}(z)\bigr)+\hat t\bigr\}\,\mathrm{d}D(z),\\
&\qquad\text{where}\quad
\sum_{i\in\mathcal{I}_{g,k}}
\omega(X_i)\Bigl[Y_i-\psi^{-1}\bigl\{\psi\bigl(\hat f_g^{(-k)}(X_i)\bigr)+\hat t\bigr\}\Bigr]=0,
\end{aligned}
\end{equation}
with the fluctuation link $\psi$ the identity for continuous responses, and for binary responses either the identity (risk-difference scale) or the logit. With the identity, $\hat t$ is the $\omega$-weighted mean residual and $\mathcal{T}_k$ is an augmented inverse-probability-weighted estimator (Robins et al. 1994). With the logit, $\hat t$ is the intercept of a weighted logistic regression of $Y$ on the offset $\psi(\hat f_g^{(-k)})$, a targeted maximum likelihood update (van der Laan and Rubin 2006) that keeps the estimate in $(0,1)$, as required by the log and logit links. Either update sets the weighted residual term of the influence functions in Lemma~\ref{lem:if} to zero.\\
\noindent \textbf{Aggregate effects.} With $\widehat P_{s,k}$ the empirical covariate distribution of $\mathcal{I}_{s,k}$ and $\hat w_{r\mid s}^{(-k)}:=(n_r/n_s)\,\hat e_s^{(-k)}/\hat e_r^{(-k)}$, we define $\tilde\mu_{r\mid s}:=K^{-1}\sum_{k=1}^K\mathcal{T}_k(r,\widehat P_{s,k},\hat w_{r\mid s}^{(-k)})$ for $r,s\in\{A,B\}$, with $\hat w_{s\mid s}^{(-k)}\equiv1$, so that $\tilde\mu_{s\mid s}=\bar Y_s$ when the folds have equal group sizes. Substituting $\tilde\mu_{r\mid s}$ into Eq.~\eqref{eq:link-effects} gives $\hat\Lambda_h$ and $\hat\Gamma_h$, with $\hat\Lambda_h+\hat\Gamma_h=\hat\Delta_h:=h(\tilde\mu_{A\mid A})-h(\tilde\mu_{B\mid B})$ exactly.\\
\noindent \textbf{Covariate-specific effects.} For each fold $k$, the empirical MSD coupling $\hat\pi^{(k)}=(\hat\pi^{(k)}_{ii'})$, with $i\in\mathcal{I}_{A,k}$ and $i'\in\mathcal{I}_{B,k}$, minimizes $\sum_{i,i'}\pi_{ii'}\,c(X_i,X_{i'})$ over the nonnegative matrices with row sums $1/n_{A,k}$ and column sums $1/n_{B,k}$, with the scales in Eq.~\eqref{eq:cost} computed from the full sample and ties broken by maximal entropy, which treats the two groups symmetrically (Section~S5). We let $\widehat Q_{\Omega(H)}^{(k)}:=\sum_{i,i'}\hat\pi^{(k)}_{ii'}\,\delta_{X_{\Omega(H)}(i,i')}$ denote the empirical hybrid covariate distribution, where $X_{\Omega(H)}(i,i')$ takes the coordinates in $H$ from $X_i$ and those in $H^c$ from $X_{i'}$, and $\delta_z$ is the point mass at $z$. The targeted hybrid means are $\tilde m_g(H):=K^{-1}\sum_{k=1}^K\mathcal{T}_k(g,\widehat Q_{\Omega(H)}^{(k)},\hat w_{g,H}^{(k)})$, where $\hat w_{g,H}^{(k)}$ equals the endpoint weights for $H\in\{\emptyset,[p]\}$. Because $\hat\pi^{(k)}$ has marginals $\widehat P_{A,k}$ and $\widehat P_{B,k}$, $\tilde m_g(\emptyset)=\tilde\mu_{g\mid B}$ and $\tilde m_g([p])=\tilde\mu_{g\mid A}$. The exact covariate-specific allocation is
\begin{equation*}
\hat\Gamma_{h,j}
:=
\sum_{H\subseteq[p]\setminus\{j\}}
\kappa_{|H|}\,
\frac12\sum_{g\in\{A,B\}}
\Bigl[h\bigl(\tilde m_g(H\cup\{j\})\bigr)-h\bigl(\tilde m_g(H)\bigr)\Bigr],
\qquad j\in[p].
\end{equation*}
For larger $p$, the approximate allocation $\hat\Gamma_{h,j}^{(R)}$ averages the marginal contributions of $j$ over $R$ uniformly random permutations of $[p]$ (Castro et al. 2009; Section~S5.A). In either case, the marginal contributions telescope and the endpoint values are shared with the aggregate estimators, so that $\sum_{j=1}^p\hat\Gamma_{h,j}=\hat\Gamma_h$ exactly, for any $K$ and $R$.\\
\noindent \textbf{Hybrid weights.} For intermediate $H$, we estimate $w_{g,H}$ by exponential tilting, a calibration estimator of density ratios (Hainmueller 2012; Zhao and Percival 2017). With $\mathbb{P}_{g,k}$ the empirical average over $\mathcal{I}_{g,k}$ and $b(x)$ a vector of standardized basis functions, either the covariates (linear basis) or the covariates with their squares and pairwise products (quadratic basis), we set $\hat w_{g,H}^{(k)}(x):=\exp\{\hat\gamma^\top b(x)\}/\mathbb{P}_{g,k}\exp(\hat\gamma^\top b)$, where $\hat\gamma$ minimizes the convex function $\log\mathbb{P}_{g,k}\exp(\gamma^\top b)-\gamma^\top\widehat Q_{\Omega(H)}^{(k)}b+\lambda|\gamma|^2/2$ with $\lambda=1/n_{g,k}$. The weights balance $b$ between $\mathcal{I}_{g,k}$ and the empirical hybrid distribution up to $\lambda\hat\gamma$, so that the DR correction removes, up to this term, the part of the outcome-model error that is linear in $b$; they are consistent when $\log w_{g,H}$ is linear in $b$ (Section~S5.C). Alternatively, $\eta_{g,H}$ can be estimated by a single hybrid-membership classifier with the coalition indicator as an additional input (Section~S5.B).\\
\noindent \textbf{Computation.} Section~S5 summarizes the procedure (Algorithm~S1) and its computational cost. We recommend reporting the distribution of $\hat e$ and the effective sample size (ESS) $(\sum_i\hat w_{g,H}^{(k)}(X_i))^2/\sum_i\hat w_{g,H}^{(k)}(X_i)^2$ of the estimated weights over $\mathcal{I}_{g,k}$, relative to $n_{g,k}$.

\subsection{Asymptotic Properties}
\label{sec:asymptotics}

We let $\|\cdot\|_{P_g}$ denote the $L_2(P_g)$ norm and write $\nu u:=\int u\,\mathrm{d}\nu$ for a measure $\nu$ and a function $u$.

\begin{assumption}[Regularity]\label{ass:regularity}
For $g\in\{A,B\}$, $r\neq s$, $k=1,\dots,K$, and every $H\subseteq[p]$ used in the allocation, the following hold.
\begin{enumerate}[label=(\roman*)]
\item \emph{Strong overlap.} For some $\varpi\in(0,1/2)$, $\varpi\le e(x)\le1-\varpi$ and $w_{g,H}\le1/\varpi$, and the estimated weights are bounded by a constant with probability tending to one.
\item \emph{Rates.} $\|\hat f_g^{(-k)}-f_g\|_{P_g}=o_p(1)$, $\|\hat w_{r\mid s}^{(-k)}-w_{r\mid s}\|_{P_r}=o_p(1)$, and $\|\hat f_r^{(-k)}-f_r\|_{P_r}\|\hat w_{r\mid s}^{(-k)}-w_{r\mid s}\|_{P_r}=o_p(n^{-1/2})$; for the covariate-specific effects, also $\|\hat w_{g,H}^{(k)}-w_{g,H}\|_{g,k}=o_p(1)$ and $\|\hat f_g^{(-k)}-f_g\|_{P_g}\|\hat w_{g,H}^{(k)}-w_{g,H}\|_{g,k}=o_p(n^{-1/2})$, where $\|\cdot\|_{g,k}$ is the empirical $L_2$ norm over $\mathcal{I}_{g,k}$.
\item \emph{Hybrid equicontinuity.} $\bigl(\widehat Q_{\Omega(H)}^{(k)}-Q_{\Omega(H)}\bigr)\bigl(\tilde f_{g,H}^{(-k)}-f_g\bigr)=o_p(n^{-1/2})$, where $\tilde f_{g,H}^{(-k)}:=\psi^{-1}\{\psi(\hat f_g^{(-k)})+\hat t\}$ is the targeted fit in $\mathcal{T}_k(g,\widehat Q_{\Omega(H)}^{(k)},\hat w_{g,H}^{(k)})$ (which may be replaced by $\hat f_g^{(-k)}$ for the identity fluctuation), and $\int f_g\,\mathrm{d}\widehat Q_{\Omega(H)}^{(k)}\to m_g(H)$ in probability for links other than the identity.
\item \emph{Moments and boundedness.} $\varsigma_g^2(x):=\operatorname{Var}(Y\mid X=x,G=g)$ and $\mathbb{E}(Y^4\mid X=x,G=g)$ are bounded; for the logit fluctuation, $f_g$ and $\hat f_g^{(-k)}$ take values in $[\varpi,1-\varpi]$; and, for links other than the identity, the cross-evaluated and hybrid means lie in a compact subset of $\mathcal{U}$.
\end{enumerate}
\end{assumption}

\begin{theorem}[Aggregate effects]\label{thm:aggregate}
Under Assumption~\ref{ass:regularity}(i), (ii), and (iv),
\begin{equation*}
\sqrt n
\begin{pmatrix}
\hat\Lambda_h-\Lambda_h\\
\hat\Gamma_h-\Gamma_h
\end{pmatrix}
=
\frac{1}{\sqrt n}\sum_{i=1}^n
\begin{pmatrix}
\phi_{\Lambda_h}(O_i)\\
\phi_{\Gamma_h}(O_i)
\end{pmatrix}
+o_p(1)
\rightsquigarrow
\mathcal{N}\bigl(0,V_h^{\mathrm{agg}}\bigr),
\end{equation*}
where $V_h^{\mathrm{agg}}$ is the covariance matrix of $(\phi_{\Lambda_h},\phi_{\Gamma_h})$, the nonparametric efficiency bound, which is consistently estimated by the empirical covariance of the estimated influence functions. Moreover, for $r\neq s$, $\tilde\mu_{r\mid s}$ is consistent if either $\hat f_r^{(-k)}$ or $\hat e^{(-k)}$ is consistent and the other converges in $L_2(P_r)$ to a fixed limit that satisfies the bounds in Assumption~\ref{ass:regularity}(i). The proof is given in Section~S4.B.
\end{theorem}

\indent Because the MSD coupling is estimated within each fold, we take as the target the coupling-conditional covariate-specific effects $\tilde\Gamma_{h,j}$, data-adaptive target parameters (Hubbard et al. 2016) defined as $\Gamma_{h,j}$ in Eq.~\eqref{eq:link-effects} with $m_g(H)$ replaced by $K^{-1}\sum_{k=1}^K\int f_g\,\mathrm{d}\widehat Q_{\Omega(H)}^{(k)}$. That is, $\tilde\Gamma_{h,j}$ is the covariate-specific effect of the MSD-induced intervention realized on the observed covariate vectors, with the true predictor functions. Because $\widehat Q_{\Omega(H)}^{(k)}$ pairs observed covariate vectors of the two groups, $\tilde\Gamma_{h,j}$ is well defined when $P_{A,H}\otimes P_{B,H^c}\ll P_g$ for every $g$ and $H$, where $P_{A,H}$ and $P_{B,H^c}$ are the distributions of $X_{A,H}$ and $X_{B,H^c}$.

\begin{theorem}[Covariate-specific effects]\label{thm:specific}
Under Assumption~\ref{ass:regularity}, the following hold.
\begin{enumerate}[label=(\roman*)]
\item For $j\in[p]$,
\begin{equation*}
\sqrt n\bigl(\hat\Gamma_{h,j}-\tilde\Gamma_{h,j}\bigr)
=
\frac{1}{\sqrt n}\sum_{i=1}^n\xi_{h,j}(O_i)+o_p(1),
\end{equation*}
where $\xi_{h,j}$ is given in Lemma~\ref{lem:if}(iii). Conditionally on $\{(G_i,X_i)\}_{i=1}^n$, the leading term has mean zero, and $\sqrt n(\hat\Gamma_{h,1}-\tilde\Gamma_{h,1},\dots,\hat\Gamma_{h,p}-\tilde\Gamma_{h,p})^\top\rightsquigarrow\mathcal{N}(0,V_h^{\mathrm{cs}})$ with
\begin{equation*}
(V_h^{\mathrm{cs}})_{jj'}
=
\frac14\sum_{g\in\{A,B\}}
\frac{1}{\varrho_g}\,
\mathbb{E}\bigl\{\alpha_{h,g,j}(X)\,\alpha_{h,g,j'}(X)\,\varsigma_g^2(X)\mid G=g\bigr\}.
\end{equation*}
\item For $j\in[p]$, $\hat\Gamma_{h,j}-\tilde\Gamma_{h,j}\to0$ in probability if, for each $g$ and $H$, either $\hat f_g^{(-k)}$ or $\hat w_{g,H}^{(k)}$ is consistent and the other converges, in the norm of Assumption~\ref{ass:regularity}(ii), to a fixed bounded limit, with positive $P_g$-mean in the case of the weights, provided that $\bigl(\widehat Q_{\Omega(H)}^{(k)}-Q_{\Omega(H)}\bigr)\bigl(\tilde f_{g,H}^{(-k)}-f_g\bigr)\to0$ in probability.
\end{enumerate}
The proof is given in Section~S4.C.
\end{theorem}

\indent Under approximate allocation, Theorem~\ref{thm:specific} holds conditionally on the sampled permutations, with $\kappa_{|H|}$ in $\tilde\Gamma_{h,j}$ and Eq.~\eqref{eq:riesz} replaced by the relative frequency with which $H$ is the set of covariates preceding $j$ in these permutations. Condition (iii) of Assumption~\ref{ass:regularity} holds under conditions (i) and (ii) for $H\in\{\emptyset,[p]\}$. Section~S4.D gives sufficient conditions for intermediate $H$, as well as conditions, including the uniqueness of $\pi^\star$, under which $\tilde\Gamma_{h,j}$ converges to $\Gamma_{h,j}$. Because the limit in Theorem~\ref{thm:specific}(i) is joint over $j$, simultaneous intervals for $\tilde\Gamma_{h,1},\dots,\tilde\Gamma_{h,p}$ follow from the quantile of $\max_j|Z_j|$, where $Z$ is normal with the estimated correlation matrix of $(\hat\Gamma_{h,j})_j$ (Hothorn et al. 2008). Step-down adjusted $p$-values follow from the same distribution (Romano and Wolf 2005; Section~S5.E).

\section{Simulation Studies}
\label{sec:simulation}

Four simulation studies examine the results of Sections~\ref{sec:causal} and \ref{sec:estimation}: identification (Study~1), the MSD coupling (Study~2), and the DR estimators of the aggregate (Study~3) and covariate-specific (Study~4) effects. Section~S6 gives the full designs and numerical results.

\subsection{Simulation Settings}
\label{sec:sim-design}

\noindent \textbf{Data-generating process.} We let $G\sim\mathrm{Bernoulli}(\varrho_A)$ and $X\mid G=g\sim\mathcal{N}_p(\mu_{X_g},\Sigma_{X_g})$, with $\mu_{X_B}=0$, $\mu_{X_A}=\delta\one_p$, and $(\Sigma_{X_g})_{jj'}=\rho^{|j-j'|}$, where $\one_p$ is the $p$-vector of ones. With
\begin{equation}\label{eq:sim-outcome}
\upsilon_B(x):=x_1+0.5x_2^2+0.5x_1x_3+\sin(x_4)+0.2\sum_{j=5}^px_j,
\qquad
\upsilon_A(x):=\upsilon_B(x)+0.5+0.5x_1+0.5x_2x_3,
\end{equation}
continuous responses are $Y=\upsilon_G(X)+\varepsilon$ with $\varepsilon\sim\mathcal{N}(0,1)$. Binary responses satisfy $\mathbb{P}(Y=1\mid X,G)=\operatorname{expit}\{\upsilon_G(X)-\upsilon_0\}$, where $\operatorname{expit}(a):=1/\{1+\exp(-a)\}$ and $\upsilon_0$ is chosen so that $\mu_{Y_B}=0.3$. Because $\bar f$ is nonadditive, the covariate-specific effects depend on the coupling. Unless stated otherwise, $n=2{,}000$, $p=4$, $\varrho_A=0.5$, $\delta=0.5$, $\rho=0.5$, and the response is continuous.\\
\noindent \textbf{True values.} True values were obtained in closed form or by Monte Carlo integration (Section~S6.B), and the coupling-conditional targets $\tilde\Gamma_{h,j}$ from the realized empirical couplings in each replicate.\\
\noindent \textbf{Estimators.} We compared the cross-fitted DR estimators ($K=5$) with plug-in and normalized inverse-probability-weighted (IPW) estimators based on the same nuisance estimators, and with the DR estimators based on the true density ratios (DR-oracle). The nuisance functions were estimated by correctly specified parametric models, by misspecified parametric models (linear outcome models and linear logistic membership models), or by the super learner (van der Laan et al. 2007), which is used unless stated otherwise. The hybrid density ratios were estimated by exponential tilting with the quadratic basis for $p=4$ and the linear basis for $p\ge10$. For binary responses, we used the logit fluctuation in Eq.~\eqref{eq:targeted}.\\
\noindent \textbf{Performance measures.} For each setting, we generated 200 replicates. We report the bias, the root mean squared error (RMSE), the ratio of the mean estimated standard error to the empirical standard deviation, and the coverage of 95\% Wald intervals, whose Monte Carlo standard error is about 1.5 percentage points. Hybrid weights are summarized by ESS$/n_{g,k}$, averaged over folds (Section~\ref{sec:crossfit}).\\
\noindent \textbf{Study 1: identification.} We introduced an unmeasured variable $U$ with strength $\lambda_U\in\{0,0.25,0.5,1\}$ that violates exchangeability. Under Regime~I, $U$ affects group membership and the potential outcomes. Under Regime~II, it confounds the relationship between $X_1$ and the response within groups. Correctly specified nuisance models isolate identification from estimation.\\
\noindent \textbf{Study 2: MSD coupling.} We compared the MSD and independence couplings for $\rho\in\{0,0.5,0.8\}$ and $\delta\in\{0,0.5,1\}$. At $\delta=0$, the MSD coupling has unit weights (Proposition~\ref{prop:extrapolation}(ii)), whereas the weights of the independence coupling deteriorate as $\rho$ increases. We report the ESS of the true and estimated hybrid weights and the RMSE of $\hat\Gamma_j$.\\
\noindent \textbf{Study 3: aggregate effects.} The propensity score has a quadratic logit, so that the linear logistic membership model is misspecified. We crossed five nuisance specifications (both models correct, only the outcome model correct, only the membership model correct, both misspecified, and the super learner) with $n\in\{500,1{,}000,2{,}000\}$, for continuous responses and for binary responses with the identity, log, and logit links.\\
\noindent \textbf{Study 4: covariate-specific effects.} We crossed $p\in\{4,10,20\}$ with the three sample sizes, for continuous responses and for binary responses with the logit link, using exact allocation for $p\le10$ and approximate allocation for $p=20$. We compared exponential tilting with the true density ratios and, for continuous responses, with a single hybrid-membership classifier (Section~\ref{sec:crossfit}). With equal covariance matrices, the log hybrid density ratios are linear in $x$ under the MSD coupling, so the linear basis is correctly specified.

\subsection{Simulation Results}
\label{sec:sim-results}

\begin{figure}[tp]
\centering
\includegraphics[width=\linewidth]{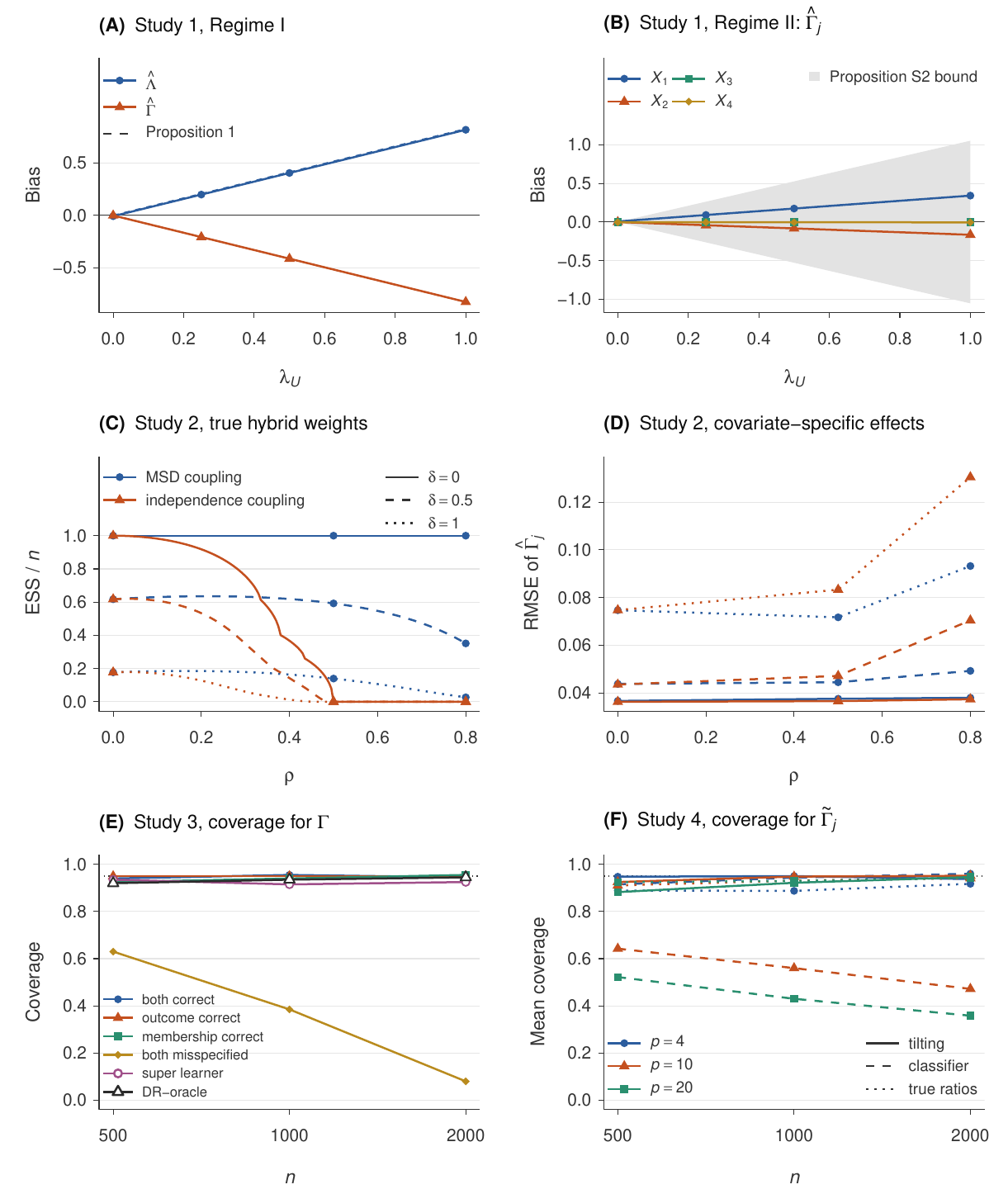}
\caption{Simulation results. (A) Bias of $\hat\Lambda$ and $\hat\Gamma$ under Regime~I and the bias predicted by Proposition~\ref{prop:bias} (dashed), which nearly coincide; the $\pm2$ Monte Carlo standard errors are smaller than the symbols. (B) Bias of $\hat\Gamma_j$ under Regime~II; the shaded band is the bound of Proposition~S2. (C) Effective sample size of the true hybrid weights as a fraction of $n$, averaged over groups and intermediate coalitions; zero means an infinite second moment. (D) Root mean squared error of $\hat\Gamma_j$, with symbols and line types as in (C). (E) Coverage of 95\% intervals for $\Gamma$ by nuisance specification. (F) Mean coverage of 95\% intervals for $\tilde\Gamma_j$ by estimator of the hybrid density ratios. Panels (E) and (F) are for continuous responses; the dotted line marks 0.95.}
\label{fig:sim}
\end{figure}

\noindent \textbf{Identification.} With $\lambda_U=0$, the DR estimates of $\Lambda$ and $\Gamma$ had negligible bias under both regimes, with coverage between 0.925 and 0.970 (Figure~\ref{fig:sim}(A); Table~S1). Under Regime~I with $\lambda_U>0$, the biases of $\hat\Lambda$ and $\hat\Gamma$ were of equal size and opposite sign and agreed with Proposition~\ref{prop:bias} to within 0.01. Under Regime~II, the biases of $\hat\Gamma_j$ were confined to $X_1$ and $X_2$, were close to the population biases, and were within the bound of Proposition~S2 (Figure~\ref{fig:sim}(B)). The intervals for the coupling-conditional targets $\tilde\Gamma_j$ had mean coverage between 0.938 and 0.958.\\
\noindent \textbf{MSD coupling.} The true hybrid weights deteriorated faster with $\rho$ under the independence coupling (Figure~\ref{fig:sim}(C)). Their ESS$/n$, $1/\mathbb{E}_{P_g}(w_{g,H}^2)$, averaged over groups and intermediate coalitions, was one under the MSD coupling at $\delta=0$ and 0.03--0.62 for $\delta>0$, whereas under the independence coupling their second moment was infinite for every intermediate coalition when $\rho\ge0.5$. The estimated weights followed the same pattern: at $\delta=0$, their mean ESS$/n_{g,k}$ was 0.89--0.93 under the MSD coupling, against 0.38 and 0.05 under the independence coupling for $\rho=0.5$ and 0.8 (Table~S2). The RMSEs of $\hat\Gamma_j$ were similar under the two couplings for $\delta=0$ or $\rho=0$; for $\rho=0.8$ and $\delta>0$, they were about 40\% larger under the independence coupling (Figure~\ref{fig:sim}(D)).\\
\noindent \textbf{Aggregate effects.} The DR estimators had small bias whenever at least one nuisance model was correct (Tables~S4 and S5), whereas the plug-in and IPW estimators were biased when their own nuisance model was misspecified (biases of $-0.25$ and $-0.31$ for $\Gamma$ with continuous responses and $n=2{,}000$). With both models misspecified, the DR estimators of $\Lambda$ and $\Gamma$ were biased, with coverage of 0.08--0.70 at $n=2{,}000$. With the super learner, the coverage for $\Lambda$ and $\Gamma$ was between 0.91 and 0.955 in all settings (Figure~\ref{fig:sim}(E)), and, with both models correct, $n$ times the empirical variance was between 0.83 and 1.29 times the corresponding diagonal element of $V_h^{\mathrm{agg}}$.\\
\noindent \textbf{Covariate-specific effects.} With exponential tilting, the intervals for $\tilde\Gamma_{h,j}$ had mean coverage between 0.92 and 0.97 in all settings except continuous responses with $p=20$ and $n=500$, where it was 0.88; it rose to 0.92 and 0.95 at $n=1{,}000$ and $2{,}000$ (Figure~\ref{fig:sim}(F); Table~S6). Section~S6.C compares the tilting weights with the true density ratios and with a single classifier, which estimated the density ratios poorly for $p\ge10$. As expected, the intervals do not cover the population values $\Gamma_{h,j}$ at the nominal level, because they do not include the variability of $\tilde\Gamma_{h,j}-\Gamma_{h,j}$ (Section~\ref{sec:asymptotics}; Table~S6).

\FloatBarrier
\section{Real Data Applications}
\label{sec:application}

\begin{figure}[tp]
\centering
\includegraphics[width=0.92\linewidth]{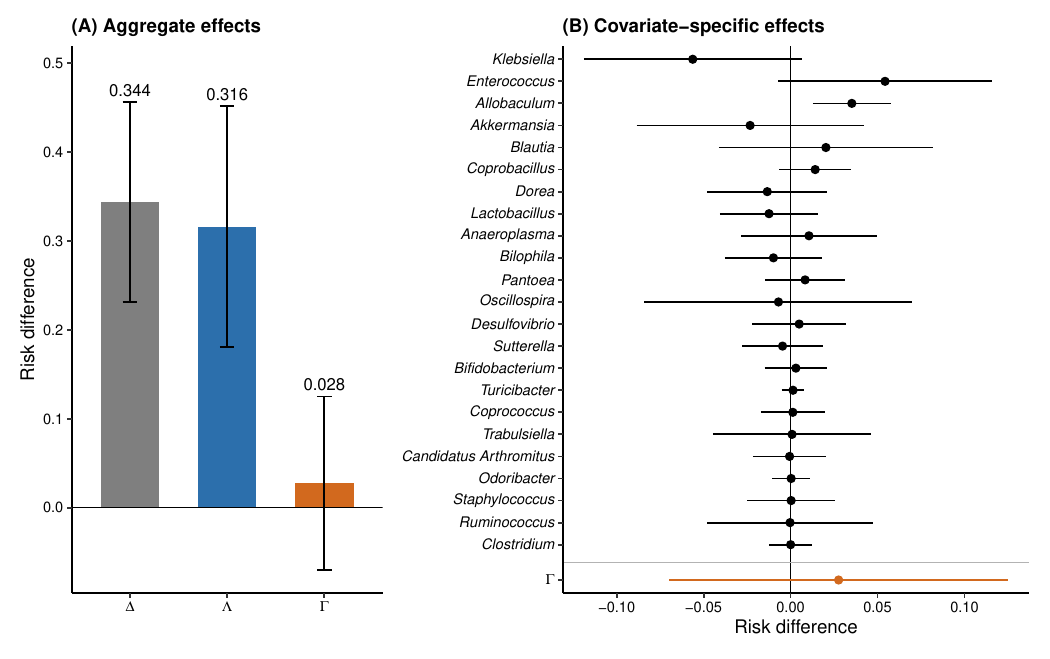}
\caption{Effects of tylosin on type~1 diabetes (T1D) risk in male non-obese diabetic (NOD) mice (risk difference, tylosin minus control), with 95\% confidence intervals. (A) Total effect $\Delta$, interventional direct effect $\Lambda$, and interventional indirect effect $\Gamma$. (B) Covariate-specific effects $\Gamma_j$ of the 23 genera, ordered by $|\hat\Gamma_j|$, and their sum $\Gamma$.}
\label{fig:application}
\end{figure}

\noindent \textbf{Data.} We applied the methods to gut microbiome data from non-obese diabetic (NOD) mice randomized to the macrolide antibiotic tylosin ($A$) or to a control condition ($B$), with type~1 diabetes (T1D) as the response (Zhang et al. 2018). We used the $n_A=124$ and $n_B=121$ samples with at least 5,000 reads from male mice, in which early-life macrolide exposure accelerates T1D (Livanos et al. 2016; Zhang et al. 2018). The covariates were the $p=23$ genera with a mean relative abundance of at least 0.001, in centered log-ratio (CLR) coordinates (Aitchison 1986).\\
\noindent \textbf{Causal reading.} Because the exposure was randomized and the microbiome was measured after it, the genera act as mediators. Randomization supports condition (ii) of Assumption~\ref{ass:regime3}, whereas condition (iii) requires that the genus composition and T1D have no unmeasured common causes within each group. Under Assumption~\ref{ass:regime3}(i)--(iv), $\Delta$ is the total effect of tylosin on T1D risk and $\Lambda$ and $\Gamma$ are its interventional direct and indirect effects (Corollary~\ref{cor:regime3}(i)). Under the additional condition of Corollary~\ref{cor:regime3}(iii), $\Gamma_j$ attributes the interventional indirect effect across genera.\\
\noindent \textbf{Estimation.} The nuisance functions were estimated by a super learner (van der Laan et al. 2007) that combined logistic regression, a generalized additive model, a random forest, and gradient boosting, and the hybrid density ratios by exponential tilting with the linear basis (Section~\ref{sec:crossfit}). We used $K=5$ folds, the logit fluctuation, and $R=200$ permutations; Section~S7 gives the details.\\
\noindent \textbf{Results.} The T1D risk was 0.815 under tylosin and 0.471 under control. Of the total effect $\hat\Delta=0.344$ (95\% confidence interval: 0.231, 0.456), the interventional direct effect was $\hat\Lambda=0.316$ (0.181, 0.451) and the interventional indirect effect was $\hat\Gamma=0.028$ ($-0.070$, 0.125) (Figure~\ref{fig:application}(A)). The increase in T1D risk under tylosin was thus mainly a direct effect, and the aggregate indirect effect through the genus composition was small.\\
\indent Among the 23 genera, the interval for the covariate-specific effect excluded zero only for \textit{Allobaculum}, with $\hat\Gamma_j=0.035$ (0.013, 0.058) (Figure~\ref{fig:application}(B)). Its simultaneous interval over the 23 genera (Section~\ref{sec:asymptotics}) also excluded zero, with a step-down adjusted $p$-value of 0.043 (Table~S9). \textit{Allobaculum} had a mean relative abundance of 0.38\% under control and was nearly absent under tylosin, so that 3.5 percentage points of the increase in T1D risk were attributed to this change. The direction accords with reports that \textit{Allobaculum}, a genus producing short-chain fatty acids, is less abundant in diabetes-prone NOD mice than in nondiabetic mice (Rosell-Mases et al. 2023). Overlap diagnostics are given in Section~S7.\\
\noindent \textbf{Additional applications.} Section~S8 gives two applications that illustrate Regimes~I and II. For 401(k) eligibility and net financial assets ($n=9{,}915$ households; Poterba et al. 1995; Chernozhukov et al. 2018), under Assumption~\ref{ass:regime1}, the average treatment effect in the balanced population was $\hat\Lambda=8.41$ thousand dollars (6.03, 10.79) of the total difference $\hat\Delta=19.56$, and the selection component $\hat\Gamma=11.15$ was attributed mainly to income and participation in individual retirement accounts. For race and mortgage denial ($n=2{,}380$ applications; Munnell et al. 1996), under Assumption~\ref{ass:regime2}, equalizing the covariate distributions removed $\hat\Gamma=0.129$ (0.096, 0.162) of the difference in denial risk $\hat\Delta=0.190$ between African American and other applicants, a reduction attributed mainly to the consumer credit score, a public bad credit record, and denial of mortgage insurance, and $\hat\Lambda=0.061$ (0.019, 0.104) remained.

\section{Discussion}
\label{sec:discussion}

We have studied when the model-agnostic decomposition of the difference in mean response between two groups has causal meaning and how its effects can be estimated and their uncertainty quantified. Reading each switch of the cooperative switching game as an intervention or a standardization, we established three identification regimes. Under these regimes, the structure and composition effects recover the treatment-effect, disparity-reduction, and interventional mediation readings, and the covariate-specific composition effects attribute the composition effect under each reading to individual covariates, without any cross-world assumption in the mediation regime. Sensitivity analyses relate the biases of these readings to violations of the exchangeability assumptions. The MSD coupling induces the covariate intervention of minimal expected switching cost and minimizes a bound on the extrapolation required by the covariate-specific effects. Finally, we proposed cross-fitted doubly robust estimators for continuous and binary responses, the latter also on the risk-ratio and odds-ratio scales, that allow machine-learning models. They are asymptotically normal for both the aggregate and coupling-conditional covariate-specific effects and efficient for the aggregate effects, with simultaneous intervals across covariates and estimates that add up exactly at both levels.\\
\indent In simulations, the estimates had negligible bias without unmeasured confounding, with biases otherwise predicted or bounded by the sensitivity analyses; the hybrid weights of the MSD coupling remained stable where those of the independence coupling deteriorated; and the estimators were doubly robust, with variances close to the efficiency bound and near-nominal coverage. In the application to a randomized experiment in NOD mice, the increase in T1D risk under tylosin was mainly a direct effect, but the covariate-specific effect of \textit{Allobaculum} was distinguishable from zero despite a small aggregate indirect effect, a pattern that a decomposition at the aggregate level alone does not show. The two additional applications illustrated the readings under Regimes~I and II.\\
\indent Future research includes couplings constructed conditionally on baseline confounders of the exposure under Regime~III; inference on the population covariate-specific effects, which would require the sampling distribution of the empirical optimal transport plan; and extensions to time-to-event responses and to longitudinal settings with time-varying exposures and covariates. Another direction is the comparison of more than two groups, for example of each group with a common reference group. Together, these extensions would broaden the range of studies in which group differences can be decomposed with causal meaning.

\section*{Supplementary Materials}

Sections~S1--S4 contain the proofs and additional theoretical results, Section~S5 the implementation details, and Sections~S6--S8 further details and results of the simulation studies and the applications.

\section*{Disclosure Statement}

The author reports there are no competing interests to declare.

\section*{Funding}

This work was supported by the National Research Foundation of Korea (NRF) grant funded by the Korean government (MSIT) (RS-2026-25477838).

\clearpage
\thispagestyle{plain}
\fancyhead[LO]{Supplementary Materials: Causal Decomposition of Group Differences}
\setcounter{section}{0}
\setcounter{equation}{0}
\setcounter{table}{0}
\setcounter{figure}{0}
\renewcommand{\thesection}{S\arabic{section}}
\renewcommand{\thesubsection}{\thesection.\Alph{subsection}}
\renewcommand{\theequation}{S\arabic{equation}}
\renewcommand{\thetable}{S\arabic{table}}
\renewcommand{\thefigure}{S\arabic{figure}}
\makeatletter
\newcommand{\smlabel}[2]{\phantomsection\def\@currentlabel{#2}\label{#1}}
\makeatother
\newcommand{\mtresult}[1]{\medskip\noindent\textbf{#1}\quad}
\renewcommand{\theHsection}{S\arabic{section}}
\renewcommand{\theHtable}{S\arabic{table}}
\renewcommand{\theHfigure}{S\arabic{figure}}
\makeatletter
\setlength{\@fptop}{0pt}
\setlength{\@fpsep}{20pt plus 1fil}
\setlength{\@fpbot}{0pt plus 1fil}
\makeatother
\renewcommand{\floatpagefraction}{0.6}
\renewcommand{\topfraction}{0.9}
\renewcommand{\textfraction}{0.1}
\AtBeginEnvironment{table}{\setlength{\tabcolsep}{3.5pt}}

\pdfbookmark[0]{Supplementary Materials}{supplementary-materials}
\makeatletter
\vbox{\hsize\textwidth\linewidth\hsize\vskip 0.1in\@toptitlebar\centering
{\LARGE\sc Supplementary Materials\par}\@bottomtitlebar}
\makeatother
\vskip 0.2in

\section{The Model-Agnostic Decomposition}\label{sm:mad}
\subsection{Notation}\label{sm:notation}
We use the notation and abbreviations of the main text, in which the MAD effects are given by Eqs.~(3)--(4), with $\sum_{H\subseteq[p]\setminus\{j\}}\kappa_{|H|}=1$. For a measure $\nu$, $\|\cdot\|_{\nu}$ is the $L_2(\nu)$ norm, $\sigma(x_A,x_B):=(x_B,x_A)$ is the transposition map, and $\sigma_{\#}\pi$ is the distribution of $\sigma(X_A,X_B)$ under $\pi$. A coupling rule is transposition equivariant if exchanging the two groups replaces the selected coupling $\pi$ by $\sigma_{\#}\pi$; the MSD coupling rule is transposition equivariant because the cost in Eq.~(5) is symmetric and ties are broken symmetrically. Expectations are assumed finite wherever they appear.

\subsection{Owen Payoffs in Hybrid-Mean Form}\label{sm:owen}
\mtresult{Lemma S1 (Owen payoffs in hybrid-mean form).}\smlabel{lem:s-owen}{S1}
\textit{For any coupling $\pi$ and any link function $h$ as in Definition~1, the Owen value of $(N,v_h^\pi)$ with respect to $\mathcal{P}=\{U_M,U_C\}$ assigns $\Lambda_h$ to $M$ and $\Gamma^\pi_{h,j}$ to $C_j$, as given in Eq.~(6), with $\Lambda_h+\Gamma_h=\Delta_h$ and $\sum_{j=1}^p\Gamma^\pi_{h,j}=\Gamma_h$.}

\begin{proof}
\indent For the identity link, the payoffs are given by Eqs.~(3)--(4) \citep{koh2026}. For a general link, $v_h^\pi$ is obtained from $v^\pi$ by replacing $m_g^\pi(H)$ and $\mu_{Y_B}$ with $h(m_g^\pi(H))$ and $h(\mu_{Y_B})$, and the same computation gives the payoffs in Eq.~(6). The two identities follow from the efficiency of the Owen value between and within the unions \citep{owen1977}.
\end{proof}

\subsection{Properties of Link-Scale MAD}\label{sm:link}
\mtresult{Proposition S1 (Properties of link-scale MAD).}\smlabel{prop:s-link}{S1}
\textit{For any link function $h$ as in Definition~1, the following hold.
\begin{enumerate}[label=(\roman*)]
\item \emph{Owen-value properties.} In addition to the two-level adding-up of Lemma~\ref{lem:s-owen}, the payoffs of $(N,v_h^\pi)$ satisfy the null-player, within-union symmetry, and linearity properties of the Owen value \citep{owen1977}.
\item \emph{Null cases.} If $f_A(x)=f_B(x)$ for $P_A$- and $P_B$-almost every $x$, then $\Lambda_h=0$. If $P_A=P_B$, then $\Gamma_h=0$; if, in addition, the coupling is selected by a transposition-equivariant rule, then $\Gamma^\pi_{h,j}=0$ for every $j\in[p]$, and, if the rule satisfies identity at coincidence, $m_g^\pi(H)$ does not depend on $H$.
\item \emph{Sign reversal under group exchange.} If the coupling is selected by a transposition-equivariant rule, exchanging groups $A$ and $B$ reverses the signs of $\Lambda_h$, $\Gamma_h$, and $\Gamma^\pi_{h,j}$ for every $j\in[p]$.
\end{enumerate}}

\begin{proof}
\indent Part (i) follows from Lemma~\ref{lem:s-owen} and the properties of the Owen value \citep{owen1977}.\\
\indent For part (ii), if $f_A=f_B$ almost everywhere under $P_A$ and $P_B$, then $\mu_{A\mid s}=\mu_{B\mid s}$ for $s\in\{A,B\}$, so $\Lambda_h=0$. If $P_A=P_B$, then $\mu_{r\mid A}=\mu_{r\mid B}$ for $r\in\{A,B\}$, so $\Gamma_h=0$. Under transposition equivariance, exchanging the identical endpoint distributions leaves them unchanged, so $\sigma_{\#}\pi=\pi$, and hence $m_g^\pi(H)=m_g^\pi(H^c)$ for every $g$ and $H$. For $H\subseteq[p]\setminus\{j\}$, we let $H':=([p]\setminus\{j\})\setminus H$, so that $(H\cup\{j\})^c=H'$, $H^c=H'\cup\{j\}$, and $\kappa_{|H|}=\kappa_{|H'|}$. Reindexing the sum by $H'$ gives $\Gamma^\pi_{h,j}=-\Gamma^\pi_{h,j}$, so $\Gamma^\pi_{h,j}=0$. Under identity at coincidence, $\pi$ is the identity coupling, so $X_{\Omega(H)}=X_A=X_B$ almost surely and $m_g^\pi(H)$ does not depend on $H$.\\
\indent For part (iii), we let tildes denote quantities after exchanging the groups. Then $\tilde\mu_{\tilde r\mid\tilde s}=\mu_{r\mid s}$ for the exchanged labels, so $\tilde\Lambda_h=\tfrac12\{h(\mu_{B\mid A})-h(\mu_{A\mid A})+h(\mu_{B\mid B})-h(\mu_{A\mid B})\}=-\Lambda_h$, and similarly $\tilde\Gamma_h=-\Gamma_h$. Under transposition equivariance, the selected coupling is $\sigma_{\#}\pi$, under which the hybrid covariate vector for $H$ takes the coordinates in $H$ from the original $X_B$ and those in $H^c$ from the original $X_A$, and hence equals $X_{\Omega(H^c)}$. The two exchanged predictor functions are $f_B$ and $f_A$, so the inner sum over groups in $\tilde\Gamma^{\tilde\pi}_{h,j}$ equals $\sum_g[h(m_g^\pi((H\cup\{j\})^c))-h(m_g^\pi(H^c))]$, and reindexing by $H'$ as in part (ii) gives $\tilde\Gamma^{\tilde\pi}_{h,j}=-\Gamma^\pi_{h,j}$.
\end{proof}

\section{Identification Under Regimes I--III}\label{sm:regimes}

\subsection{Proof of Theorem~1}\label{sm:thm1}
\begin{proof}
\indent By overlap, $e(x)\in(0,1)$ for $\bar P$-almost every $x$, so $P_A$ and $P_B$ are mutually absolutely continuous and equivalent to $\bar P$. For such $x$ and $g\in\{A,B\}$, consistency and conditional exchangeability give
\begin{equation}\label{eq:s1-f}
f_g(x)=\mathbb{E}\{Y(g)\mid X=x,G=g\}=\mathbb{E}\{Y(g)\mid X=x\}=f_g^{\mathrm{po}}(x).
\end{equation}
Hence, for $r,s\in\{A,B\}$, using exchangeability once more,
\begin{equation}\label{eq:s1-mu}
\mu_{r\mid s}
=\mathbb{E}\{f_r^{\mathrm{po}}(X)\mid G=s\}
=\mathbb{E}\bigl[\mathbb{E}\{Y(r)\mid X,G=s\}\mid G=s\bigr]
=\mathbb{E}\{Y(r)\mid G=s\}.
\end{equation}
\indent For part (i), substituting \eqref{eq:s1-mu} into Eq.~(3) gives
\begin{equation*}
\Lambda
=\tfrac12\bigl[\mathbb{E}\{Y(A)-Y(B)\mid G=B\}+\mathbb{E}\{Y(A)-Y(B)\mid G=A\}\bigr]
=\tfrac12(\mathrm{ATT}+\mathrm{ATC}).
\end{equation*}
Moreover, $\mathrm{ATT}=\mathbb{E}[\mathbb{E}\{Y(A)-Y(B)\mid X,G=A\}\mid G=A]=\mathbb{E}_{P_A}\{\tau(X)\}$ by exchangeability, and similarly $\mathrm{ATC}=\mathbb{E}_{P_B}\{\tau(X)\}$, so $\Lambda=\mathbb{E}_{\bar P}\{\tau(X)\}$.\\
\indent For part (ii), substituting \eqref{eq:s1-mu} into Eq.~(3) gives
\begin{align*}
\Gamma
&=\tfrac12\bigl[\mathbb{E}\{Y(B)\mid G=A\}-\mathbb{E}\{Y(B)\mid G=B\}+\mathbb{E}\{Y(A)\mid G=A\}-\mathbb{E}\{Y(A)\mid G=B\}\bigr]\\
&=\tfrac12(\mathrm{SEL}_A+\mathrm{SEL}_B).
\end{align*}
\indent For part (iii), $Q_{\Omega(H)}^\pi\ll\bar P$ implies that \eqref{eq:s1-f} holds $Q_{\Omega(H)}^\pi$-almost everywhere, so $m_g^\pi(H)=\mathbb{E}_\pi\{f_g^{\mathrm{po}}(X_{\Omega(H)})\}$ and $\bar m^\pi(H)=\mathbb{E}_\pi\{\bar f^{\,\mathrm{po}}(X_{\Omega(H)})\}$. Substitution into Eq.~(4) gives the displayed formula, and Lemma~\ref{lem:s-owen} together with part (ii) gives the adding-up identity.
\end{proof}

\subsection{Proof of Proposition~1}\label{sm:prop3}
\begin{proof}
\indent Consistency gives $f_g(x)=\mathbb{E}\{Y(g)\mid X=x,G=g\}$ for $\bar P$-almost every $x$, which overlap makes well defined. Hence, with $d:=f_A-f_B$,
\begin{align*}
\mathbb{E}_{P_A}\{d(X)\}
&=\mathbb{E}\{Y(A)\mid G=A\}-\mathbb{E}_{P_A}\bigl[\mathbb{E}\{Y(B)\mid X,G=B\}\bigr],\\
\mathrm{ATT}
&=\mathbb{E}\{Y(A)\mid G=A\}-\mathbb{E}_{P_A}\bigl[\mathbb{E}\{Y(B)\mid X,G=A\}\bigr],
\end{align*}
so $\mathbb{E}_{P_A}\{d(X)\}-\mathrm{ATT}=\mathbb{E}_{P_A}\{\beta_B(X)\}$. Similarly,
\begin{align*}
\mathbb{E}_{P_B}\{d(X)\}
&=\mathbb{E}_{P_B}\bigl[\mathbb{E}\{Y(A)\mid X,G=A\}\bigr]-\mathbb{E}\{Y(B)\mid G=B\},\\
\mathrm{ATC}
&=\mathbb{E}_{P_B}\bigl[\mathbb{E}\{Y(A)\mid X,G=B\}\bigr]-\mathbb{E}\{Y(B)\mid G=B\},
\end{align*}
so $\mathbb{E}_{P_B}\{d(X)\}-\mathrm{ATC}=\mathbb{E}_{P_B}\{\beta_A(X)\}$. Since $\Lambda=\tfrac12\mathbb{E}_{P_A}\{d(X)\}+\tfrac12\mathbb{E}_{P_B}\{d(X)\}$ by Eq.~(3), the first identity follows. By consistency, $\Delta=\mathbb{E}\{Y(A)\mid G=A\}-\mathbb{E}\{Y(B)\mid G=B\}=\tfrac12(\mathrm{ATT}+\mathrm{ATC})+\tfrac12(\mathrm{SEL}_A+\mathrm{SEL}_B)$ identically, and $\Delta=\Lambda+\Gamma$, which gives the second identity.
\end{proof}

\subsection{Proof of Theorem~2}\label{sm:thm2}
\begin{proof}
\indent For part (i), fix $g$ and $H$. For $P_g$-almost every $z$, within-group exchangeability and consistency give
\begin{equation}\label{eq:s2-id}
\begin{aligned}
\mathbb{E}\{Y(z_\Vset)\mid X_{\Vset^c}=z_{\Vset^c},G=g\}
&=\mathbb{E}\{Y(z_\Vset)\mid X_\Vset=z_\Vset,X_{\Vset^c}=z_{\Vset^c},G=g\}\\
&=\mathbb{E}(Y\mid X=z,G=g)
=f_g(z).
\end{aligned}
\end{equation}
By hybrid overlap, \eqref{eq:s2-id} holds $Q_{\Omega(H)}^\pi$-almost everywhere, and integrating against $Q_{\Omega(H)}^\pi$ gives $\theta_g^\pi(H)=m_g^\pi(H)$.\\
\indent Suppose now that the covariates changed by $\iota_{g,H}^\pi$ all belong to $\Vset$, so that the post-intervention covariate vector $X_{\Omega(H)}$ satisfies $(X_{\Omega(H)})_{\Vset^c}=(X_g)_{\Vset^c}$, where $X_g$ is the natural covariate vector of the unit. Because the partner is drawn from $\pi(\cdot\mid X_g)$ conditionally independently of the potential outcomes given $X_g$, conditioning on the natural covariate vector and the partner gives
\begin{equation*}
\mathbb{E}\{Y(\iota_{g,H}^\pi)\mid G=g\}
=\mathbb{E}_\pi\Bigl[\mathbb{E}\{Y(z_\Vset)\mid X=X_g,G=g\}\big|_{z=X_{\Omega(H)}}\Bigr].
\end{equation*}
By within-group exchangeability, $\mathbb{E}\{Y(z_\Vset)\mid X=x,G=g\}=\mathbb{E}\{Y(z_\Vset)\mid X_{\Vset^c}=x_{\Vset^c},G=g\}$, and $x_{\Vset^c}=(X_g)_{\Vset^c}=z_{\Vset^c}$ at $z=X_{\Omega(H)}$. Hence, the right-hand side equals $\mathbb{E}_\pi[\mathbb{E}\{Y(z_\Vset)\mid X_{\Vset^c}=z_{\Vset^c},G=g\}|_{z=X_{\Omega(H)}}]=\theta_g^\pi(H)$.\\
\indent For part (ii), let $\Vset=[p]$. The intervention $\iota_{B,[p]}^\pi$ changes the covariates in $[p]$ and $\iota_{A,\emptyset}^\pi$ those in $\emptyset^c=[p]$, all of which belong to $\Vset$. By part (i), $\mu_{B\mid A}=m_B^\pi([p])=\mathbb{E}\{Y(\iota_{B,[p]}^\pi)\mid G=B\}$ and $\mu_{A\mid B}=m_A^\pi(\emptyset)=\mathbb{E}\{Y(\iota_{A,\emptyset}^\pi)\mid G=A\}$, while $\mu_{A\mid A}=\mu_{Y_A}$ and $\mu_{B\mid B}=\mu_{Y_B}$. Substitution into Eq.~(3) gives the displayed formulas. They do not depend on $\pi$ because $\mu_{r\mid s}$ does not.\\
\indent Part (iii) follows by substituting part (i) into Eq.~(4).
\end{proof}

\subsection{Sensitivity Under Regime II}\label{sm:sens2}
Let $\Vset=[p]$, so that the potential outcomes are $Y(z)$ for $z\in\mathbb{R}^p$, and let
\begin{align*}
b_g(z\mid x)&:=\mathbb{E}\{Y(z)\mid X=x,G=g\}-\mathbb{E}\{Y(z)\mid X=z,G=g\},\\
\vartheta_g^\pi(H)&:=\mathbb{E}\{Y(\iota_{g,H}^\pi)\mid G=g\},
\end{align*}
the residual confounding of the covariate--response relationship and the unit-level intervention mean, with $\bar\vartheta^\pi:=(\vartheta_A^\pi+\vartheta_B^\pi)/2$. Under Assumption~2, $b_g\equiv0$ and $\vartheta_g^\pi=m_g^\pi$ by Theorem~2(i).

\mtresult{Proposition S2 (Sensitivity under Regime II).}\smlabel{prop:s-sens2}{S2}
\textit{Under Assumption~2(i) and (iii) with $\Vset=[p]$, $\vartheta_g^\pi(H)-m_g^\pi(H)=\mathbb{E}_\pi\{b_g(X_{\Omega(H)}\mid X_g)\}$ for every $g$ and $H$. If $|b_g(z\mid x)|\le L_b|z-x|_{\mathrm{st}}$ for $g\in\{A,B\}$, then, for every $H\subseteq[p]$ and $j\in[p]$,}
\begin{align*}
\bigl|\bar\vartheta^\pi(H)-\bar m^\pi(H)\bigr|&\le\frac{L_b}{\sqrt2}\bigl[\mathbb{E}_\pi\{c(X_A,X_B)\}\bigr]^{1/2},\\
\Bigl|\sum_{H\subseteq[p]\setminus\{j\}}\kappa_{|H|}\bigl\{\bar\vartheta^\pi(H\cup\{j\})-\bar\vartheta^\pi(H)\bigr\}-\Gamma_j^\pi\Bigr|&\le\sqrt2\,L_b\bigl[\mathbb{E}_\pi\{c(X_A,X_B)\}\bigr]^{1/2},
\end{align*}
\textit{and both bounds are minimized over couplings by $\pi^\star$.}

\begin{proof}
\indent As in Section~\ref{sm:thm2}, the conditional independence of the partner draw from the potential outcomes gives
\begin{equation*}
\vartheta_g^\pi(H)
=\mathbb{E}_\pi\Bigl[\mathbb{E}\{Y(z)\mid X=X_g,G=g\}\big|_{z=X_{\Omega(H)}}\Bigr]
=\mathbb{E}_\pi\bigl\{f_g(X_{\Omega(H)})+b_g(X_{\Omega(H)}\mid X_g)\bigr\},
\end{equation*}
because consistency gives $\mathbb{E}\{Y(z)\mid X=z,G=g\}=f_g(z)$ for $P_g$-almost every $z$, hence, by hybrid overlap, for $Q_{\Omega(H)}^\pi$-almost every $z$. This proves the identity. Under the Lipschitz condition, using $a+b\le\sqrt2(a^2+b^2)^{1/2}$, the identity \eqref{eq:s5-pyth} of Section~\ref{sm:prop2}, and Jensen's inequality,
\begin{align*}
\bigl|\bar\vartheta^\pi(H)-\bar m^\pi(H)\bigr|
&\le\frac{L_b}{2}\,\mathbb{E}_\pi\bigl\{|X_{\Omega(H)}-X_A|_{\mathrm{st}}+|X_{\Omega(H)}-X_B|_{\mathrm{st}}\bigr\}\\
&\le\frac{L_b}{\sqrt2}\,\mathbb{E}_\pi|X_A-X_B|_{\mathrm{st}}
\le\frac{L_b}{\sqrt2}\bigl[\mathbb{E}_\pi\{c(X_A,X_B)\}\bigr]^{1/2}.
\end{align*}
Applying this bound to both terms of each marginal contribution gives the second bound, since $\sum_{H\subseteq[p]\setminus\{j\}}\kappa_{|H|}=1$. Both bounds increase with $\mathbb{E}_\pi\{c(X_A,X_B)\}$ and are therefore minimized by $\pi^\star$.
\end{proof}

\subsection{Proof of Corollary~1}\label{sm:cor1}
\begin{proof}
\indent We first show that, for $g\in\{A,B\}$,
\begin{equation}\label{eq:s4-key}
\mathbb{E}\{Y(g,z)\}=f_g(z)\qquad\text{for $P_g$-almost every $z$}.
\end{equation}
By exposure exchangeability, $\mathbb{E}\{Y(g,z)\}=\mathbb{E}\{Y(g,z)\mid G=g\}$; by covariate exchangeability, $\mathbb{E}\{Y(g,z)\mid G=g\}=\mathbb{E}\{Y(g,z)\mid X(g)=z,G=g\}$; and, by consistency, the latter equals $\mathbb{E}(Y\mid X=z,G=g)=f_g(z)$.\\
\indent For part (i), the independence of $\widetilde X_s$ from the potential outcomes gives $\mathbb{E}\{Y(r,\widetilde X_s)\}=\int\mathbb{E}\{Y(r,z)\}\,P_s(\mathrm{d}z)$. By overlap, \eqref{eq:s4-key} with $g=r$ holds $P_s$-almost everywhere, so $\mathbb{E}\{Y(r,\widetilde X_s)\}=\mathbb{E}_{P_s}\{f_r(X)\}=\mu_{r\mid s}$. Substituting into Eq.~(3) expresses $\Lambda$ and $\Gamma$ as the stated Shapley averages; by consistency and exposure exchangeability, $X(s)$ has distribution $P_s$, so $\widetilde X_s$ has the distribution of $X(s)$.\\
\indent For part (ii), fix $r\neq s$. As in part (i), $X(s)$ has distribution $P_s$, and
\begin{equation*}
\mathbb{E}\{Y(r,X(s))\}=\int\mathbb{E}\{Y(r,x)\mid X(s)=x\}\,P_s(\mathrm{d}x).
\end{equation*}
For $P_s$-almost every $x$, exposure exchangeability gives $\mathbb{E}\{Y(r,x)\mid X(s)=x\}=\mathbb{E}\{Y(r,x)\mid X(s)=x,G=s\}$, cross-world covariate exchangeability gives $\mathbb{E}\{Y(r,x)\mid X(s)=x,G=s\}=\mathbb{E}\{Y(r,x)\mid G=s\}$, and exposure exchangeability again gives $\mathbb{E}\{Y(r,x)\mid G=s\}=\mathbb{E}\{Y(r,x)\}$, which equals $f_r(x)$ by \eqref{eq:s4-key} and overlap \citep{imaietal2010}. Hence, $\mathbb{E}\{Y(r,X(s))\}=\mu_{r\mid s}$. For $r=s$, consistency gives $\mathbb{E}\{Y(s,X(s))\}=\mathbb{E}\{Y(s,X(s))\mid G=s\}=\mu_{Y_s}=\mu_{s\mid s}$ by exposure exchangeability. Then $\mathrm{PNDE}=\mu_{A\mid B}-\mu_{B\mid B}$, $\mathrm{TNDE}=\mu_{A\mid A}-\mu_{B\mid A}$, $\mathrm{PNIE}=\mu_{B\mid A}-\mu_{B\mid B}$, and $\mathrm{TNIE}=\mu_{A\mid A}-\mu_{A\mid B}$, and comparison with Eq.~(3) gives the expressions for $\Lambda$ and $\Gamma$.\\
\indent For part (iii), the independence of $\widetilde X_H$ from the potential outcomes gives $\mathbb{E}\{Y(g,\widetilde X_H)\}=\int\mathbb{E}\{Y(g,z)\}\,Q_{\Omega(H)}^\pi(\mathrm{d}z)$. By hybrid overlap, \eqref{eq:s4-key} holds $Q_{\Omega(H)}^\pi$-almost everywhere, which gives $\mathbb{E}\{Y(g,\widetilde X_H)\}=m_g^\pi(H)$.
\end{proof}

\subsection{Sensitivity Under Regime III}\label{sm:sens3}
For $g,r,s\in\{A,B\}$ and $H\subseteq[p]$, let
\begin{equation*}
\zeta_g(x):=\mathbb{E}\{Y(g,x)\}-f_g(x),
\qquad
\mu_{r\mid s}^{\mathrm{int}}:=\mathbb{E}\{Y(r,\widetilde X_s)\},
\qquad
m_g^{\pi,\mathrm{int}}(H):=\mathbb{E}\{Y(g,\widetilde X_H)\},
\end{equation*}
where $\widetilde X_s\sim P_s$ and $\widetilde X_H\sim Q_{\Omega(H)}^\pi$ are drawn independently of the potential outcomes of the unit, as in Corollary~1. Under Assumption~3(i) and (ii), $\zeta_g(x)=\mathbb{E}\{Y(g,x)\mid G=g\}-\mathbb{E}\{Y(g,x)\mid X(g)=x,G=g\}$ is the residual confounding of the covariate--response relationship within group $g$. Under Assumption~3(iii), $\zeta_g=0$ $P_g$-almost everywhere by \eqref{eq:s4-key}. We let $\bar\zeta:=(\zeta_A+\zeta_B)/2$ and $\bar m^{\pi,\mathrm{int}}:=(m_A^{\pi,\mathrm{int}}+m_B^{\pi,\mathrm{int}})/2$, and define $\Lambda^{\mathrm{int}}$ and $\Gamma^{\mathrm{int}}$ by Eq.~(3) with $\mu_{r\mid s}$ replaced by $\mu_{r\mid s}^{\mathrm{int}}$, and $\Gamma_j^{\pi,\mathrm{int}}$ by Eq.~(4) with $\bar m^\pi$ replaced by $\bar m^{\pi,\mathrm{int}}$. These are the interventional effects of Corollary~1(i) and (iii).

\mtresult{Proposition S3 (Sensitivity under Regime III).}\smlabel{prop:s-sens3}{S3}
\textit{Under Assumption~3(i), (ii), and (iv),}
\begin{equation*}
\Lambda^{\mathrm{int}}-\Lambda=\mathbb{E}_{\bar P}\{\zeta_A(X)-\zeta_B(X)\},
\qquad
\Gamma^{\mathrm{int}}-\Gamma=\mathbb{E}_{P_A}\{\bar\zeta(X)\}-\mathbb{E}_{P_B}\{\bar\zeta(X)\}.
\end{equation*}
\textit{If, in addition, $Q_{\Omega(H)}^\pi\ll P_g$ for every $H\subseteq[p]$ and $g\in\{A,B\}$, then, for $j\in[p]$,}
\begin{equation*}
\Gamma_j^{\pi,\mathrm{int}}-\Gamma_j^\pi=\sum_{H\subseteq[p]\setminus\{j\}}\kappa_{|H|}\,\mathbb{E}_\pi\bigl\{\bar\zeta(X_{\Omega(H\cup\{j\})})-\bar\zeta(X_{\Omega(H)})\bigr\},
\end{equation*}
\textit{and, if $|\bar\zeta(x)-\bar\zeta(x')|\le L_j|x_j-x'_j|$ for all $x$ and $x'$ that differ only in coordinate $j$, then $|\Gamma_j^{\pi,\mathrm{int}}-\Gamma_j^\pi|\le L_j\,\mathbb{E}_\pi|X_{A,j}-X_{B,j}|$. In particular, if $\bar\zeta$ is constant, then $\Gamma^{\mathrm{int}}=\Gamma$ and, under hybrid overlap, $\Gamma_j^{\pi,\mathrm{int}}=\Gamma_j^\pi$ for every $j$.}

\begin{proof}
\indent The independence of $\widetilde X_s$ from the potential outcomes gives
\begin{equation*}
\mu_{r\mid s}^{\mathrm{int}}=\int\mathbb{E}\{Y(r,z)\}\,P_s(\mathrm{d}z)=\int\{f_r(z)+\zeta_r(z)\}\,P_s(\mathrm{d}z)=\mu_{r\mid s}+\mathbb{E}_{P_s}\{\zeta_r(X)\},
\end{equation*}
where $f_r$ is determined $P_s$-almost everywhere by overlap. Substituting into Eq.~(3) gives
\begin{align*}
\Lambda^{\mathrm{int}}-\Lambda&=\tfrac12\bigl[\mathbb{E}_{P_B}\{\zeta_A(X)-\zeta_B(X)\}+\mathbb{E}_{P_A}\{\zeta_A(X)-\zeta_B(X)\}\bigr],\\
\Gamma^{\mathrm{int}}-\Gamma&=\tfrac12\bigl[\mathbb{E}_{P_A}\{\zeta_A(X)+\zeta_B(X)\}-\mathbb{E}_{P_B}\{\zeta_A(X)+\zeta_B(X)\}\bigr],
\end{align*}
which are the stated expressions. Likewise, by hybrid overlap, $m_g^{\pi,\mathrm{int}}(H)=m_g^\pi(H)+\mathbb{E}_\pi\{\zeta_g(X_{\Omega(H)})\}$, so that $\bar m^{\pi,\mathrm{int}}(H)-\bar m^\pi(H)=\mathbb{E}_\pi\{\bar\zeta(X_{\Omega(H)})\}$, and substituting into Eq.~(4) gives the expression for $\Gamma_j^{\pi,\mathrm{int}}-\Gamma_j^\pi$. Because $X_{\Omega(H\cup\{j\})}$ and $X_{\Omega(H)}$ differ only in coordinate $j$, where they equal $X_{A,j}$ and $X_{B,j}$, the Lipschitz condition bounds each term by $L_j\,\mathbb{E}_\pi|X_{A,j}-X_{B,j}|$, and $\sum_{H\subseteq[p]\setminus\{j\}}\kappa_{|H|}=1$ gives the bound. If $\bar\zeta$ is constant, both differences vanish.
\end{proof}

\section{The MSD Coupling}\label{sm:overlap}
\subsection{Proof of Proposition~2}\label{sm:prop1}
\begin{proof}
\indent For part (i), an intervention on group $B$ that draws the new covariate vector $X^\sharp$ from a Markov kernel $\mathcal{K}(\cdot\mid X_B)$ produces $P_A$ if and only if $\int\mathcal{K}(\cdot\mid x)\,P_B(\mathrm{d}x)=P_A$. For such $\mathcal{K}$, $\pi_{\mathcal{K}}(\mathrm{d}x_A,\mathrm{d}x_B):=\mathcal{K}(\mathrm{d}x_A\mid x_B)\,P_B(\mathrm{d}x_B)$ is a coupling of $P_A$ and $P_B$ and is the joint distribution of $(X^\sharp,X_B)$. Conversely, by the disintegration theorem, every coupling $\pi$ can be written as $\pi(\mathrm{d}x_A,\mathrm{d}x_B)=\pi(\mathrm{d}x_A\mid x_B)\,P_B(\mathrm{d}x_B)$ with a kernel that is unique up to $P_B$-null sets. Under $\iota_{B,[p]}^\pi$, the post-intervention vector is $X_{\Omega([p])}=X_A$, so its expected switching cost is $\mathbb{E}\{c(X_A,X_B)\}=\mathbb{E}_\pi\{c(X_A,X_B)\}$. Minimizing the expected switching cost over interventions is therefore equivalent to minimizing $\mathbb{E}_\pi\{c(X_A,X_B)\}$ over couplings, which $\pi^\star$ attains. The same argument with the kernel $\pi(\mathrm{d}x_B\mid x_A)$ applies to $\iota_{A,\emptyset}^\pi$, whose post-intervention vector is $X_{\Omega(\emptyset)}=X_B$.\\
\indent For part (ii), if $P_A=P_B$, $\pi^\star$ is the identity coupling (Section~2), so $X_A=X_B$ almost surely and $X_{\Omega(H)}=X_A=X_B$ almost surely for every $H$. Hence, $\iota_{g,H}^{\pi^\star}$ leaves the covariates of every unit unchanged almost surely, $Y(\iota_{g,H}^{\pi^\star})=Y$ almost surely by consistency, and the intervention means equal $\mu_{Y_g}$. For the independence coupling, let $p=2$, $\Vset=[p]$, $P_A=P_B=P$ bivariate normal with mean zero, unit variances, and correlation $\rho\in(-1,1)\setminus\{0\}$, and $f_A(x)=f_B(x)=x_1x_2$, and let Assumption~2 hold; hybrid overlap holds because $P$ and the product $P_1\otimes P_2$ of its marginals are mutually absolutely continuous. Under $\pi^{\mathrm{ind}}$, the hybrid covariate vector for $H=\{1\}$ has independent coordinates, so, by Theorem~2(i), $\mathbb{E}\{Y(\iota_{B,\{1\}}^{\pi^{\mathrm{ind}}})\mid G=B\}=\mathbb{E}_{P_1\otimes P_2}(X_1X_2)=0\neq\rho=\mu_{Y_B}$.
\end{proof}

\noindent \textbf{Modified treatment policy.} Suppose that $J=[p]$ and that $P_B$ has a Lebesgue density. After the common coordinatewise standardization $x_j\mapsto x_j/s_j$, the MSD problem is the Kantorovich problem with squared Euclidean cost, whose solution is unique and is induced by the gradient of a convex function \citep{brenier1991,mccann1995}. Transforming back to the original coordinates, $\pi^\star=(T,\mathrm{id})_{\#}P_B$, the distribution of $(T(X_B),X_B)$, for an optimal transport map $T$. The partner of a group-$B$ unit with natural covariate vector $x$ is thus $T(x)$, and $\iota_{B,H}^{\pi^\star}$ is the deterministic modified treatment policy $x\mapsto\bigl(T(x)_H,x_{H^c}\bigr)$ \citep{haneuserotnitzky2013,diazetal2023}. For $p=1$, $T$ is nondecreasing and hence equals $F_A^{-1}\circ F_B$, where $F_g$ is the distribution function of $X_g$, so the intervention preserves the rank of each unit within its group.

\subsection{Proof of Proposition~3}\label{sm:prop2}
The proof also gives the second moment of the independence-coupling weights under bivariate normality, referred to after Proposition~3.

\begin{proof}
\indent For part (i), the hybrid covariate vector agrees with $X_A$ on $H$ and with $X_B$ on $H^c$, so $c(X_{\Omega(H)},X_B)$ and $c(X_{\Omega(H)},X_A)$ are the sums of $\{(X_{Aj}-X_{Bj})/s_j\}^2$ over $j\in J\cap H$ and $j\in J\cap H^c$, respectively, and
\begin{equation}\label{eq:s5-pyth}
c(X_{\Omega(H)},X_A)+c(X_{\Omega(H)},X_B)=c(X_A,X_B)\qquad\text{almost surely}.
\end{equation}
Since $X_g\sim P_g$ under $\pi$, the Lipschitz property, \eqref{eq:s5-pyth}, and Jensen's inequality give
\begin{align*}
\bigl|\mathbb{E}_\pi\{u(X_{\Omega(H)})\}-\mathbb{E}_{P_g}\{u(X)\}\bigr|
&=\bigl|\mathbb{E}_\pi\{u(X_{\Omega(H)})-u(X_g)\}\bigr|
\le L\,\mathbb{E}_\pi|X_{\Omega(H)}-X_g|_{\mathrm{st}}\\
&\le L\,\mathbb{E}_\pi|X_A-X_B|_{\mathrm{st}}
\le L\,\bigl[\mathbb{E}_\pi\{c(X_A,X_B)\}\bigr]^{1/2}.
\end{align*}
The bound is increasing in $\mathbb{E}_\pi\{c(X_A,X_B)\}$, which $\pi^\star$ minimizes by definition, and its minimum value is $LW(P_A,P_B)$.\\
\indent For part (ii), if $P_A=P_B=P$, $\pi^\star$ is the identity coupling (Section~2), so $X_{\Omega(H)}=X_A=X_B$ almost surely, $Q_{\Omega(H)}^{\pi^\star}=P$, and $w_{g,H}^{\pi^\star}\equiv1$. Under $\pi^{\mathrm{ind}}=P\otimes P$, $X_A$ and $X_B$ are independent copies from $P$, so $X_{\Omega(H)}=(X_{A,H},X_{B,H^c})$ has distribution $P_H\otimes P_{H^c}$. Whenever $w:=\mathrm{d}(P_H\otimes P_{H^c})/\mathrm{d}P$ exists, $\mathbb{E}_P(w)=1$, so $\mathbb{E}_P(w^2)=\mathbb{E}_P\{(w-1)^2\}+1=1+\chi^2(P_H\otimes P_{H^c}\,\|\,P)$, and $\chi^2(P_H\otimes P_{H^c}\,\|\,P)=0$ if and only if $P_H\otimes P_{H^c}=P$, that is, $X_H\indep X_{H^c}$ under $P$.\\
\indent For the bivariate normal example, density ratios are invariant under the common coordinatewise affine change of variables, so we may take $H=\{1\}$, unit variances, $P=\mathcal{N}_2(0,\Sigma)$ with $\Sigma_{12}=\rho$, and $P_1\otimes P_2=\mathcal{N}_2(0,I_2)$. With $\ell_0$ and $\ell_1$ the densities of $P$ and $P_1\otimes P_2$, respectively,
\begin{equation*}
\frac{\ell_1(x)^2}{\ell_0(x)}
=\frac{(\det\Sigma)^{1/2}}{2\pi}\exp\Bigl(-\tfrac12x^\top\Theta x\Bigr),
\qquad
\Theta:=2I_2-\Sigma^{-1}.
\end{equation*}
The eigenvalues of $\Sigma^{-1}$ are $1/(1-\rho)$ and $1/(1+\rho)$, so $\Theta\succ0$ if and only if $|\rho|<1/2$. In that case, $\det\Theta=(1-4\rho^2)/(1-\rho^2)$ and
\begin{equation*}
\mathbb{E}_P(w^2)=\int\frac{\ell_1(x)^2}{\ell_0(x)}\,\mathrm{d}x=(\det\Sigma)^{1/2}(\det\Theta)^{-1/2}=\frac{1-\rho^2}{(1-4\rho^2)^{1/2}}.
\end{equation*}
If $|\rho|\ge1/2$, $\Theta$ has a nonpositive eigenvalue, the integrand does not decay along the corresponding eigenvector, and the integral is infinite.
\end{proof}

\subsection{Sufficient Conditions for Hybrid Overlap}\label{sm:hybrid-overlap}
For $P_A\neq P_B$, Proposition~\ref{prop:s-overlap} gives conditions under which the MSD hybrid covariate distributions have bounded density ratios.

\mtresult{Proposition S4 (Hybrid overlap under the MSD coupling).}\smlabel{prop:s-overlap}{S4}
\textit{Suppose that $J=[p]$ and that, after standardization, $P_A$ and $P_B$ have densities $\ell_A$ and $\ell_B$ with $a_0\le\ell_g\le a_1$ on a common support $\mathcal{S}=\mathcal{S}_1\times\dots\times\mathcal{S}_p$ and zero outside it, where $0<a_0\le a_1<\infty$ and each $\mathcal{S}_j$ is an interval. Suppose further that $\pi^\star=(T,\mathrm{id})_{\#}P_B$ with $T=\nabla\Psi$, where $\Psi$ is twice continuously differentiable on the interior of $\mathcal{S}$ and $\nabla^2\Psi\succeq\lambda_0 I_p$ there for some $\lambda_0>0$. Then, for every $H\subseteq[p]$, $Q_{\Omega(H)}^{\pi^\star}$ has a density supported in $\mathcal{S}$, and $w_{g,H}^{\pi^\star}\le a_1/(a_0\lambda_0^{|H|})$ for $g\in\{A,B\}$.}

\begin{proof}
\indent Density ratios are invariant under the common coordinatewise affine change of variables, so we work in standardized coordinates. Fix $H$ and order the coordinates so that those in $H$ come first. Under $\pi^\star$, $X_{\Omega(H)}=\Phi_H(X_B)$ almost surely, where $\Phi_H(x):=(T(x)_H,x_{H^c})$. On the interior of $\mathcal{S}$, the Jacobian of $\Phi_H$ is block upper triangular,
\begin{equation*}
D\Phi_H(x)=
\begin{pmatrix}
\nabla^2_{HH}\Psi(x) & \nabla^2_{HH^c}\Psi(x)\\
0 & I_{p-|H|}
\end{pmatrix},
\qquad
\det D\Phi_H(x)=\det\nabla^2_{HH}\Psi(x)\ge\lambda_0^{|H|},
\end{equation*}
because the principal submatrix $\nabla^2_{HH}\Psi(x)$ of a matrix satisfying $\nabla^2\Psi(x)\succeq\lambda_0 I_p$ satisfies $\nabla^2_{HH}\Psi(x)\succeq\lambda_0 I_{|H|}$. The map $\Phi_H$ is injective on the interior of $\mathcal{S}$: if $\Phi_H(x)=\Phi_H(x')$, then $x_{H^c}=x'_{H^c}=:y$ and $\nabla_H\Psi(x_H,y)=\nabla_H\Psi(x'_H,y)$, and, since the interior of $\mathcal{S}_H:=\prod_{j\in H}\mathcal{S}_j$ is convex and $a\mapsto\Psi(a,y)$ is $\lambda_0$-strongly convex on it,
\begin{equation*}
0=\bigl\langle\nabla_H\Psi(x_H,y)-\nabla_H\Psi(x'_H,y),\,x_H-x'_H\bigr\rangle\ge\lambda_0\,|x_H-x'_H|^2,
\end{equation*}
so $x=x'$. Because the boundary of $\mathcal{S}$ has Lebesgue measure zero, the change-of-variables formula shows that $Q_{\Omega(H)}^{\pi^\star}$ has density
\begin{equation*}
\ell_H(z)=\frac{\ell_B\{\Phi_H^{-1}(z)\}}{\det D\Phi_H\{\Phi_H^{-1}(z)\}}\le\frac{a_1}{\lambda_0^{|H|}}
\end{equation*}
on the image of the interior of $\mathcal{S}$ under $\Phi_H$, and zero elsewhere. Since $T_{\#}P_B=P_A$ is supported in $\mathcal{S}$, $T(x)\in\mathcal{S}$ for $P_B$-almost every $x$, so $T(x)_H\in\mathcal{S}_H$ and $x_{H^c}\in\mathcal{S}_{H^c}:=\prod_{j\in H^c}\mathcal{S}_j$; hence $\Phi_H(x)\in\mathcal{S}_H\times\mathcal{S}_{H^c}=\mathcal{S}$, which uses the product structure. Thus, $\ell_H$ is supported in $\mathcal{S}$, where $\ell_g\ge a_0$, and $w_{g,H}^{\pi^\star}=\ell_H/\ell_g\le a_1/(a_0\lambda_0^{|H|})$.
\end{proof}

\section{Doubly Robust Estimation: Theory}\label{sm:estimation}
\subsection{Proof of Lemma~1}\label{sm:lemma1}

\begin{proof}
\indent Part (i) is the efficient influence function of $\mathbb{E}\{f_r(X)\mid G=s\}$, the counterfactual mean in the average treatment effect on the treated with $s$ as the treated group \citep{hahn1998}, rewritten using $e_s/(\varrho_se_r)=w_{r\mid s}/\varrho_r$; for $r=s$, $\phi_{s\mid s}$ is that of the group mean $\mu_{Y_s}$. Part (ii) follows from part (i) by the chain rule, because, by Eq.~(6), $\Lambda_h$ and $\Gamma_h$ are differentiable functions of the four cross-evaluated means.\\
\indent For part (iii), we let $\{P_t\}$ be a regular parametric submodel through the true distribution at $t=0$, with score $S(O)=S_1(G,X)+S_2(Y\mid G,X)$, where $\mathbb{E}\{S_2(Y\mid G,X)\mid G,X\}=0$ \citep{vandervaart1998}. Then
\begin{equation}\label{eq:s9-fdot}
\partial_t f_{g,t}(x)\big|_{t=0}=\mathbb{E}\bigl[\{Y-f_g(X)\}S_2(Y\mid G,X)\mid X=x,G=g\bigr],
\end{equation}
and, with $Q_{\Omega(H)}$ fixed,
\begin{align*}
\partial_t\int f_{g,t}\,\mathrm{d}Q_{\Omega(H)}\Big|_{t=0}
&=\int\mathbb{E}\bigl[\{Y-f_g(X)\}S_2\mid X=x,G=g\bigr]\,w_{g,H}(x)\,P_g(\mathrm{d}x)\\
&=\mathbb{E}\Bigl[\frac{\one\{G=g\}}{\varrho_g}w_{g,H}(X)\{Y-f_g(X)\}S(O)\Bigr],
\end{align*}
by hybrid overlap, $P_g(\mathrm{d}x)=\mathbb{P}(G=g,X\in\mathrm{d}x)/\varrho_g$, and $\mathbb{E}\{Y-f_g(X)\mid X,G=g\}=0$, which gives $\phi_{g,H}$. The influence function of $\Gamma_{h,j}$ follows from Eq.~(6) and the chain rule, and collecting the terms by group gives $\xi_{h,j}$ with the Riesz representers $\alpha_{h,g,j}$ in Eq.~(8).
\end{proof}

\subsection{Proof of Theorem~3}\label{sm:thm3}
\begin{proof}
\indent We first consider the identity fluctuation and fix $r\neq s$ and a fold $k$. We write $\mathbb{P}_{g,k}$ for the empirical average over $\mathcal{I}_{g,k}$, $\hat f:=\hat f_r^{(-k)}$, $\hat w:=\hat w_{r\mid s}^{(-k)}$, $w:=w_{r\mid s}$, $\varepsilon:=Y-f_r(X)$, and $P_g$ also for the expectation over a group-$g$ observation. Note that $P_rw=1$. Because the targeted mean is invariant to multiplying the residual weights by a positive constant, we may replace $\hat w$ by $\hat w/P_r\hat w$, where $P_r\hat w$ is computed with $\hat w$ held fixed and therefore depends only on the data outside fold $k$; this rescaled weight satisfies $P_r\hat w=1$ and, by Assumption~4(i) and (ii), $\|\hat w-w\|_{P_r}=o_p(1)$ with the same rate as before. The fold-specific estimator is
\begin{equation*}
\mathcal{T}_k=\mathbb{P}_{s,k}\hat f+\frac{\mathbb{P}_{r,k}\{\hat w(Y-\hat f)\}}{\mathbb{P}_{r,k}\hat w}.
\end{equation*}
Using $P_s u=P_r(wu)$ for integrable $u$ and $P_r(w\varepsilon)=0$, we decompose
\begin{equation*}
\mathcal{T}_k-\mu_{r\mid s}
=(\mathbb{P}_{s,k}-P_s)f_r+\mathbb{P}_{r,k}(w\varepsilon)+\mathcal{R}_1+\mathcal{R}_2+\mathcal{R}_3,
\end{equation*}
where
\begin{equation*}
\begin{aligned}
\mathcal{R}_1&:=(\mathbb{P}_{s,k}-P_s)(\hat f-f_r)+(\mathbb{P}_{r,k}-P_r)\{\hat w(Y-\hat f)-w\varepsilon\},\\
\mathcal{R}_2&:=P_s(\hat f-f_r)+P_r\{\hat w(f_r-\hat f)\}=P_r\{(w-\hat w)(\hat f-f_r)\},\\
\mathcal{R}_3&:=\mathbb{P}_{r,k}\{\hat w(Y-\hat f)\}\bigl\{(\mathbb{P}_{r,k}\hat w)^{-1}-1\bigr\}.
\end{aligned}
\end{equation*}
Conditionally on the data outside fold $k$, $\hat f$ and $\hat w$ are fixed and the summands of $\mathcal{R}_1$ are centered and independent, with variance bounded by a constant multiple of $(\|\hat f-f_r\|_{P_s}^2+\|\hat f-f_r\|_{P_r}^2+\|\hat w-w\|_{P_r}^2)/n$ under bounded weights and conditional variances. Since $P_s\ll P_r$ with bounded density ratio, $\|\cdot\|_{P_s}$ is bounded by a constant multiple of $\|\cdot\|_{P_r}$, and Chebyshev's inequality gives $\mathcal{R}_1=o_p(n^{-1/2})$ \citep{chernozhukovetal2018}. By the Cauchy--Schwarz inequality, $|\mathcal{R}_2|\le\|\hat w-w\|_{P_r}\|\hat f-f_r\|_{P_r}=o_p(n^{-1/2})$. For $\mathcal{R}_3$, $\mathbb{P}_{r,k}\hat w-1=(\mathbb{P}_{r,k}-P_r)\hat w=O_p(n^{-1/2})$ because $P_r\hat w=1$, and $\mathbb{P}_{r,k}\{\hat w(Y-\hat f)\}=O_p(n^{-1/2})+P_r\{\hat w(f_r-\hat f)\}=O_p(n^{-1/2}+\|\hat f-f_r\|_{P_r})$, so $\mathcal{R}_3=O_p(n^{-1}+n^{-1/2}\|\hat f-f_r\|_{P_r})=o_p(n^{-1/2})$.
Averaging over the $K$ folds, which have equal group-specific sizes up to rounding, gives
\begin{align*}
\tilde\mu_{r\mid s}-\mu_{r\mid s}
&=\frac{1}{n_s}\sum_{i:G_i=s}\{f_r(X_i)-\mu_{r\mid s}\}+\frac{1}{n_r}\sum_{i:G_i=r}w(X_i)\varepsilon_i+o_p(n^{-1/2})\\
&=\frac1n\sum_{i=1}^n\phi_{r\mid s}(O_i)+o_p(n^{-1/2}),
\end{align*}
since $n/n_g-1/\varrho_g=O_p(n^{-1/2})$ multiplies terms of order $O_p(n^{-1/2})$. For $r=s$, $\tilde\mu_{s\mid s}=\bar Y_s$, with influence function $\phi_{s\mid s}$.\\
\indent For the logit fluctuation, the targeted fit $\tilde f:=\psi^{-1}\{\psi(\hat f)+\hat t\}$ solves $\mathbb{P}_{r,k}\{\hat w(Y-\tilde f)\}=0$, so $\mathcal{T}_k=\mathbb{P}_{s,k}\tilde f+\mathbb{P}_{r,k}\{\hat w(Y-\tilde f)\}/\mathbb{P}_{r,k}\hat w$, the identity-fluctuation estimator with $\tilde f$ in place of $\hat f$. The score equation and the boundedness conditions give $\hat t=O_p(n^{-1/2}+\|\hat f-f_r\|_{P_r})$, so $\|\tilde f-f_r\|_{P_r}=O_p(n^{-1/2}+\|\hat f-f_r\|_{P_r})$, and $\tilde f$ depends on fold $k$ only through the scalar $\hat t$, so the class $\{\psi^{-1}(\psi(\hat f)+t):|t|\le1\}$ is Lipschitz in $t$ and the empirical-process term $\mathcal{R}_1$ remains $o_p(n^{-1/2})$ \citep{vanderlaanrose2011}. The argument above therefore applies.\\
\indent Since $h$ is continuously differentiable at the cross-evaluated means, the delta method and Eq.~(6) give the asymptotic linearity of $(\hat\Lambda_h,\hat\Gamma_h)$ with influence functions $(\phi_{\Lambda_h},\phi_{\Gamma_h})$ of Lemma~1(ii), and the multivariate central limit theorem gives asymptotic normality with covariance $V_h^{\mathrm{agg}}$. Because these are the efficient influence functions in the nonparametric model, the estimators are regular and efficient \citep{vandervaart1998}. Consistency of the variance estimator follows from the consistency of the nuisance estimators and the law of large numbers.\\
\indent For double robustness, suppose that $\hat f\to f^\dagger$ and $\hat w\to w^\dagger$ in $L_2(P_r)$, with either $f^\dagger=f_r$ or $w^\dagger=w$. The decomposition above gives $\mathcal{T}_k\to P_sf^\dagger+P_r\{w^\dagger(f_r-f^\dagger)\}/P_rw^\dagger$ in probability. If $f^\dagger=f_r$, the limit is $P_sf_r=\mu_{r\mid s}$; if $w^\dagger=w$, it is $P_sf^\dagger+P_s(f_r-f^\dagger)=\mu_{r\mid s}$. For the logit fluctuation, $\hat t\to t^\dagger$, the unique solution of $P_r[w^\dagger\{f_r-\tilde f^\dagger\}]=0$ with $\tilde f^\dagger:=\psi^{-1}\{\psi(f^\dagger)+t^\dagger\}$, which exists because $P_rw^\dagger>0$ under the bounds of Assumption~4(i), and the limit is $P_s\tilde f^\dagger$. If $f^\dagger=f_r$, then $t^\dagger=0$ and the limit is $\mu_{r\mid s}$; if $w^\dagger=w$, then $P_s\tilde f^\dagger=P_r(w\tilde f^\dagger)=P_r(wf_r)=\mu_{r\mid s}$.
\end{proof}

\subsection{Proof of Theorem~4}\label{sm:thm4}
\begin{proof}
\indent We fix $g$, $H$, and a fold $k$, and we write $\widehat Q:=\widehat Q_{\Omega(H)}^{(k)}$, $Q:=Q_{\Omega(H)}$, $\hat f:=\hat f_g^{(-k)}$, $\hat w:=\hat w_{g,H}^{(k)}$, $w:=w_{g,H}$, and $\varepsilon:=Y-f_g(X)$. Note that $P_gw=1$. The outcome model $\hat f$ does not depend on the data in fold $k$, whereas $\hat w$ may depend on the covariates, but not the responses, of fold $k$: through the empirical hybrid distribution for exponential tilting and through the full-sample scales for the classifier. For the identity fluctuation,
\begin{equation*}
\mathcal{T}_k(g,\widehat Q,\hat w)-\widehat Qf_g
=\widehat Q(\hat f-f_g)+\frac{N_k}{\mathbb{P}_{g,k}\hat w},
\qquad
N_k:=\mathbb{P}_{g,k}\{\hat w(Y-\hat f)\},
\end{equation*}
and we decompose
\begin{equation*}
N_k
=\mathbb{P}_{g,k}(w\varepsilon)+\mathbb{P}_{g,k}\{(\hat w-w)\varepsilon\}+\mathbb{P}_{g,k}\{w(f_g-\hat f)\}+\mathbb{P}_{g,k}\{(\hat w-w)(f_g-\hat f)\}.
\end{equation*}
Conditionally on $\mathcal{X}:=\{(G_i,X_i)\}_{i=1}^n$ and the data outside fold $k$, the second term has mean zero and variance bounded by a constant multiple of $\|\hat w-w\|_{g,k}^2/n$, so it is $o_p(n^{-1/2})$. The third term equals $P_g\{w(f_g-\hat f)\}+o_p(n^{-1/2})=Q(f_g-\hat f)+o_p(n^{-1/2})$, by the argument for $\mathcal{R}_1$ in Section~\ref{sm:thm3} and hybrid overlap. The fourth term is at most $\|\hat w-w\|_{g,k}\|\hat f-f_g\|_{g,k}$ by the Cauchy--Schwarz inequality, with $\|\hat f-f_g\|_{g,k}=O_p(\|\hat f-f_g\|_{P_g})$ because $\hat f$ does not depend on the data in fold $k$, so it is $o_p(n^{-1/2})$ by Assumption~4(ii). Hence, $N_k=O_p(n^{-1/2}+\|\hat f-f_g\|_{P_g})$, and, since $\mathbb{P}_{g,k}\hat w-1=\mathbb{P}_{g,k}(\hat w-w)+(\mathbb{P}_{g,k}-P_g)w=O_p(\|\hat w-w\|_{g,k}+n^{-1/2})$, the normalization changes $N_k$ by $o_p(n^{-1/2})$. Combining,
\begin{equation*}
\mathcal{T}_k(g,\widehat Q,\hat w)-\widehat Qf_g
=(\widehat Q-Q)(\hat f-f_g)+\mathbb{P}_{g,k}(w\varepsilon)+o_p(n^{-1/2})
=\mathbb{P}_{g,k}(w\varepsilon)+o_p(n^{-1/2})
\end{equation*}
by Assumption~4(iii). Averaging over folds and replacing $n/n_g$ by $1/\varrho_g$ as in Section~\ref{sm:thm3} gives
\begin{equation}\label{eq:s11-lin}
\tilde m_g(H)-\frac1K\sum_{k=1}^K\widehat Q_{\Omega(H)}^{(k)}f_g
=\frac1n\sum_{i=1}^n\phi_{g,H}(O_i)+o_p(n^{-1/2}).
\end{equation}
For the logit fluctuation, $\mathcal{T}_k(g,\widehat Q,\hat w)=\widehat Q\tilde f$ with $\tilde f:=\tilde f_{g,H}^{(-k)}$, and the decomposition above applied to the score equation $\mathbb{P}_{g,k}\{\hat w(Y-\tilde f)\}=0$, with $\tilde f$ in place of $\hat f$, gives $Q(\tilde f-f_g)=\mathbb{P}_{g,k}(w\varepsilon)+o_p(n^{-1/2})$; here $\tilde f$ depends on fold $k$ only through the scalar $\hat t=O_p(n^{-1/2}+\|\hat f-f_g\|_{P_g})$, which is handled as in Section~\ref{sm:thm3}. Hence, $\mathcal{T}_k(g,\widehat Q,\hat w)-\widehat Qf_g=(\widehat Q-Q)(\tilde f-f_g)+\mathbb{P}_{g,k}(w\varepsilon)+o_p(n^{-1/2})$, and Assumption~4(iii) gives \eqref{eq:s11-lin}.\\
\indent The coupling-conditional target $\tilde\Gamma_{h,j}$ is obtained from $\hat\Gamma_{h,j}$ by replacing $\tilde m_g(H)$ with $K^{-1}\sum_k\widehat Q_{\Omega(H)}^{(k)}f_g$, which converges to $m_g(H)$ by Assumption~4(iii) for links other than the identity. By \eqref{eq:s11-lin}, the mean value theorem, and the continuity of $h'$,
\begin{align*}
\hat\Gamma_{h,j}-\tilde\Gamma_{h,j}
&=\sum_{H\subseteq[p]\setminus\{j\}}\kappa_{|H|}\,\frac12\sum_{g\in\{A,B\}}
\Bigl\{h'\bigl(m_g(H\cup\{j\})\bigr)\,\mathbb{P}_n\phi_{g,H\cup\{j\}}\\
&\qquad-h'\bigl(m_g(H)\bigr)\,\mathbb{P}_n\phi_{g,H}\Bigr\}+o_p(n^{-1/2})\\
&=\mathbb{P}_n\xi_{h,j}+o_p(n^{-1/2}),
\end{align*}
where $\mathbb{P}_n$ denotes the empirical average over all $n$ units; the sum over coalitions is finite. Under approximate allocation, the same argument applies conditionally on the sampled permutations, with $\kappa_{|H|}$ replaced by the relative frequency with which $H$ is the set of covariates preceding $j$ in the sampled permutations.\\
\indent Conditionally on $\mathcal{X}$, the terms $\xi_{h,j}(O_i)$ are independent with mean zero, because $\mathbb{E}(\varepsilon_i\mid\mathcal{X})=0$, and with conditional covariance $\tfrac14\sum_g\one\{G_i=g\}\varrho_g^{-2}\alpha_{h,g,j}(X_i)\alpha_{h,g,j'}(X_i)\varsigma_g^2(X_i)$, where $\varepsilon_i:=Y_i-f_{G_i}(X_i)$, whose average converges to $(V_h^{\mathrm{cs}})_{jj'}$ by the law of large numbers. Bounded weights and bounded fourth conditional moments give the Lyapunov condition, so the Cram\'er--Wold device gives the conditional, and hence unconditional, asymptotic normality, which proves part (i). Part (ii), double robustness, follows as in Section~\ref{sm:thm3}, with $Q$ in place of $P_s$, the norm $\|\cdot\|_{g,k}$ for the weights, and the stated convergence of $(\widehat Q-Q)(\tilde f-f_g)$ in place of Assumption~4(iii).
\end{proof}

\subsection{Sufficient Conditions for Hybrid Equicontinuity}\label{sm:equicontinuity}
For intermediate $H$, Assumption~4(iii) holds under either of conditions (a) and (b) below.\\
\indent \textit{(a) Mean-square stability.} Suppose that there exist a constant $C$ and a sequence $r_n\to0$ such that, for every bounded function $u$ determined by the data $\mathcal{D}_{-k}$ outside fold $k$,
\begin{equation*}
\mathbb{E}\bigl[\{(\widehat Q_{\Omega(H)}^{(k)}-Q_{\Omega(H)})u\}^2\mid\mathcal{D}_{-k}\bigr]
\le\frac Cn\bigl(\|u\|_{Q_{\Omega(H)}}^2+r_n\|u\|_\infty^2\bigr).
\end{equation*}
Then Chebyshev's inequality gives $(\widehat Q_{\Omega(H)}^{(k)}-Q_{\Omega(H)})u=o_p(n^{-1/2})$ for $u:=\hat f_g^{(-k)}-f_g$, which is determined by $\mathcal{D}_{-k}$, whenever $\|u\|_{Q_{\Omega(H)}}\le\varpi^{-1/2}\|u\|_{P_g}=o_p(1)$ and $\|u\|_\infty=O_p(1)$. For $H\in\{\emptyset,[p]\}$, $\widehat Q_{\Omega(H)}^{(k)}$ is the empirical distribution of an independent sample, and the condition holds with $r_n=0$. For intermediate $H$, it is a stability condition on the empirical MSD coupling. For the logit fluctuation, condition (iii) concerns $\tilde f_{g,H}^{(-k)}=\psi^{-1}\{\psi(\hat f_g^{(-k)})+\hat t\}$; a second-order expansion in $\hat t$ gives $(\widehat Q_{\Omega(H)}^{(k)}-Q_{\Omega(H)})(\tilde f_{g,H}^{(-k)}-\hat f_g^{(-k)})=\hat t\,(\widehat Q_{\Omega(H)}^{(k)}-Q_{\Omega(H)})\{\hat f_g^{(-k)}(1-\hat f_g^{(-k)})\}+O(\hat t^2)$, so, under (a), condition (iii) extends to $\tilde f_{g,H}^{(-k)}$ if, in addition, $\|\hat f_g^{(-k)}-f_g\|_{P_g}=o_p(n^{-1/4})$.\\
\indent \textit{(b) Lipschitz outcome-model error.} The hybrid map $(x_A,x_B)\mapsto x_{\Omega(H)}$ is $1$-Lipschitz from $\mathbb{R}^{2p}$, with the norm $(|x_A|_{\mathrm{st}}^2+|x_B|_{\mathrm{st}}^2)^{1/2}$, to $\mathbb{R}^p$ with $|\cdot|_{\mathrm{st}}$, so the 1-Wasserstein distance satisfies $W_1(\widehat Q_{\Omega(H)}^{(k)},Q_{\Omega(H)})\le W_1(\hat\pi^{(k)},\pi^\star)$. Hence
\begin{equation*}
\bigl|(\widehat Q_{\Omega(H)}^{(k)}-Q_{\Omega(H)})u\bigr|
\le\|u\|_{\mathrm{Lip}}\,W_1(\hat\pi^{(k)},\pi^\star),
\end{equation*}
and the condition holds if $\|\tilde f_{g,H}^{(-k)}-f_g\|_{\mathrm{Lip}}\,W_1(\hat\pi^{(k)},\pi^\star)=o_p(n^{-1/2})$, where $\|\tilde f_{g,H}^{(-k)}-f_g\|_{\mathrm{Lip}}=\|\hat f_g^{(-k)}-f_g\|_{\mathrm{Lip}}$ for the identity fluctuation.\\
\indent \textit{Consistency of the coupling-conditional target.} If $\pi^\star$ is unique and $\hat\pi^{(k)}$ converges weakly to $\pi^\star$ in probability, as follows from the stability of optimal transport \citep{villani2009}, then $\widehat Q_{\Omega(H)}^{(k)}$ converges weakly to $Q_{\Omega(H)}$ by the continuous mapping theorem, and $\widehat Q_{\Omega(H)}^{(k)}f_g\to Q_{\Omega(H)}f_g$ in probability for bounded continuous $f_g$. Hence, under exact allocation, $\tilde\Gamma_{h,j}\to\Gamma_{h,j}$ in probability; under approximate allocation, the limit is the corresponding average over the sampled permutations.

\section{Doubly Robust Estimation: Implementation}\label{sm:implementation}
\indent Algorithm~\ref{alg:procedure} summarizes the computation of Section~4.2.

\begin{figure}[!htbp]
\centering
\begin{minipage}{0.95\linewidth}\hrule\smallskip
\noindent\textbf{Algorithm S1.}\smlabel{alg:procedure}{S1} Cross-fitted DR estimation of the MAD effects.
\smallskip\hrule
\begin{enumerate}[label=Step \arabic*.,leftmargin=*]
\item Partition the sample into $K$ folds stratified by group.
\item For each fold $k$, fit $\hat f_A^{(-k)}$, $\hat f_B^{(-k)}$, and $\hat e^{(-k)}$ on the remaining folds with any regression or probabilistic classification method, using calibrated classifiers for binary responses because the effects are functionals of predicted risks \citep{niculescumizilcaruana2005}.
\item For each fold $k$, compute the empirical MSD coupling $\hat\pi^{(k)}$ from the covariate vectors of fold $k$. If the minimizer is not unique, select the one of maximal entropy $-\sum_{i,i'}\pi_{ii'}\log\pi_{ii'}$, with $0\log0:=0$, which is unique by the strict concavity of the entropy on the convex set of minimizers.
\item For each fold $k$, group $g$, and coalition $H$ used in the allocation, compute the hybrid weights $\hat w_{g,H}^{(k)}$ by exponential tilting (Section~\ref{sm:tilting}), or fit a hybrid-membership classifier $\hat\eta_g^{(-k)}$ on the remaining folds (Section~\ref{sm:classifier}).
\item Compute the targeted cross-evaluated means $\tilde\mu_{r\mid s}$ and, for every coalition used in the allocation, the targeted hybrid means $\tilde m_g(H)$, and obtain $\hat\Lambda_h$, $\hat\Gamma_h$, and $\hat\Gamma_{h,j}$ by the exact or approximate allocation.
\item Estimate the influence functions in Lemma~1 by substituting the nuisance estimators, and form Wald confidence intervals from their empirical covariances and simultaneous intervals for the covariate-specific effects (Section~\ref{sm:simultaneous}).
\end{enumerate}
\hrule\end{minipage}
\end{figure}

\subsection{Approximate Allocation}\label{sm:approx}
For larger $p$, the exact allocation of Section~4.2 is replaced by the approximate allocation
\begin{equation*}
\hat\Gamma_{h,j}^{(R)}
:=
\frac1R\sum_{q=1}^R
\frac12\sum_{g\in\{A,B\}}
\Bigl[h\bigl(\tilde m_g(H_{q,j}\cup\{j\})\bigr)-h\bigl(\tilde m_g(H_{q,j})\bigr)\Bigr],
\qquad j\in[p],
\end{equation*}
where $H_{q,j}$ is the set of covariates preceding $j$ in the $q$th of $R$ independent uniformly random permutations of $[p]$, shared by all covariates and both groups \citep{castroetal2009,mitchelletal2022}. Sharing the permutations makes the marginal contributions telescope within each permutation, which gives the exact adding-up stated in Section~4.2.

\subsection{Hybrid-Membership Classifier}\label{sm:classifier}
The classifier $\hat\eta_g^{(-k)}(x,\one_H)$ is fitted on the folds other than $k$, with the coalition indicator $\one_H\in\{0,1\}^p$ as an additional input, and gives $\hat w_{g,H}^{(k)}:=\hat\eta_g^{(-k)}(\cdot,\one_H)/\{1-\hat\eta_g^{(-k)}(\cdot,\one_H)\}$ for every coalition. From each fold $l\neq k$, 50 coalitions are drawn (all intermediate coalitions if there are fewer) by choosing $|H|$ uniformly from $\{1,\dots,p-1\}$ and $H$ uniformly given its size, which matches the distribution of the intermediate coalitions visited by uniformly random permutations. For each drawn coalition, hybrid covariate vectors sampled from $\hat\pi^{(l)}$ are labeled one and covariate vectors of $\mathcal{I}_{g,l}$ are labeled zero, in equal numbers.

\subsection{Exponential Tilting}\label{sm:tilting}
For fold $k$, group $g$, and coalition $H$, the basis functions are standardized by their means and standard deviations over $\mathcal{I}_{g,k}$, and constant basis functions are dropped. The objective $\log\mathbb{P}_{g,k}\exp(\gamma^\top b)-\gamma^\top\widehat Q_{\Omega(H)}^{(k)}b+\lambda|\gamma|^2/2$ is strictly convex, with gradient $\sum_{i\in\mathcal{I}_{g,k}}q_i(\gamma)b(X_i)-\widehat Q_{\Omega(H)}^{(k)}b+\lambda\gamma$, where the $q_i(\gamma)\propto\exp\{\gamma^\top b(X_i)\}$ sum to one, and Hessian equal to the $q(\gamma)$-weighted covariance matrix of $b$ plus $\lambda I$; it is minimized by Newton's method with backtracking. The target $\widehat Q_{\Omega(H)}^{(k)}b$ is the mean of $b$ over the hybrid covariate vectors of the empirical coupling, weighted by its masses. The penalty $\lambda=1/n_{g,k}$ makes the minimizer exist when the target lies outside the convex hull of $\{b(X_i):i\in\mathcal{I}_{g,k}\}$, in which case the weights concentrate on few units and the ESS is small. Each coalition requires one such fit per fold and group, with $p$ (linear) or $p(p+3)/2$ (quadratic) parameters, and no model training. The weights are consistent for $w_{g,H}$ when $\log w_{g,H}$ is linear in $b$. For Gaussian covariate distributions, under which the hybrid covariate distributions of the MSD coupling are also Gaussian (Section~\ref{sm:true-values}), this holds with the quadratic basis.

\subsection{Computational Complexity}\label{sm:complexity}
With $n_A=n_B=n/2$, the fold-specific MSD couplings are $K$ linear assignment problems of size $n/(2K)$ \citep{kuhn1955}, with total cost $O(n^2p/K+n^3/K^2)$. Under approximate allocation, the DR corrections add $O(Rpn)$ evaluations of the estimated weights and one-dimensional targeting updates to the plug-in cost $O(RpnC_{\mathrm{pred}})$, where $C_{\mathrm{pred}}$ is the cost of evaluating a fitted predictor function at one covariate vector.

\subsection{Simultaneous Inference}\label{sm:simultaneous}
Let $\hat\sigma_j$ be the standard error of $\hat\Gamma_{h,j}$, $t_j=\hat\Gamma_{h,j}/\hat\sigma_j$, and $\hat R_h$ the correlation matrix of $(\hat\Gamma_{h,j})_{j\in[p]}$ estimated from the influence functions of Theorem~4(i). With $c_{1-\alpha}$ the $(1-\alpha)$ quantile of $\max_{j\in[p]}|Z_j|$ for $Z\sim\mathcal{N}(0,\hat R_h)$, computed by Monte Carlo, the intervals $\hat\Gamma_{h,j}\pm c_{1-\alpha}\hat\sigma_j$, $j\in[p]$, have asymptotic simultaneous coverage $1-\alpha$ for $(\tilde\Gamma_{h,j})_{j\in[p]}$ \citep{hothornetal2008}. For adjusted $p$-values, let $|t_{(1)}|\ge\dots\ge|t_{(p)}|$ and $S_l$ the indices of $|t_{(l)}|,\dots,|t_{(p)}|$; the step-down values $\tilde p_{(m)}=\max_{l\le m}\mathbb{P}\{\max_{j\in S_l}|Z_j|\ge|t_{(l)}|\}$ control the familywise error rate asymptotically \citep{romanowolf2005}. Both take $p$ as fixed.

\section{Simulation Studies}\label{sm:simulation}
\subsection{Study Designs}\label{sm:designs}
\noindent \textbf{Study 1.} The constructions under Regimes~I and II are given in Section~\ref{sm:true-values}. At $\lambda_U=0$, Theorems~1 and 2 imply that $\Lambda$, $\Gamma$, and $\Gamma_j$ equal their causal counterparts. For $\lambda_U>0$, Proposition~1 gives biases of $\Lambda$ and $\Gamma$ of equal size and opposite sign, and Proposition~\ref{prop:s-sens2} bounds the bias of $\Gamma_j$ under Regime~II.\\
\noindent \textbf{Study 2.} For $p=2$, the empirical $\mathbb{E}_P\{(w^{\pi^{\mathrm{ind}}}_{g,\{1\}})^2\}$ is compared with its closed form (Section~\ref{sm:prop2}) for $\rho\in\{0.1,0.2,0.3,0.4,0.5\}$. For $p=4$, the ESS$/n$ of the true hybrid weights, $1/\mathbb{E}_{P_g}(w_{g,H}^2)$, is computed in closed form (Section~\ref{sm:true-values}). We also report the absolute difference between the mean prediction errors at hybrid and at observed covariate vectors (Proposition~3(i)), averaged over groups and intermediate coalitions.\\
\noindent \textbf{Study 3.} The variances of $X_1$ and $X_2$ in group $A$ are multiplied by $1.5$, so that the logit of the propensity score is quadratic. The setting $\varrho_A=0.3$ is added at $n=2{,}000$. Theorem~3 predicts negligible bias whenever one nuisance model is correct, nominal coverage with the super learner, and $n$-scaled variances approaching the diagonal of $V_h^{\mathrm{agg}}$.\\
\noindent \textbf{Study 4.} The approximate allocation for $p=20$ uses $R=200$ permutations. The single hybrid-membership classifier is compared for continuous responses only. Theorem~4 predicts nominal coverage of $\tilde\Gamma_{h,j}$, whereas the coverage of $\Gamma_{h,j}$ may fall short because these intervals do not include the variability of $\tilde\Gamma_{h,j}-\Gamma_{h,j}$ (Section~4.3).\\
\noindent \textbf{Nuisance estimators.} The correctly specified outcome models are linear or logistic regressions on $x_1,\dots,x_p$ and the nonlinear terms $x_2^2$, $x_1x_3$, $\sin(x_4)$, and $x_2x_3$ of Eq.~(10); they remain correct in Study~1 under Regime~II (Section~\ref{sm:true-values}), where $f_g$ contains an additional linear term. The correctly specified membership model is a logistic regression on the linear, squared, and cross-product terms of $x$. The super-learner library consists of generalized linear models, generalized additive models, random forests, and gradient boosting, with five-fold internal cross-validation, and the hybrid density ratios are estimated by exponential tilting with the quadratic basis for $p=4$ and the linear basis for $p\ge10$. In the classifier comparison of Study~4, the same library is used for the hybrid-membership classifier, which is trained on at most 20{,}000 rows for each fold and group. Predicted probabilities, including predicted risks for binary responses, are bounded to $[10^{-3},1-10^{-3}]$, and the weights are not truncated.

\subsection{True Values}\label{sm:true-values}
We computed $m_g(H)$ by Monte Carlo integration with $10^7$ draws and the causal estimands of Section~3 from simulated potential outcomes; for $p=20$, $\Gamma_{h,j}$ uses approximate allocation with 1{,}000 random permutations. In each replicate, we computed the coupling-conditional targets $\tilde\Gamma_{h,j}$ from the realized empirical couplings, the true predictor functions, and, for $p=20$, the sampled permutations.\\
\noindent \textbf{MSD coupling and hybrid covariate distributions.} In the simulations, $J=[p]$. We write $\mathrm{diag}(s)$ for the diagonal matrix of the scales $s_j$, $\widetilde\Sigma_g:=\mathrm{diag}(s)^{-1}\Sigma_{X_g}\,\mathrm{diag}(s)^{-1}$, and $I_H$ for the diagonal matrix with $(I_H)_{jj}=\one\{j\in H\}$. The optimal transport map between Gaussian distributions under squared Euclidean cost is affine \citep{peyrecuturi2019}, so, transforming back from the standardized coordinates, $\pi^\star=(T,\mathrm{id})_{\#}P_B$ with
\begin{equation*}
T(x)=\mu_{X_A}+\Xi(x-\mu_{X_B}),
\qquad
\Xi:=\mathrm{diag}(s)\,\widetilde\Sigma_B^{-1/2}\bigl(\widetilde\Sigma_B^{1/2}\widetilde\Sigma_A\widetilde\Sigma_B^{1/2}\bigr)^{1/2}\widetilde\Sigma_B^{-1/2}\,\mathrm{diag}(s)^{-1}.
\end{equation*}
Hence, $X_{\Omega(H)}=I_HT(X_B)+(I_p-I_H)X_B$, and, with $\Xi_H:=I_H\Xi+I_p-I_H$,
\begin{equation*}
Q_{\Omega(H)}=\mathcal{N}_p\bigl(I_H\mu_{X_A}+(I_p-I_H)\mu_{X_B},\;\Xi_H\Sigma_{X_B}\Xi_H^\top\bigr).
\end{equation*}
Under the independence coupling, $Q_{\Omega(H)}^{\pi^{\mathrm{ind}}}$ is Gaussian with mean $I_H\mu_{X_A}+(I_p-I_H)\mu_{X_B}$ and block-diagonal covariance with blocks $(\Sigma_{X_A})_{HH}$ and $(\Sigma_{X_B})_{H^cH^c}$. The density ratios $w_{g,H}$ are ratios of Gaussian densities. For $Q=\mathcal{N}_p(a,\mathcal{A})$ and $P_g=\mathcal{N}_p(b,\mathcal{B})$, with $\Theta:=2\mathcal{A}^{-1}-\mathcal{B}^{-1}$ and $v:=2\mathcal{A}^{-1}a-\mathcal{B}^{-1}b$,
\begin{equation*}
\mathbb{E}_{P_g}\Bigl\{\Bigl(\frac{\mathrm{d}Q}{\mathrm{d}P_g}\Bigr)^2\Bigr\}
=
\frac{|\mathcal{B}|^{1/2}}{|\mathcal{A}|\,|\Theta|^{1/2}}
\exp\Bigl(\tfrac12v^\top\Theta^{-1}v-a^\top\mathcal{A}^{-1}a+\tfrac12b^\top\mathcal{B}^{-1}b\Bigr)
\end{equation*}
if $\Theta$ is positive definite, and the second moment is infinite otherwise. Its reciprocal is the limit of ESS$/n_{g,k}$ for the true weights, reported in Study~2.\\
\noindent \textbf{Study 1 under Regime I.} We draw $U\sim\mathcal{N}(0,1)$, then $G$ with $\mathbb{P}(G=A\mid U)=\operatorname{expit}(U+a_G)$, where $a_G$ is chosen so that $\mathbb{P}(G=A)=\varrho_A$, and then $X\mid G$ as in Section~5.1, so that $U\indep X\mid G$. With $Y(g)=\upsilon_g(X)+\lambda_UU+\varepsilon$, the residual difference of Proposition~1 is constant, $\beta_g(x)=\lambda_Ud_U$ with $d_U:=\mathbb{E}(U\mid G=A)-\mathbb{E}(U\mid G=B)$, which we compute by numerical integration, so that $\Lambda-\tfrac12(\mathrm{ATT}+\mathrm{ATC})=\lambda_Ud_U$. Since $\tau(x)=0.5+0.5x_1+0.5x_2x_3$, $\mathrm{ATT}$ and $\mathrm{ATC}$ follow from the first two moments of $P_A$ and $P_B$.\\
\noindent \textbf{Study 1 under Regime II.} Within each group, $(X,U)$ is jointly Gaussian with $X\sim\mathcal{N}_p(\mu_{X_g},\Sigma_{X_g})$, $U\sim\mathcal{N}(0,1)$, $\operatorname{Cov}(X_1,U)=0.5$, and $\operatorname{Cov}(X_j,U)=0$ for $j\ge2$, so that $P_A$ and $P_B$ are unchanged and $\mathbb{E}(U\mid X=x,G=g)=0.5(\Sigma_{X_g}^{-1})_{1\cdot}(x-\mu_{X_g})$, where $(\Sigma_{X_g}^{-1})_{1\cdot}$ is the first row of $\Sigma_{X_g}^{-1}$. With $Y(z)=\upsilon_g(z)+\lambda_UU+\varepsilon$ and the MSD-induced intervention applied to each unit with its $U$ held fixed, $\vartheta_g(H)=\mathbb{E}\{\upsilon_g(X_{\Omega(H)})\}$, whereas $f_g(x)=\upsilon_g(x)+0.5\lambda_U(\Sigma_{X_g}^{-1})_{1\cdot}(x-\mu_{X_g})$, so that
\begin{equation*}
m_g(H)-\vartheta_g(H)=0.5\lambda_U(\Sigma_{X_g}^{-1})_{1\cdot}\{\mathbb{E}(X_{\Omega(H)})-\mu_{X_g}\}.
\end{equation*}
The residual confounding of Section~\ref{sm:sens2} is $b_g(z\mid x)=0.5\lambda_U(\Sigma_{X_g}^{-1})_{1\cdot}(x-z)$, which satisfies the Lipschitz condition of Proposition~\ref{prop:s-sens2} with $L_b=0.5\lambda_U\max_g|\mathrm{diag}(s)(\Sigma_{X_g}^{-1})_{1\cdot}^\top|$, where $|\cdot|$ is the Euclidean norm.

\subsection{Numerical Results}\label{sm:sim-results}
Tables~S1--S6 report the results of Studies 1--4 (Section~5.2).\\
\noindent \textbf{Study 2.} At $\delta=0$, the largest estimated change of the hybrid means relative to the empty coalition was 0.10--0.12 under the MSD coupling (true value 0), against 0.41 and 0.71 under the independence coupling for $\rho=0.5$ and 0.8 (true values 0.38 and 0.72). For $\rho=0.8$, the absolute difference between the mean prediction errors at hybrid and at observed covariate vectors was 0.011--0.180 under the MSD coupling and 0.206--0.395 under the independence coupling (Table~S2). For $p=2$, the second moment of the independence-coupling weights agreed with its closed form (Section~\ref{sm:prop2}) to within 1\% for $\rho\le0.3$ and 5\% for $\rho=0.4$; at $\rho=0.5$, where it is infinite, its empirical values were heavy-tailed, with a maximum of 13.0 over replicates (Table~S3).\\
\noindent \textbf{Study 4.} With the true density ratios, the coverage of the intervals for $\tilde\Gamma_{h,j}$ was between 0.89 and 0.95, lowest for continuous responses with $p=4$ (Table~S6). The true density ratios $w_{g,H}$ reweight $P_g$ toward $Q_{\Omega(H)}$ rather than toward $\widehat Q_{\Omega(H)}^{(k)}$, on which $\tilde\Gamma_{h,j}$ is defined, whereas the tilting weights match the mean of $b$ under $\widehat Q_{\Omega(H)}^{(k)}$ and thus remove, up to $\lambda\hat\gamma$, the part of the outcome-model error that is linear in $b$ (Section~4.2). With a single classifier, the coverage for continuous responses was between 0.92 and 0.96 for $p=4$ but between 0.36 and 0.64 for $p=10$ and $20$, with standard errors of 26--51\% of the standard deviations of $\hat\Gamma_{h,j}-\tilde\Gamma_{h,j}$. The classifier was trained on 200 randomly drawn coalitions for each fold and group (Section~\ref{sm:classifier}), whereas the allocation used 1{,}022 coalitions for $p=10$ and up to 3{,}800 for $p=20$. For the population values $\Gamma_{h,j}$, the coverage was 0.69--0.94 with tilting and 0.68--0.94 with the true density ratios, lowest for continuous responses with $p=4$, because the intervals do not include the variability of $\tilde\Gamma_{h,j}-\Gamma_{h,j}$ (Section~4.3).
\IfFileExists{tables/table_study1.tex}{\begin{table}[!htbp]
\centering
\caption{Study 1: identification. Bias of the DR estimates relative to the causal effects, with the prediction of Proposition~1 (Regime~I) or the population bias (Regime~II) in parentheses; for $\Gamma_j$, the largest absolute bias over covariates with the bound of Proposition~\ref{prop:s-sens2} in parentheses; coverage of 95\% intervals for the causal $\Lambda$ and $\Gamma$ and mean coverage for the coupling-conditional $\tilde\Gamma_j$.}
\label{tab:s-study1}
\footnotesize
\renewcommand{\arraystretch}{1.1}
\begin{tabular}{llcccccc}
\toprule
Regime & $\lambda_U$ & $\Lambda$: bias & $\Gamma$: bias & $\Gamma_j$: max $|$bias$|$ & Cov.\ $\Lambda$ & Cov.\ $\Gamma$ & Cov.\ $\tilde\Gamma_j$ \\
\midrule
I & 0.00 & $-$0.007 (0.000) & $-$0.001 (0.000) & 0.007 (--) & 0.925 & 0.965 & 0.949 \\
 & 0.25 & 0.199 (0.207) & $-$0.207 ($-$0.207) & -- & 0.045 & 0.455 & 0.939 \\
 & 0.50 & 0.405 (0.413) & $-$0.413 ($-$0.413) & -- & 0.000 & 0.010 & 0.938 \\
 & 1.00 & 0.817 (0.826) & $-$0.826 ($-$0.826) & -- & 0.000 & 0.000 & 0.943 \\
II & 0.00 & 0.001 (0.000) & 0.005 (0.000) & 0.008 (0.000) & 0.970 & 0.960 & 0.958 \\
 & 0.25 & $-$0.041 ($-$0.042) & 0.047 (0.042) & 0.091 (0.264) & 0.895 & 0.940 & 0.958 \\
 & 0.50 & $-$0.082 ($-$0.083) & 0.089 (0.083) & 0.175 (0.527) & 0.700 & 0.880 & 0.954 \\
 & 1.00 & $-$0.165 ($-$0.167) & 0.174 (0.167) & 0.342 (1.054) & 0.315 & 0.650 & 0.948 \\
\bottomrule
\end{tabular}
\vspace{3pt}
\parbox{\linewidth}{\footnotesize Correctly specified nuisance models with true hybrid density ratios; 200 replicates per setting. Under Regime~I with $\lambda_U>0$, the covariate-specific reference values are not causal effects and are omitted.}
\end{table}
}{}
\IfFileExists{tables/table_study2.tex}{\begin{table}[!htbp]
\centering
\caption{Study 2: MSD versus independence coupling. Largest absolute change of the estimated hybrid means relative to the empty coalition, with the true value in parentheses; ESS of the true hybrid weights, $1/\mathbb{E}_{P_g}(w_{g,H}^2)$, and mean ESS$/n_{g,k}$ of the estimated weights, both averaged over groups and intermediate coalitions; root mean squared error of $\hat\Gamma_j$ (pooled over covariates); and absolute difference between the mean errors of the fitted outcome models at hybrid and at observed covariate vectors (Proposition~3(i)), averaged over groups and intermediate coalitions.}
\label{tab:s-study2}
\footnotesize
\renewcommand{\arraystretch}{1.1}
\begin{tabular}{cc cccc cccc}
\toprule
& & \multicolumn{4}{c}{MSD coupling} & \multicolumn{4}{c}{Independence coupling} \\
\cmidrule(lr){3-6}\cmidrule(lr){7-10}
$\rho$ & $\delta$ & Change & ESS & RMSE & Error diff. & Change & ESS & RMSE & Error diff. \\
\midrule
0.0 & 0.0 & 0.10 (0.00) & 1.00 / 0.93 & 0.037 & 0.013 & 0.10 (0.00) & 1.00 / 0.92 & 0.036 & 0.013 \\
0.0 & 0.5 & 1.43 (1.42) & 0.62 / 0.55 & 0.044 & 0.050 & 1.43 (1.42) & 0.62 / 0.55 & 0.043 & 0.050 \\
0.0 & 1.0 & 3.68 (3.51) & 0.18 / 0.17 & 0.075 & 0.178 & 3.68 (3.51) & 0.18 / 0.16 & 0.075 & 0.178 \\
0.5 & 0.0 & 0.11 (0.00) & 1.00 / 0.92 & 0.038 & 0.012 & 0.41 (0.38) & 0.00 / 0.38 & 0.037 & 0.075 \\
0.5 & 0.5 & 1.42 (1.42) & 0.59 / 0.53 & 0.044 & 0.047 & 1.42 (1.42) & 0.00 / 0.22 & 0.047 & 0.112 \\
0.5 & 1.0 & 3.56 (3.51) & 0.14 / 0.13 & 0.072 & 0.146 & 3.56 (3.51) & 0.00 / 0.07 & 0.083 & 0.219 \\
0.8 & 0.0 & 0.12 (0.00) & 1.00 / 0.89 & 0.038 & 0.011 & 0.71 (0.72) & 0.00 / 0.05 & 0.037 & 0.206 \\
0.8 & 0.5 & 1.42 (1.41) & 0.35 / 0.33 & 0.049 & 0.058 & 1.42 (1.42) & 0.00 / 0.04 & 0.070 & 0.253 \\
0.8 & 1.0 & 3.54 (3.51) & 0.03 / 0.05 & 0.093 & 0.180 & 3.54 (3.51) & 0.00 / 0.02 & 0.130 & 0.395 \\
\bottomrule
\end{tabular}
\vspace{3pt}
\parbox{\linewidth}{\footnotesize ESS: true / estimated; a true ESS of 0.00 under the independence coupling with $\rho>0$ means that the second moment of the weights is infinite for every intermediate coalition. Super-learner nuisance estimators; 200 replicates per setting.}
\end{table}
}{}
\IfFileExists{tables/table_study2_weights.tex}{\begin{table}[!htbp]
\centering
\caption{Study 2, $p=2$ and $\delta=0$: empirical second moment $\mathbb{E}_P\{(w^{\pi^{\mathrm{ind}}}_{g,\{1\}})^2\}$ of the independence-coupling weights over replicates and groups, against its closed form (Section~\ref{sm:prop2}).}
\label{tab:s-study2-weights}
\footnotesize
\renewcommand{\arraystretch}{1.1}
\begin{tabular}{cccccc}
\toprule
$\rho$ & Closed form & Mean & Median & 90\% quantile & Maximum \\
\midrule
0.1 & 1.010 & 1.010 & 1.010 & 1.019 & 1.031 \\
0.2 & 1.047 & 1.047 & 1.046 & 1.073 & 1.115 \\
0.3 & 1.137 & 1.132 & 1.121 & 1.207 & 1.454 \\
0.4 & 1.400 & 1.339 & 1.277 & 1.546 & 3.184 \\
0.5 & $\infty$ & 1.908 & 1.592 & 2.601 & 13.000 \\
\bottomrule
\end{tabular}
\end{table}
}{}
\IfFileExists{tables/table_study3_continuous.tex}{\begin{table}[!htbp]
\centering
\caption{Study 3: aggregate effects, continuous responses. Bias of the DR estimates with the coverage of 95\% intervals in parentheses, by nuisance specification, and the ratio of $n$ times the empirical variance to the efficiency bound $V_h^{\mathrm{agg}}$ with both models correct.}
\label{tab:s-study3-continuous}
\footnotesize
\renewcommand{\arraystretch}{1.1}
\begin{tabular}{cc cccccc c}
\toprule
$n$ & $\varrho_A$ & \begin{tabular}[b]{@{}c@{}}Both\\correct\end{tabular} & \begin{tabular}[b]{@{}c@{}}Outcome\\correct\end{tabular} & \begin{tabular}[b]{@{}c@{}}Membership\\correct\end{tabular} & \begin{tabular}[b]{@{}c@{}}Both\\misspecified\end{tabular} & \begin{tabular}[b]{@{}c@{}}Super\\learner\end{tabular} & DR-oracle & $n\mathrm{Var}/V$ \\
\midrule
\multicolumn{9}{l}{Difference, $\Lambda$} \\
500 & 0.5 & $-$0.009 (0.93) & $-$0.008 (0.94) & 0.035 (0.98) & 0.371 (0.62) & 0.036 (0.94) & 0.021 (0.93) & 1.14 \\
1,000 & 0.5 & $-$0.009 (0.93) & $-$0.008 (0.92) & 0.004 (0.98) & 0.376 (0.33) & 0.016 (0.94) & 0.010 (0.91) & 1.20 \\
2,000 & 0.5 & $-$0.002 (0.94) & $-$0.003 (0.95) & 0.010 (0.99) & 0.376 (0.09) & 0.014 (0.95) & 0.005 (0.94) & 0.98 \\
2,000 & 0.3 & 0.000 (0.95) & $-$0.001 (0.97) & 0.011 (0.99) & 0.392 (0.20) & 0.013 (0.95) & 0.004 (0.95) & 0.99 \\
\multicolumn{9}{l}{Difference, $\Gamma$} \\
500 & 0.5 & 0.000 (0.94) & $-$0.001 (0.95) & $-$0.043 (0.93) & $-$0.380 (0.63) & $-$0.045 (0.94) & $-$0.030 (0.92) & 1.06 \\
1,000 & 0.5 & 0.007 (0.95) & 0.007 (0.95) & $-$0.006 (0.94) & $-$0.378 (0.39) & $-$0.018 (0.92) & $-$0.011 (0.94) & 0.96 \\
2,000 & 0.5 & 0.001 (0.94) & 0.001 (0.95) & $-$0.012 (0.95) & $-$0.377 (0.08) & $-$0.016 (0.93) & $-$0.007 (0.94) & 0.90 \\
2,000 & 0.3 & 0.011 (0.95) & 0.012 (0.95) & $-$0.001 (0.97) & $-$0.381 (0.27) & $-$0.002 (0.95) & 0.006 (0.96) & 0.83 \\
\bottomrule
\end{tabular}
\vspace{3pt}
\parbox{\linewidth}{\footnotesize 200 replicates per setting.}
\end{table}
}{}
\IfFileExists{tables/table_study3_binary.tex}{\begin{table}[!htbp]
\centering
\caption{Study 3: aggregate effects, binary responses. Bias of the DR estimates with the coverage of 95\% intervals in parentheses, by nuisance specification, and the ratio of $n$ times the empirical variance to the efficiency bound $V_h^{\mathrm{agg}}$ with both models correct.}
\label{tab:s-study3-binary}
\footnotesize
\renewcommand{\arraystretch}{1.1}
\begin{tabular}{cc cccccc c}
\toprule
$n$ & $\varrho_A$ & \begin{tabular}[b]{@{}c@{}}Both\\correct\end{tabular} & \begin{tabular}[b]{@{}c@{}}Outcome\\correct\end{tabular} & \begin{tabular}[b]{@{}c@{}}Membership\\correct\end{tabular} & \begin{tabular}[b]{@{}c@{}}Both\\misspecified\end{tabular} & \begin{tabular}[b]{@{}c@{}}Super\\learner\end{tabular} & DR-oracle & $n\mathrm{Var}/V$ \\
\midrule
\multicolumn{9}{l}{Risk difference, $\Lambda$} \\
500 & 0.5 & 0.001 (0.92) & 0.002 (0.92) & $-$0.001 (0.95) & 0.037 (0.82) & 0.004 (0.94) & 0.001 (0.92) & 1.29 \\
1,000 & 0.5 & $-$0.001 (0.93) & $-$0.001 (0.94) & $-$0.003 (0.95) & 0.035 (0.79) & $-$0.001 (0.94) & $-$0.001 (0.94) & 1.25 \\
2,000 & 0.5 & $-$0.001 (0.94) & $-$0.001 (0.93) & $-$0.001 (0.97) & 0.034 (0.66) & $-$0.001 (0.94) & $-$0.001 (0.95) & 1.01 \\
2,000 & 0.3 & $-$0.002 (0.93) & $-$0.002 (0.92) & $-$0.001 (0.97) & 0.035 (0.67) & $-$0.002 (0.93) & $-$0.003 (0.93) & 1.13 \\
\multicolumn{9}{l}{Risk difference, $\Gamma$} \\
500 & 0.5 & $-$0.001 (0.94) & $-$0.002 (0.95) & 0.001 (0.92) & $-$0.037 (0.71) & $-$0.004 (0.93) & $-$0.001 (0.94) & 1.27 \\
1,000 & 0.5 & 0.000 (0.93) & $-$0.001 (0.94) & 0.001 (0.93) & $-$0.036 (0.52) & $-$0.001 (0.91) & $-$0.001 (0.92) & 1.23 \\
2,000 & 0.5 & $-$0.001 (0.94) & $-$0.001 (0.95) & $-$0.001 (0.91) & $-$0.036 (0.23) & 0.000 (0.93) & $-$0.001 (0.95) & 1.12 \\
2,000 & 0.3 & 0.001 (0.94) & 0.001 (0.95) & 0.000 (0.94) & $-$0.037 (0.34) & 0.001 (0.94) & 0.001 (0.94) & 0.98 \\
\multicolumn{9}{l}{Log risk ratio, $\Lambda$} \\
500 & 0.5 & 0.002 (0.92) & 0.003 (0.93) & $-$0.001 (0.95) & 0.082 (0.83) & 0.008 (0.94) & 0.003 (0.94) & 1.27 \\
1,000 & 0.5 & $-$0.003 (0.93) & $-$0.001 (0.94) & $-$0.005 (0.94) & 0.077 (0.81) & $-$0.001 (0.95) & $-$0.002 (0.93) & 1.29 \\
2,000 & 0.5 & $-$0.002 (0.94) & $-$0.003 (0.93) & $-$0.002 (0.95) & 0.076 (0.68) & $-$0.004 (0.94) & $-$0.002 (0.94) & 1.06 \\
2,000 & 0.3 & $-$0.006 (0.93) & $-$0.005 (0.92) & $-$0.004 (0.97) & 0.077 (0.68) & $-$0.006 (0.93) & $-$0.007 (0.92) & 1.15 \\
\multicolumn{9}{l}{Log risk ratio, $\Gamma$} \\
500 & 0.5 & $-$0.001 (0.94) & $-$0.003 (0.94) & 0.001 (0.92) & $-$0.081 (0.70) & $-$0.008 (0.93) & $-$0.002 (0.94) & 1.23 \\
1,000 & 0.5 & 0.000 (0.94) & $-$0.002 (0.95) & 0.002 (0.94) & $-$0.080 (0.55) & $-$0.002 (0.94) & $-$0.001 (0.94) & 1.16 \\
2,000 & 0.5 & $-$0.002 (0.92) & $-$0.002 (0.93) & $-$0.003 (0.91) & $-$0.081 (0.26) & $-$0.001 (0.93) & $-$0.003 (0.94) & 1.19 \\
2,000 & 0.3 & 0.002 (0.96) & 0.001 (0.95) & 0.000 (0.94) & $-$0.082 (0.35) & 0.002 (0.94) & 0.003 (0.95) & 0.98 \\
\multicolumn{9}{l}{Log odds ratio, $\Lambda$} \\
500 & 0.5 & 0.004 (0.92) & 0.008 (0.93) & $-$0.002 (0.95) & 0.152 (0.82) & 0.016 (0.94) & 0.006 (0.93) & 1.29 \\
1,000 & 0.5 & $-$0.005 (0.93) & $-$0.002 (0.94) & $-$0.009 (0.95) & 0.142 (0.79) & $-$0.002 (0.94) & $-$0.003 (0.94) & 1.25 \\
2,000 & 0.5 & $-$0.003 (0.94) & $-$0.004 (0.93) & $-$0.003 (0.96) & 0.140 (0.67) & $-$0.005 (0.94) & $-$0.003 (0.94) & 1.01 \\
2,000 & 0.3 & $-$0.009 (0.93) & $-$0.008 (0.91) & $-$0.006 (0.96) & 0.143 (0.70) & $-$0.009 (0.93) & $-$0.011 (0.93) & 1.13 \\
\multicolumn{9}{l}{Log odds ratio, $\Gamma$} \\
500 & 0.5 & 0.000 (0.94) & $-$0.004 (0.95) & 0.006 (0.92) & $-$0.148 (0.75) & $-$0.012 (0.93) & $-$0.002 (0.94) & 1.26 \\
1,000 & 0.5 & 0.001 (0.94) & $-$0.002 (0.94) & 0.005 (0.94) & $-$0.146 (0.53) & $-$0.002 (0.92) & $-$0.001 (0.92) & 1.21 \\
2,000 & 0.5 & $-$0.004 (0.93) & $-$0.003 (0.94) & $-$0.004 (0.93) & $-$0.147 (0.24) & $-$0.002 (0.93) & $-$0.004 (0.94) & 1.12 \\
2,000 & 0.3 & 0.004 (0.94) & 0.003 (0.96) & 0.001 (0.94) & $-$0.148 (0.37) & 0.004 (0.93) & 0.006 (0.95) & 0.98 \\
\bottomrule
\end{tabular}
\vspace{3pt}
\parbox{\linewidth}{\footnotesize 200 replicates per setting.}
\end{table}
}{}
\IfFileExists{tables/table_study4.tex}{\begin{table}[!htbp]
\centering
\caption{Study 4: covariate-specific effects. Mean coverage of 95\% intervals over covariates for the coupling-conditional targets $\tilde\Gamma_{h,j}$ and for the population values $\Gamma_{h,j}$, ratio of the mean standard error to the standard deviation of $\hat\Gamma_{h,j}-\tilde\Gamma_{h,j}$, mean ESS$/n_{g,k}$ of the hybrid weights, and standard deviation of $\tilde\Gamma_{h,j}-\Gamma_{h,j}$ relative to the mean standard error, with hybrid density ratios estimated by exponential tilting, by a single hybrid-membership classifier (continuous responses), and with the true density ratios.}
\label{tab:s-study4}
\footnotesize
\renewcommand{\arraystretch}{1.1}
\begin{tabular}{lcc ccccc ccc cc}
\toprule
& & & \multicolumn{5}{c}{Exponential tilting} & \multicolumn{3}{c}{Classifier} & \multicolumn{2}{c}{True density ratios} \\
\cmidrule(lr){4-8}\cmidrule(lr){9-11}\cmidrule(lr){12-13}
Response & $p$ & $n$ & Cov.\ $\tilde\Gamma_j$ & Cov.\ $\Gamma_j$ & \begin{tabular}[b]{@{}c@{}}SE\\ratio\end{tabular} & ESS$/n$ & \begin{tabular}[b]{@{}c@{}}Target\\SD\end{tabular} & Cov.\ $\tilde\Gamma_j$ & \begin{tabular}[b]{@{}c@{}}SE\\ratio\end{tabular} & ESS$/n$ & Cov.\ $\tilde\Gamma_j$ & Cov.\ $\Gamma_j$ \\
\midrule
Continuous & 4 & 500 & 0.948 & 0.741 & 1.01 & 0.42 & 1.56 & 0.915 & 0.90 & 0.11 & 0.889 & 0.680 \\
 & 4 & 1,000 & 0.950 & 0.723 & 1.01 & 0.47 & 1.68 & 0.944 & 0.92 & 0.08 & 0.887 & 0.704 \\
 & 4 & 2,000 & 0.938 & 0.688 & 0.98 & 0.53 & 1.90 & 0.960 & 1.02 & 0.09 & 0.917 & 0.705 \\
 & 10 & 500 & 0.925 & 0.844 & 0.90 & 0.30 & 0.90 & 0.642 & 0.51 & 0.36 & 0.910 & 0.842 \\
 & 10 & 1,000 & 0.948 & 0.858 & 0.99 & 0.31 & 0.89 & 0.560 & 0.44 & 0.43 & 0.931 & 0.858 \\
 & 10 & 2,000 & 0.952 & 0.835 & 0.98 & 0.32 & 1.00 & 0.472 & 0.39 & 0.55 & 0.941 & 0.839 \\
 & 20 & 500 & 0.882 & 0.826 & 0.81 & 0.23 & 0.77 & 0.522 & 0.38 & 0.26 & 0.924 & 0.884 \\
 & 20 & 1,000 & 0.922 & 0.877 & 0.92 & 0.17 & 0.68 & 0.430 & 0.31 & 0.29 & 0.929 & 0.892 \\
 & 20 & 2,000 & 0.946 & 0.897 & 0.99 & 0.16 & 0.63 & 0.358 & 0.26 & 0.40 & 0.943 & 0.896 \\
Binary & 4 & 500 & 0.970 & 0.910 & 1.05 & 0.42 & 0.61 & -- & -- & -- & 0.932 & 0.834 \\
 & 4 & 1,000 & 0.956 & 0.880 & 1.02 & 0.47 & 0.70 & -- & -- & -- & 0.924 & 0.839 \\
 & 4 & 2,000 & 0.963 & 0.876 & 1.03 & 0.53 & 0.82 & -- & -- & -- & 0.943 & 0.839 \\
 & 10 & 500 & 0.934 & 0.907 & 0.95 & 0.30 & 0.39 & -- & -- & -- & 0.920 & 0.905 \\
 & 10 & 1,000 & 0.954 & 0.929 & 1.02 & 0.31 & 0.40 & -- & -- & -- & 0.936 & 0.910 \\
 & 10 & 2,000 & 0.958 & 0.925 & 1.01 & 0.32 & 0.46 & -- & -- & -- & 0.945 & 0.913 \\
 & 20 & 500 & 0.930 & 0.915 & 0.93 & 0.23 & 0.32 & -- & -- & -- & 0.935 & 0.931 \\
 & 20 & 1,000 & 0.950 & 0.936 & 0.99 & 0.17 & 0.28 & -- & -- & -- & 0.938 & 0.935 \\
 & 20 & 2,000 & 0.954 & 0.939 & 1.01 & 0.16 & 0.26 & -- & -- & -- & 0.945 & 0.931 \\
\bottomrule
\end{tabular}
\vspace{3pt}
\parbox{\linewidth}{\footnotesize Difference scale for continuous responses and log odds ratio scale for binary responses; exact allocation for $p\le10$ and 200 permutations for $p=20$; tilting basis quadratic for $p=4$ and linear for $p\ge10$; 200 replicates per setting.}
\end{table}
}{}
\FloatBarrier

\section{Antibiotic Exposure and Type~1 Diabetes}\label{sm:application}
\begin{figure}[!htbp]
\centering
\includegraphics[width=\linewidth]{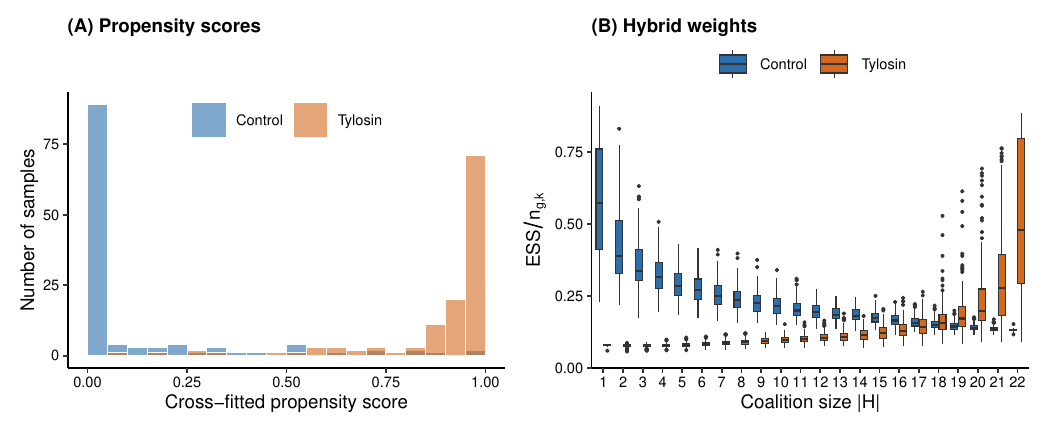}
\caption{Overlap diagnostics: (A) cross-fitted propensity scores; (B) effective sample sizes of the hybrid weights relative to $n_{g,k}$, by coalition size.}
\label{fig:s-overlap}
\end{figure}

\noindent \textbf{Data processing.} The operational taxonomic unit (OTU) table \citep{zhangetal2018} contained 348 OTUs and 526 samples. OTU counts were aggregated to genera, with bracketed genus names merged with their unbracketed counterparts and reads unassigned at the genus level removed. We retained the 245 samples from male mice with at least 5,000 reads and the 23 genera with a mean relative abundance among genera of at least 0.001, and replaced zero counts by 0.5 before the CLR transformation.\\
\noindent \textbf{Learners.} The super learner \citep{vanderlaanetal2007} combined, with nonnegative least squares weights estimated by 10-fold cross-validation, logistic regression (GLM) with all CLR coordinates as main effects, a generalized additive model (GAM) with a smoothing spline with two degrees of freedom for each coordinate, a probability random forest with 10,000 trees, and gradient boosting with XGBoost \citep{chenguestrin2016}. XGBoost was tuned inside the super learner, on the training data of each of its cross-validation folds, so that the cross-validated risks that determine the weights do not reuse the tuning data: the maximum depth $\{1,2,3\}$ and the learning rate $\{0.01,0.05\}$ were selected by 10-fold cross-validation, with the number of rounds chosen by early stopping on the mean validation log-loss. The random forest was tuned once by the out-of-bag log-loss over the number of candidate covariates at each split $\{\lceil\sqrt{q}\rceil,\lceil q/3\rceil,\lceil q/2\rceil,q\}$, where $q$ is the number of inputs, and the minimum node size $\{1,5,10\}$. The other settings were the software defaults. In nested cross-validation with 10 outer folds, in which the tuning and the super-learner weights used only the outer training sets, the super learner had the smallest Brier score for group membership and was within 0.011 of the best learner for each outcome model (Table~\ref{tab:s-app-learners}).\\
\noindent \textbf{Decomposition.} Predicted probabilities were bounded to $[10^{-3},1-10^{-3}]$, and the weights were not truncated. Because hybrid covariate vectors need not satisfy the CLR constraint, all fitted nuisance functions were evaluated at the orthogonal projection $\Pi_{\mathrm{CLR}}x$ onto the CLR hyperplane, with $\Pi_{\mathrm{CLR}}:=I_p-p^{-1}\one_p\one_p^\top$, which equals $x$ for every observed CLR vector. The $R=200$ permutations were shared by all genera and both groups. Tables~\ref{tab:s-app-agg} and \ref{tab:s-app-taxa} report the aggregate and covariate-specific effects, the latter with step-down adjusted $p$-values over the 23 genera (Section~\ref{sm:simultaneous}); the critical value of the simultaneous intervals was 3.02. With ridge penalty $\lambda=1$ in exponential tilting, the covariate-specific effects were close to the main results (correlation 0.95; Table~\ref{tab:s-app-sens}).\\
\noindent \textbf{Overlap.} Figure~\ref{fig:s-overlap} shows the cross-fitted propensity scores and the ESS of the hybrid weights over the intermediate coalitions.

\begin{table}[!htbp]
\centering
\caption{Out-of-fold Brier scores and log-losses from nested cross-validation.}
\label{tab:s-app-learners}
\begin{tabular}{lcccc}
\toprule
& \multicolumn{3}{c}{Outcome model} & \\
\cmidrule(lr){2-4}
Learner & Control & Tylosin & Average & Group membership\\
\midrule
\multicolumn{5}{l}{\textit{Brier score}}\\
GLM & 0.2588 & 0.2131 & 0.2360 & 0.0587\\
GAM & 0.2662 & 0.2436 & 0.2549 & 0.0584\\
Random forest & 0.2151 & 0.1714 & 0.1932 & 0.0534\\
XGBoost & 0.2194 & 0.1519 & 0.1856 & 0.0631\\
Super learner & 0.2171 & 0.1624 & 0.1898 & 0.0516\\
\midrule
\multicolumn{5}{l}{\textit{Log-loss}}\\
GLM & 0.8402 & 1.2313 & 1.0357 & 0.3234\\
GAM & 0.9131 & 1.4228 & 1.1680 & 0.3964\\
Random forest & 0.6358 & 0.5468 & 0.5913 & 0.1791\\
XGBoost & 0.6359 & 0.4785 & 0.5572 & 0.2162\\
Super learner & 0.6366 & 0.5067 & 0.5716 & 0.1816\\
\bottomrule
\end{tabular}
\end{table}

\begin{table}[!htbp]
\centering
\caption{Aggregate effects (tylosin minus control) with 95\% confidence intervals.}
\label{tab:s-app-agg}
\begin{tabular}{lccc}
\toprule
& Risk difference & Risk ratio & Odds ratio\\
\midrule
$\Delta$ & 0.344 (0.231, 0.456) & 1.729 (1.406, 2.126) & 4.941 (2.774, 8.802)\\
$\Lambda$ & 0.316 (0.181, 0.451) & 1.645 (1.290, 2.098) & 4.337 (2.241, 8.392)\\
$\Gamma$ & 0.028 ($-$0.070, 0.125) & 1.051 (0.880, 1.255) & 1.139 (0.721, 1.801)\\
\bottomrule
\end{tabular}
\end{table}

\begin{table}[!htbp]
\centering
\caption{Mean relative abundances among the 23 genera and covariate-specific effects $\hat\Gamma_j$ (risk difference) with 95\% confidence intervals (CIs) and step-down adjusted $p$-values over the 23 genera, ordered by $|\hat\Gamma_j|$.}
\label{tab:s-app-taxa}
\begin{tabular}{lrrrcc}
\toprule
& \multicolumn{2}{c}{Relative abundance (\%)} & & & \\
\cmidrule(lr){2-3}
Genus & Control & Tylosin & $\hat\Gamma_j$ & 95\% CI & Adj.\ $p$\\
\midrule
\textit{Klebsiella} & 2.06 & 6.95 & $-$0.056 & ($-$0.119, 0.006) & 0.745\\
\textit{Enterococcus} & 0.10 & 0.39 & 0.054 & ($-$0.007, 0.116) & 0.751\\
\textit{Allobaculum} & 0.38 & $<$0.01 & 0.035 & (0.013, 0.058) & 0.043\\
\textit{Akkermansia} & 37.13 & 73.59 & $-$0.023 & ($-$0.089, 0.042) & 1.000\\
\textit{Blautia} & 1.88 & 10.02 & 0.020 & ($-$0.041, 0.082) & 1.000\\
\textit{Coprobacillus} & 0.37 & $<$0.01 & 0.014 & ($-$0.006, 0.035) & 0.946\\
\textit{Dorea} & 0.99 & $<$0.01 & $-$0.013 & ($-$0.048, 0.021) & 1.000\\
\textit{Lactobacillus} & 20.37 & 3.20 & $-$0.012 & ($-$0.041, 0.016) & 1.000\\
\textit{Anaeroplasma} & 5.88 & 0.07 & 0.011 & ($-$0.028, 0.049) & 1.000\\
\textit{Bilophila} & 0.02 & 0.20 & $-$0.010 & ($-$0.038, 0.018) & 1.000\\
\textit{Pantoea} & $<$0.01 & 0.45 & 0.008 & ($-$0.015, 0.031) & 1.000\\
\textit{Oscillospira} & 11.80 & 0.01 & $-$0.007 & ($-$0.084, 0.070) & 1.000\\
\textit{Desulfovibrio} & 0.64 & $<$0.01 & 0.005 & ($-$0.022, 0.032) & 1.000\\
\textit{Sutterella} & 0.07 & 0.47 & $-$0.005 & ($-$0.028, 0.019) & 1.000\\
\textit{Bifidobacterium} & 1.14 & $<$0.01 & 0.003 & ($-$0.015, 0.021) & 1.000\\
\textit{Turicibacter} & 0.30 & 0.04 & 0.001 & ($-$0.005, 0.008) & 1.000\\
\textit{Coprococcus} & 0.87 & 0.59 & 0.001 & ($-$0.017, 0.020) & 1.000\\
\textit{Trabulsiella} & 0.10 & 0.45 & 0.001 & ($-$0.045, 0.046) & 1.000\\
\textit{Candidatus Arthromitus} & 1.42 & $<$0.01 & $-$0.001 & ($-$0.022, 0.021) & 1.000\\
\textit{Odoribacter} & 0.57 & $<$0.01 & 0.000 & ($-$0.011, 0.011) & 1.000\\
\textit{Staphylococcus} & 0.51 & 0.10 & 0.000 & ($-$0.025, 0.026) & 1.000\\
\textit{Ruminococcus} & 8.56 & 0.13 & 0.000 & ($-$0.048, 0.047) & 1.000\\
\textit{Clostridium} & 4.84 & 3.34 & 0.000 & ($-$0.012, 0.012) & 1.000\\
\bottomrule
\end{tabular}
\end{table}

\IfFileExists{tables/table_sensitivity.tex}{%
\begin{table}[!htbp]
\centering
\caption{Covariate-specific effects $\hat\Gamma_j$ (risk difference) with 95\% intervals from exponential tilting with the linear basis (main results) and with ridge penalty $\lambda=1$. $^*$: the interval excludes zero.}
\label{tab:s-app-sens}
\footnotesize
\begin{tabular}{lcc}
\toprule
Genus & Tilting & Tilting, ridge 1\\
\midrule
\textit{Klebsiella} & $-$0.056 ($-$0.119, 0.006) & $-$0.037 ($-$0.081, 0.006)\\
\textit{Enterococcus} & 0.054 ($-$0.007, 0.116) & 0.056 (0.007, 0.105)$^*$\\
\textit{Allobaculum} & 0.035 (0.013, 0.058)$^*$ & 0.029 (0.013, 0.046)$^*$\\
\textit{Akkermansia} & $-$0.023 ($-$0.089, 0.042) & $-$0.019 ($-$0.074, 0.036)\\
\textit{Blautia} & 0.020 ($-$0.041, 0.082) & 0.019 ($-$0.026, 0.063)\\
\textit{Coprobacillus} & 0.014 ($-$0.006, 0.035) & 0.013 ($-$0.002, 0.029)\\
\textit{Dorea} & $-$0.013 ($-$0.048, 0.021) & $-$0.012 ($-$0.045, 0.020)\\
\textit{Lactobacillus} & $-$0.012 ($-$0.041, 0.016) & $-$0.008 ($-$0.030, 0.015)\\
\textit{Anaeroplasma} & 0.011 ($-$0.028, 0.049) & 0.007 ($-$0.019, 0.033)\\
\textit{Bilophila} & $-$0.010 ($-$0.038, 0.018) & $-$0.005 ($-$0.027, 0.017)\\
\textit{Pantoea} & 0.008 ($-$0.015, 0.031) & 0.003 ($-$0.013, 0.018)\\
\textit{Oscillospira} & $-$0.007 ($-$0.084, 0.070) & $-$0.015 ($-$0.082, 0.052)\\
\textit{Desulfovibrio} & 0.005 ($-$0.022, 0.032) & 0.005 ($-$0.017, 0.027)\\
\textit{Sutterella} & $-$0.005 ($-$0.028, 0.019) & $-$0.001 ($-$0.017, 0.015)\\
\textit{Bifidobacterium} & 0.003 ($-$0.015, 0.021) & 0.003 ($-$0.011, 0.018)\\
\textit{Turicibacter} & 0.001 ($-$0.005, 0.008) & 0.002 ($-$0.003, 0.008)\\
\textit{Coprococcus} & 0.001 ($-$0.017, 0.020) & 0.001 ($-$0.011, 0.014)\\
\textit{Trabulsiella} & 0.001 ($-$0.045, 0.046) & 0.003 ($-$0.029, 0.036)\\
\textit{Candidatus Arthromitus} & $-$0.001 ($-$0.022, 0.021) & 0.000 ($-$0.015, 0.015)\\
\textit{Odoribacter} & 0.000 ($-$0.011, 0.011) & 0.001 ($-$0.008, 0.011)\\
\textit{Staphylococcus} & 0.000 ($-$0.025, 0.026) & $-$0.001 ($-$0.015, 0.012)\\
\textit{Ruminococcus} & 0.000 ($-$0.048, 0.047) & $-$0.017 ($-$0.053, 0.019)\\
\textit{Clostridium} & 0.000 ($-$0.012, 0.012) & 0.000 ($-$0.008, 0.009)\\
\midrule
Median ESS$/n_{g,k}$ & 0.15 & 0.24\\
\bottomrule
\end{tabular}

\end{table}}{}

\FloatBarrier
\section{Additional Applications}\label{sm:further}
We applied the methods to two additional data sets, one under Regime~I (Section~\ref{sm:pension}) and one under Regime~II (Section~\ref{sm:hmda}). The estimation followed Section~6 and Section~\ref{sm:application}, except that the super-learner weights and the tuning of XGBoost used five-fold cross-validation, XGBoost used the learning rate 0.05, the random forests had 500 trees, the covariate-specific effects used exact allocation, and the continuous response of Section~\ref{sm:pension} used the regression versions of the learners, with linear in place of logistic regression, and the identity fluctuation. In nested cross-validation with five outer folds, the super learner was within 3\% of the best learner in mean squared error for each nuisance model.

\subsection{401(k) Eligibility and Net Financial Assets}\label{sm:pension}
\noindent \textbf{Data.} We used the data on $n=9{,}915$ households from the 1991 Survey of Income and Program Participation analyzed by \citet{poterbaetal1995} and \citet{chernozhukovetal2018}, with eligibility for a 401(k) plan ($A$; $n_A=3{,}682$) or no eligibility ($B$; $n_B=6{,}233$) as the groups and net financial assets in thousands of dollars as the response. The $p=9$ covariates were those of \citet{chernozhukovetal2018}: age, income, years of education, family size, and indicators of marriage, two earners, a defined-benefit pension, participation in an individual retirement account (IRA), and home ownership.\\
\noindent \textbf{Causal reading.} Eligibility is determined by the employer, and, following \citet{poterbaetal1995} and \citet{chernozhukovetal2018}, we take it to be conditionally exchangeable given the covariates. Under Assumption~1, $\Lambda$ is the average treatment effect of eligibility in the balanced population, $\Gamma$ is the selection component, and $\Gamma_j$ attributes the selection component across the covariates (Theorem~1).\\
\noindent \textbf{Results.} Mean net financial assets were 30.35 thousand dollars for eligible and 10.79 thousand dollars for ineligible households. Of the total difference $\hat\Delta=19.56$ (95\% confidence interval: 16.79, 22.33), the average treatment effect in the balanced population was $\hat\Lambda=8.41$ (6.03, 10.79), in line with earlier estimates of the effect of eligibility \citep{chernozhukovetal2018}, and the selection component was $\hat\Gamma=11.15$ (9.54, 12.76) (Table~\ref{tab:s-further-agg}). The selection component was attributed mainly to income, $\hat\Gamma_j=11.40$ (7.22, 15.59), and IRA participation, 3.29 (2.71, 3.87), partly offset by two earners, $-3.14$ ($-4.65$, $-1.63$); the simultaneous intervals of these three covariates, with critical value 2.66, also excluded zero (Table~\ref{tab:s-pension}). By Proposition~1, a constant residual difference $\beta$ would have to lie between 6.03 and 10.79 thousand dollars for the interval for the average treatment effect to include zero.\\
\noindent \textbf{Overlap.} The cross-fitted propensity scores ranged from 0.03 to 0.78, the largest absolute standardized mean difference of the covariates fell from 0.64 to 0.04 after weighting, and the median ESS$/n_{g,k}$ of the hybrid weights over the intermediate coalitions was 0.53.

\subsection{Race and Mortgage Denial}\label{sm:hmda}
\noindent \textbf{Data.} We used the Boston Home Mortgage Disclosure Act data of \citet{munnelletal1996} on $n=2{,}380$ mortgage applications, with African American applicants ($A$; $n_A=339$) and other applicants ($B$; $n_B=2{,}041$) as the groups and denial of the application as the response. The $p=12$ covariates were the payments-to-income, housing-expense-to-income, and loan-to-value ratios; the consumer and mortgage credit scores; indicators of a public bad credit record, denial of mortgage insurance, a condominium, self-employment, being single, and a high-school diploma; and the unemployment rate in the applicant's industry.\\
\noindent \textbf{Causal reading.} Race is not manipulated, whereas the application file can be changed at least hypothetically. We took the eight covariates of the application file, from the three ratios to the condominium indicator, as intervention covariates and the other four as adjustment covariates (Section~3.2). Denial of mortgage insurance, a decision of private insurers, is included as in \citet{munnelletal1996}. Under Assumption~2, $\Gamma$ is the reduction of the difference in denial risk attained by equalizing the covariate distributions, with the switches of the adjustment covariates read as standardizations, $\Lambda$ is the difference that would remain, and $\Gamma_j$ attributes this reduction across covariates (Theorem~2).\\
\noindent \textbf{Results.} The denial risk was 0.283 for African American and 0.093 for other applicants. Of the total difference $\hat\Delta=0.190$ (0.141, 0.240), equalizing the covariate distributions removed $\hat\Gamma=0.129$ (0.096, 0.162), and $\hat\Lambda=0.061$ (0.019, 0.104) remained (Table~\ref{tab:s-further-agg}). The reduction was attributed mainly to the consumer credit score, $\hat\Gamma_j=0.038$ (0.024, 0.053), a public bad credit record, 0.026 (0.013, 0.039), and denial of mortgage insurance, 0.025 (0.021, 0.030), whose simultaneous intervals, with critical value 2.86, also excluded zero; the effects of the adjustment covariates were close to zero (Table~\ref{tab:s-hmda}).\\
\noindent \textbf{Overlap.} The cross-fitted propensity scores ranged from 0.01 to 0.75, the largest absolute standardized mean difference of the covariates fell from 0.59 to 0.13 after weighting, and the median ESS$/n_{g,k}$ of the hybrid weights over the intermediate coalitions was 0.44.

\begin{table}[!htbp]
\centering
\caption{Aggregate effects in the additional applications with 95\% confidence intervals: difference in net financial assets (\$1,000) by 401(k) eligibility, and risk difference, risk ratio, and odds ratio of mortgage denial for African American versus other applicants.}
\label{tab:s-further-agg}
\begin{tabular}{llccc}
\toprule
Application & & Difference & Risk ratio & Odds ratio\\
\midrule
401(k) & $\Delta$ & 19.56 (16.79, 22.33) & -- & --\\
 & $\Lambda$ & 8.41 (6.03, 10.79) & -- & --\\
 & $\Gamma$ & 11.15 (9.54, 12.76) & -- & --\\
\midrule
Mortgage denial & $\Delta$ & 0.190 (0.141, 0.240) & 3.057 (2.460, 3.798) & 3.869 (2.925, 5.118)\\
 & $\Lambda$ & 0.061 (0.019, 0.104) & 1.454 (1.158, 1.826) & 1.569 (1.185, 2.078)\\
 & $\Gamma$ & 0.129 (0.096, 0.162) & 2.102 (1.780, 2.483) & 2.466 (2.011, 3.024)\\
\bottomrule
\end{tabular}
\end{table}

\begin{table}[!htbp]
\centering
\caption{Covariate-specific effects $\hat\Gamma_j$ in the 401(k) application (difference in net financial assets, \$1,000) with 95\% confidence intervals (CIs) and step-down adjusted $p$-values over the nine covariates, ordered by $|\hat\Gamma_j|$.}
\label{tab:s-pension}
\begin{tabular}{lrcc}
\toprule
Covariate & $\hat\Gamma_j$ & 95\% CI & Adj.\ $p$\\
\midrule
Income & 11.40 & (7.22, 15.59) & $<$0.001\\
IRA participation & 3.29 & (2.71, 3.87) & $<$0.001\\
Two earners & $-$3.14 & ($-$4.65, $-$1.63) & $<$0.001\\
Defined-benefit pension & $-$0.90 & ($-$1.77, $-$0.03) & 0.153\\
Home owner & 0.68 & (0.15, 1.22) & 0.057\\
Married & 0.25 & ($-$0.25, 0.76) & 0.625\\
Education (years) & $-$0.21 & ($-$1.15, 0.72) & 0.653\\
Family size & $-$0.14 & ($-$0.32, 0.04) & 0.323\\
Age & $-$0.08 & ($-$0.26, 0.10) & 0.625\\
\midrule
$\Gamma$ & 11.15 & (9.54, 12.76) & \\
\bottomrule
\end{tabular}
\end{table}

\begin{table}[!htbp]
\centering
\caption{Covariate-specific effects $\hat\Gamma_j$ in the mortgage application (risk difference) with 95\% confidence intervals (CIs) and step-down adjusted $p$-values over the 12 covariates, ordered by $|\hat\Gamma_j|$. $^\dagger$: adjustment covariate.}
\label{tab:s-hmda}
\begin{tabular}{lrcc}
\toprule
Covariate & $\hat\Gamma_j$ & 95\% CI & Adj.\ $p$\\
\midrule
Consumer credit score & 0.038 & (0.024, 0.053) & $<$0.001\\
Public bad credit record & 0.026 & (0.013, 0.039) & 0.001\\
Mortgage insurance denied & 0.025 & (0.021, 0.030) & $<$0.001\\
Loan-to-value ratio & 0.018 & (0.005, 0.032) & 0.075\\
Payments-to-income ratio & 0.012 & (0.001, 0.023) & 0.187\\
Mortgage credit score & 0.010 & ($-$0.001, 0.020) & 0.354\\
Self-employed$^\dagger$ & $-$0.008 & ($-$0.020, 0.004) & 0.646\\
Single$^\dagger$ & 0.003 & ($-$0.004, 0.011) & 0.780\\
Housing-expense-to-income ratio & 0.003 & ($-$0.003, 0.010) & 0.780\\
High-school diploma$^\dagger$ & 0.003 & ($-$0.001, 0.007) & 0.518\\
Industry unemployment rate$^\dagger$ & $-$0.002 & ($-$0.013, 0.010) & 0.955\\
Condominium & $-$0.001 & ($-$0.014, 0.013) & 0.955\\
\midrule
$\Gamma$ & 0.129 & (0.096, 0.162) & \\
\bottomrule
\end{tabular}
\end{table}

\FloatBarrier

\end{document}